\PassOptionsToPackage{dvipsnames}{xcolor}
\documentclass[longbibliography,nofootinbib,aps,prx,superscriptaddress,twocolumn]{revtex4-2}
\usepackage{titlesec}
\usepackage{ytableau}
\usepackage{amsmath,amsfonts,amssymb,amsthm,dcolumn,qcircuit,appendix,mathtools,thmtools,thm-restate,algorithm,algpseudocode,mathrsfs,pgfplots,soul,lipsum,graphicx,braket,enumitem,caption,subcaption,ragged2e}

\usepackage{tikz,tkz-euclide,tikz-3dplot}
\usetikzlibrary{matrix,fit,backgrounds,3d,arrows, decorations.pathreplacing,shapes.geometric,3d, calc}

\def\BibTeX{{\rm B\kern-.05em{\sc i\kern-.025em b}\kern-.08em
    T\kern-.1667em\lower.7ex\hbox{E}\kern-.125emX}}

 \usepackage{hyperref}

\usepackage[
  labelfont=bf,
  labelsep=period,
  justification=justified,
  format=plain,
  singlelinecheck=false
]{caption}

\titleformat{\paragraph}[runin]
{\normalfont\bfseries}
{}
{0em}
{}
\usepackage{pgfplots}
\usepgfplotslibrary{patchplots}
\usetikzlibrary{3d, decorations.pathmorphing}
\usepackage{tikz,tkz-euclide,tikz-3dplot}
\pgfplotsset{compat=newest}
\usepgfplotslibrary{colormaps}
\usepgfplotslibrary{patchplots}

\usetikzlibrary{matrix,fit,backgrounds,3d,arrows, decorations.pathreplacing,shapes.geometric,3d, calc}

\newtheorem{theorem}{Theorem}
\newtheorem{lemma}{Lemma}

\newtheorem{remark}{Remark}
\newtheorem{definition}{Definition}
\newtheorem{method}{Algorithm}
\newtheorem{problem}{Problem}

\numberwithin{proposition}{section}
\numberwithin{theorem}{section}
\numberwithin{lemma}{section}
\numberwithin{corollary}{section}
\numberwithin{remark}{section}
\numberwithin{definition}{section}
\numberwithin{equation}{section}

\DeclareMathOperator{\Tr}{Tr}

\newcommand{\Ibb}{\mathbb{I}}

\newcommand{\Rbb}{\mathbb{R}}
\newcommand{\Cbb}{\mathbb{C}}

\usepackage{xcolor}
\usepackage{hyperref}

\hypersetup{
    colorlinks=true,
    linkcolor=MidnightBlue,
    filecolor=magenta,
    urlcolor=teal,
    pdfpagemode=FullScreen,
    citecolor=OliveGreen
}

\begin{document}
\title{Towards Provable Quantum Advantage In Equivariant Homology }

\author{Nhat A. Nghiem}
\thanks{Corresponding author}
\email{{nhatanh.nghiemvu@stonybrook.edu}}
\affiliation{C. N. Yang Institute for Theoretical Physics, \\ State University of New York at Stony Brook, Stony Brook, NY 11794-3840, USA}
\affiliation{Institute of Applied Mathematics, University of Economics Ho Chi Minh City}
\author{Caleb S. Khaemba}
\affiliation{Departments of Mathematics, Biochemistry \& Molecular Biology,\\
  University of Georgia, Athens, GA 30602, United States}
\author{Guo-Wei Wei}
\affiliation{Departments of Mathematics, Biochemistry \& Molecular Biology,\\
  University of Georgia, Athens, GA 30602, United States}

\author{Stephany M. Rodriguez}
\affiliation{Scripps College, Claremont, CA 91711, USA.}

\author{Trung V. Phan}
\affiliation{Department of Natural Sciences, Scripps and Pitzer Colleges, \\ Claremont Colleges Consortium, Claremont, CA 91711, United States}

\author{Min-Hsiu Hsieh}
\affiliation{Hon-Hai Research Institute, Taipei, Taiwan}

\author{Ryu Hayakawa}
\email{ryu.hayakawa@yukawa.kyoto-u.ac.jp} 
\affiliation{Yukawa Institute for Theoretical Physics \& The Hakubi Center, Kyoto University, Japan}

\begin{abstract}
Existing progress has uncovered a fascinating interplay between quantum computing and topological data analysis (TDA). Most existing work focuses on estimating Betti numbers, which count topological features, such as holes, voids. Yet, they do not describe how those features transform under symmetry operations, or simplicial symmetry, which belong to a subject called \textit{equivariant homology}. In this work, we investigate quantum algorithms for resolving the representation of a finite simplicial symmetry group on homology. Combining character projectors with quantum spectral filtering and amplitude estimation, we develop a procedure for detecting symmetry sectors. Additionally, provided an efficient access to the maximally mixed harmonic state of a homology group with known dimension, we also outline a quantum algorithm to estimate the irreducible multiplicity of a given symmetry-sector. With efficient access to the maximally mixed harmonic state, the sector fraction can be estimated to inverse-polynomial additive error in polynomial time. The symmetry-resolved harmonic-overlap problem is $\mathsf{BQP}$-complete. The symmetry-resolved mixed-state overlap problem is in $\mathsf{BQP}$ given efficient preparation of a purification of the maximally mixed harmonic state. A classical randomized polynomial-time algorithm for the promised pure-state harmonic-overlap problem would imply $\mathsf{BPP}=\mathsf{BQP}$. We further extend our algorithms to persistent equivariant homology, determining triviality of simplicial symmetry, and, particularly, propose an alternative route to estimate Betti numbers from symmetry-resolved data. Applications of equivariant homology in symmetric quantum mechanics, hardcore lattice fermions, characterizing swarm behavior, and molecular studies are discussed. Altogether, these results extend quantum topological data analysis beyond ordinary homology, revealing a new room for quantum advantage in TDA, and particularly paving a promising route for quantum computers to deliver real-world impact.

\end{abstract}

\maketitle

\section{INTRODUCTION}
Topological data analysis (TDA) has emerged as a powerful tool for analyzing large-scale data sets. Using concepts and related tools from algebraic topology, TDA offers a mathematically sounded means to probe the intrinsically complicated structure of real-world data, which frequently exist in the form of data points in a metric space, typically called a point cloud, e.g., a graphical network, triangular mesh, or stock market. As a fundamental theory within algebraic topology, simplicial homology can uncover high-dimensional topological features of a point cloud, which is not possible via the method from graph theory, as it only concerns low-dimensional objects like points and edges. More concretely, given a point cloud, simplicial homology can reveal the shape, such as the number of holes, voids, connected components, etc. On top of this, persistent homology \cite{wasserman2016topological} -- a variant extension of simplicial homology -- looks at how topological features behave over a filtration of complexes. This allows a systematic way to characterize false and true features of a dataset by treating low-living features (or those that disappear after a short filtration) as noise; meanwhile, those long-lived features that persist over filtration are considered to be real features. Over time, many more mathematical theories have been developed and applied in TDA, e.g., Mayer homology \cite{shen2023persistent}, path homology \cite{jones2025persistent}, etc. 

Quantum computation, at the same time, represents a new paradigm for computing that can potentially revolutionize the computational frontier. Using peculiar properties of quantum mechanics, a quantum computer has the potential to solve computational problems beyond the reach of the classical computer. Since the early attempts \cite{deutsch1985quantum,deutsch1992rapid, shor1999polynomial, grover1996fast, kitaev1995quantum, benioff1980computer}, countless efforts have been devoted to developing quantum algorithms for problems from a wide range of areas \cite{harrow2009quantum, berry2007efficient, berry2012black, berry2014high, berry2015hamiltonian, berry2015simulating, babbush2023exponential, lloyd1996universal, lloyd2013quantum,lloyd2020quantum, lloyd1996universal, rebentrost2014quantum, rebentrost2018quantum, schuld2018supervised, schuld2019evaluating, schuld2020effect, schuld2019quantum, schuld2020circuit, havlivcek2019supervised, wang2018quantum, farhi2014quantum, farhi2022quantum, wiebe2012quantum, childs2017quantum}, etc. A more complete overview of quantum algorithms can be found in \cite{cleve1998quantum, montanaro2016quantum}. 

Due to its potential, quantum computing has been applied to dramatically accelerate the field of TDA, forming the field then called quantum TDA. Quantum algorithm for estimating Betti numbers (also called LGZ algorithm) -- a central problem in TDA -- was introduced in \cite{lloyd2016quantum}. This work has sparked significant interest in the field, motivating many subsequent works \cite{ubaru2021quantum, hayakawa2022quantum, nghiem2023quantum, berry2024analyzing, crichigno2024clique, king2024gapped, gyurik2022towards}. While a more detailed review of the state-of-the-arts quantum TDA literature will be given in the next section, we point out that existing works mainly focus on (ordinary) simplicial homology. As mentioned earlier, this kind of homology is effective in capturing shape of data points. Yet, there are topological $\&$ geometrical features which are invisible to simplicial homology. One particular feature is the \textit{symmetric properties} -- which falls into the consideration of \textit{equivariant homology}. Equivariant homology studies the topology of a space together with a specified group action, allowing symmetry to become part of its topological description. Whereas ordinary simplicial homology counts independent connected components, loops, and higher-dimensional holes, incorporating symmetry reveals additional structure that Betti numbers alone cannot distinguish. One approach studies the induced group action on ordinary homology, identifying which combinations of holes remain invariant, change sign, or mix under symmetry transformations. Equivariant homology therefore characterizes the topology of a space in relation to its symmetries, distinguishing group actions that ordinary simplicial homology cannot. Although it is not the kind of equivariant homology that we focus on in this work, we point out further that Borel equivariant homology incorporates further information by computing the homology of the homotopy quotient $EG\times_G X$, a construction that identifies points related to symmetry while retaining information about their stabilizers—the subgroups that fix them. For a free action, it recovers the homology of the ordinary quotient $X/G$; more generally, it can detect contributions from nontrivial stabilizers. Yet, throughout this work, our main concern is the equivariant homology built from the action of some symmetric group on the given complex, which does not involve the homotopy structure. 

Motivated by the quest for quantum advantage plus expanding the application horizon of quantum computer, this work presents an effort towards quantum equivariant homology. Based on the algebraic structure of group action on some vector space, we computationally formulate two problems: determining whether a certain symmetry-sector exists, and if it does, estimate the corresponding multiplicity. We will show that, under suitable (and reasonable) promises, our quantum algorithm achieves polynomial complexity. A classical randomized polynomial-time algorithm for the promised pure-state harmonic-overlap problem would imply $\mathsf{BPP}=\mathsf{BQP}$.
For a given number of logical qubits, the reduction uses the same clique complex for every circuit: a join of pairs of disjoint square loops, with an involution that exchanges the two loops in the first pair. The trivial and sign sectors each occupy half of the top-degree harmonic space, yet the weight of the prepared state in the sign sector equals the circuit's acceptance probability.

Our work is organized as follows. In Section \ref{sec: overview}, we provide an overview, including an essential background in algebraic topology, TDA, equivariant homology, followed by a survey of existing quantum TDA works, precise statements of our key objectives, plus a summary of our main contributions. Section \ref{sec: quantumalgorithm} contains an outline of the necessary tools underlying our algorithm construction, then a full description of our main quantum algorithms with the corresponding complexity analysis, and a discussion of some extensions of our algorithms to related problems. In Section \ref{sec: quantumadvantage}, we formulate the associated decision problems corresponding to our proposed quantum algorithms and establish BQP-completeness for pure-state harmonic overlap. Section \ref{sec: prosepctapplication} presents some prospect of the application of equivariant homology in many areas, such as supersymmetric quantum mechanics, biology, molecular studies, thus highlighting the potential application of our quantum algorithms to real-world scenarios. The conclusion is given in Section \ref{sec: conclusion}. In the Appendix \ref{sec: overviewreptheory}, we give a self-contained overview of representation theory, intended for those unfamiliar readers with the subject. Appendix \ref{sec: proofprob3} contains a more detailed treatment of the complexity-theoretic proof in Section \ref{sec: quantumadvantage}.

\section{OVERVIEW $\&$ MAIN RESULTS}
\label{sec: overview}

\subsection*{Algebraic topology and topological data analysis (TDA)}

\paragraph{Simplicial homology.} In the language of algebraic topology, a $k$-simplex ($k$ is also called order), denoted by $\sigma_k$ through out this work, consists of $k+1$ geometrically independent points, $\sigma_k := [v_0,v_1,...,v_k]$. For example, a $0$-simplex $\sigma_0 = [v_0]$ is a point, a $1$-simplex $\sigma_1 = [v_0,v_1]$ is a line connecting two points, and $2$-simplex $\sigma_2 =[v_0,v_1,v_2]$ is a triangle, etc. Simplexes also have an associated orientation, e.g., $[v_1,v_0] = - [v_0,v_1], [v_1,v_0,v_2] = - [v_0,v_1,v_2]$. More broadly, the orientation is defined based on the sign of permutation of the vertices within the simplex. For a $k$-simplex $\sigma_k$, a $(k-1)$-simplex built from its $k$ geometrically independent points is called a face of $\sigma_k$, e.g., $[v_0,v_1,...,v_{k-1}]$ is a face of $\sigma_k$. A simplicial complex $K$ over $n$ vertices $v_0,v_1,...,v_n$ is a collection of simplexes (of order at most $n-1$) with the following properties: the faces of any simplex of $K$ belong to $K$, and the intersection of any two simplexes is either empty or another simplex (a join face).  

A $k$-chain space $C_k(K)$ over the complex field $\Cbb$ is defined as:
\begin{align}
    C_k(K) := \text{span}_{\Cbb} \{  \sigma_k | \sigma_k \in K \}
\end{align}
An element of $C_k(K)$ is called $k$-th chain. In general, the choice of field can be different, for example, the ring or complex field $\mathbb{Z}, \mathbb{R}$. Over $\mathbb{Z}$, $C_k(K)$ is an Abelian group instead of a vector space. Throughout this work, we deal with homology over $\mathbb{C}$.

For a $k$-simplex $\sigma_k := [v_0,v_1,...,v_k]$, the $k$-th boundary operator $\partial_k$ is defined as follows:
\begin{align}
    \partial_k [v_0,v_1,...,v_k] = \sum_{i=0}^k (-1)^i [v_0,...,\hat{v_i},..., v_k]
\end{align}
By linear extension, this defines a linear map $\partial_k: C_k(K) \longrightarrow C_{k-1}(K)$. As a fundamental property, it holds that $\partial_{k-1} \partial_k = 0$. The kernel of $\partial_k$ forms a subspace of $C_k(K)$, called $k$-cycle space, with an element being a $k$-cycle. An element of the form $\partial_{k+1} c_{k+1}$, where $c_{k+1} \in C_{k+1}(K)$,  is called a $k$-boundary. The $k$-th homology space \footnote{In the standard literature, homology group is a more conventional terminology because generally the coefficients of $C_k(K)$ can belong to a ring, so in this case, $C_k(K)$ is not a vector space. However, we work over the complex field $\Cbb$, so both $C_k(K)$ and $H_k(K)$ are vector spaces and therefore we use the notation homology group/homology space interchangeably.  } is defined as: 
\begin{align}
    H_k(K) := \frac{\ker \partial_k}{\text{im} \  \partial_{k+1}}
\end{align}
Essentially, the quotient defines an equivalent relation on the subspace $ \ker \partial_k$. Equivalent cycles form a homology class. The dimension of this space is the $k$-th Betti number $\beta_k$ of $K$, which also quantifies the number of distinct homology classes. Alternatively, Betti number $\beta_k$ can be found as the dimension of the kernel space of the so-called combinatorial Laplacian $$\Delta_k := \partial_k^\dagger \partial_k+\partial_{k+1} \partial_{k+1}^\dagger $$ 
as there is a fundamental relation $H_k(K) \cong \ker \Delta_k$, which is also called \textit{harmonic (sub)space.} Throughout this work we use these spaces interchangeably, with the same notation and reference. 

As a fundamental aspect, Betti numbers are topological invariants. Different topological spaces, under appropriate triangulations, have different Betti numbers. Thus, this quantity serves as a means for classifying between different topological spaces. \\

\paragraph{Topological data analysis (TDA).} In many real-world applications, such as network analysis, data are represented as graphs, and a central goal is to uncover their underlying structure. This task becomes particularly challenging for large-scale, high-dimensional datasets. Topological data analysis (TDA) \cite{wasserman2016topological} provides a systematic framework for investigating such structure using tools from algebraic topology. By representing vertices as \(0\)-simplices, edges as \(1\)-simplices, triangles as \(2\)-simplices, and higher-order relationships as higher-dimensional simplices, one constructs a simplicial complex that can be studied through simplicial homology. The \(k\)th Betti number, \(\beta_k\), counts the independent \(k\)-dimensional holes in this complex, with \(\beta_0\) counting connected components. Computing these quantities therefore reveals topological features that characterize the shape of the data, revealing the intrinsically high-dimensional features that might be insensitive to standard approaches, e.g., graph-based methods.

\subsection*{Equivariant homology}
In the above, we have introduced simplicial homology and its application in TDA. The ability to capture the shape of a given data point provides a very useful tool to analyze and gain insight from real-world data. However, simplicial homology misses an aspect: \textit{symmetry}, which is the main object of equivariant homology. Roughly speaking, whereas simplicial homology seeks how many loops, holes and high-dimensional ones exist, equivariant homology concerns what would happen to these loops, holes under symmetry operations, e.g., a rotation. Below, we give an overview of essential concepts in equivariant homology with illustrative examples. \\

\paragraph{Simplicial symmetry: representation on homology.} 
Let $K$ be the simplicial complex having $n$ vertices of interest. Let $C_k(K)$ denotes the $k$-th chain space, which is spanned by $k$-complexes as introduced above; $G$ be the  \textit{simplicial symmetry group}, with the action on the simplexes as follows:
\begin{align}
    G = \{ g \in S_n | \sigma \in K \leftrightarrow  \rho(g) \sigma \in K  \}
\end{align}
where $\rho(g)$ indicates the representation of $g \in G$, or $G$-representation, over the chain space $C_k$. More concretely, the simplicial symmetry operation $g \in G$ acts on $k$-simplex as:
\begin{align}
    \rho(g)[ v_0,v_1,...,v_k] = [gv_0,gv_1, ..., gv_k]
\end{align}
where each $g v_i \in \{v_1,v_2,...,v_n\}$ and particularly, $ [gv_0,gv_1, ..., gv_k] \in K$. By linear extension, the action of $G$ in the chain space $C_k(K)$ is thus defined.  \\
\begin{figure*}[t!]
    \centering
    \includegraphics[width=0.8\linewidth]{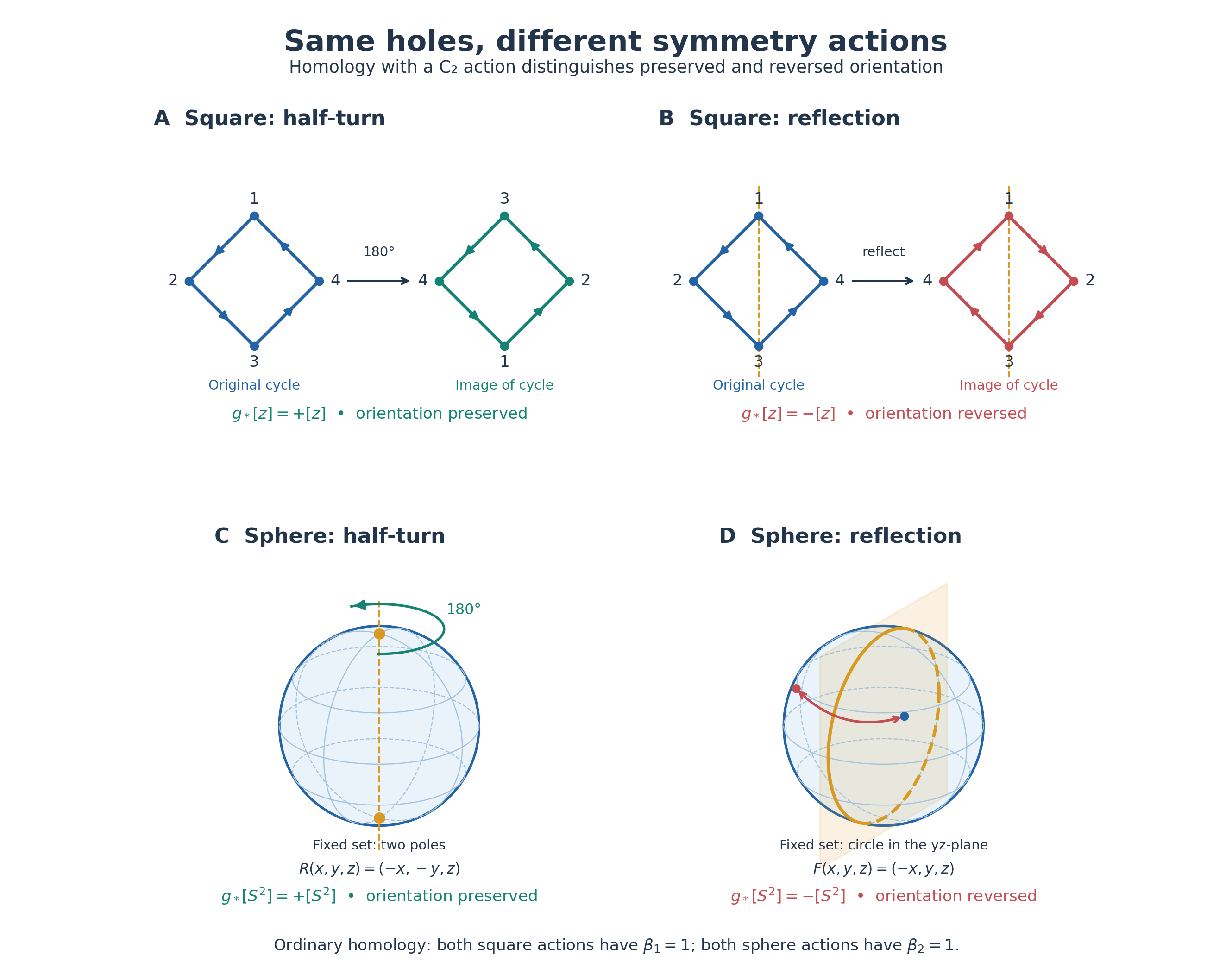}
    \caption{Illustration of equivariant homology: symmetry action on the square and sphere.}
    \label{fig: symmetryhomology}
\end{figure*}

\paragraph{Induced action on homology groups.} As the first property, the simplicial symmetry commutes with the boundary operator $\partial_k$ (for all $k=1,2,...,n$). To show this, consider:
\begin{align}
\begin{split}
    \partial_k \rho(g) [ v_0,v_1,...,v_k] &= \partial_k [gv_0,gv_1, ..., gv_k]  \\
     &= \sum_{i=0}^k (-1)^i [gv_0, gv_1, ..., g \hat{v_i}, ..., gv_k]
\end{split}
\end{align}
\begin{align}
\begin{split}
    \rho(g) \partial_k [ v_0,v_1,...,v_k]  &=  \rho(g)\sum_{i=0}^k [v_0, v_1, ...,  \hat{v_i}, ..., v_k] \\ 
    &= \sum_{i=0}^k (-1)^i [gv_0, gv_1, ..., g \hat{v_i}, ..., gv_k]
\end{split}
\end{align}
So it holds that $ \partial_k \rho(g) = \rho(g) \partial_k$. 

Due to this commutation property, $\rho(g)$ sends a $k$-cycle to a $k$-cycle, a $k$-boundary to another $k$-boundary. Thus, it induces an action on the homology space $H_k(K)$, which is defined as $\ker(\partial_k)/\text{im} (\partial_{k+1})$. More specifically, consider an element $h =z_k + \partial_{k+1} c_{k+1} \in H_k(K)$, where $z_k \in \ker \partial_k, c_{k+1} \in C_{k+1}(K)$. Consider the action:
\begin{align}
    \rho(g) h = \rho(g) z_k + \rho(g) \partial_{k+1} c_{k+1}
\end{align}
Because $\partial_k z_k = 0$, then $\rho(g) \partial_k z_k = \partial_k \rho(g) z_k = 0$, which enforces $\rho(g)z_k \in \ker(\partial_k)$ and thus  $\rho(g)z_k $ is another $k$-cycle. Similarly, $ \rho(g) \partial_{k+1} c_{k+1}$ is another $(k+1)$-boundary. As such, $\rho(g) h \in H_k(K) $ and thus $H_k(K)$ is a valid $G$-representation. 

The decomposition theorem says that:
\begin{align}
    H_k(K) \cong \bigoplus_{\lambda } V_\lambda \otimes \mathbb{C}^{m_{k,\lambda}}
    \label{decomposition}
\end{align}
where $m_{k,\lambda}$ is the multiplicity and $V_\lambda$ is called irreps of $G$. The symbol $\lambda$ can be understood as the symmetry-sector. In addition, this implies $\dim H_k(K) := \beta_k = \sum_{\lambda} d_\lambda m_{k,\lambda}$.   \\

\paragraph{Illustrative example.} To illustrate the big picture of equivariant homology as a whole, we consider the following examples that involve specific simplicial symmetry on a square and a sphere. \\

\textit{\underline{Action on a square:}} Take a square with four vertices $v_1 \equiv(1), v_2 \equiv(2), v_3 \equiv(3), v_4 \equiv (4)$ without filled interior, and define the simplicial complex 
$$K = \{ [1], [2],  [3], [4], [1,2], [2,3],[3,4], [4,1]\}$$ 
This is one triangulation of the 1-dimensional loop, for which the homology is known:
\begin{align}
    H_0(K, \Cbb) \cong \Cbb, \ H_1(K,\Cbb) \cong \Cbb
\end{align} 
For $i\neq 0,1$, $H_i(K,\Cbb) \cong 0$. Consider the symmetric group $S_2 = \{e, g\}$ with $g^2  = e$, and two different actions of $S_2$ to the simplicial complex $K$:
\begin{itemize}
    \item The action 1 permutes the vertices as follows: $(1,3), (2,4)$, which means that it swaps the vertices $(1) \leftrightarrow (3), (2) \leftrightarrow (4)$. Geometrically, this action rotates the square by 180 degrees. Consider the $1$-cycle $z = [1,2] + [2,3] + [3,4] + [4,1]$, for which the equivalent class $[z]$ is the only generator for $H_1(K,\Cbb)$. The action of $g$ on this cycle is:
    \begin{align}
    \begin{split}
          \rho(g) z &= \rho(g) [1,2] + \rho(g) [2,3] + \rho(g) [3,4] +\rho(g)  [4,1] \\
        &= [3,4]+[4,1] + [1,2]+ [2,3] \\
        &= z
    \end{split}
    \end{align}
    This implies that $\rho(g) [z] = [z]$ and thus maintains the homology class. Thus, in the 1-dimensional vector space spanned by $[z]$, which is essentially $H_1(K, \Cbb)$, both $\rho(e),\rho(g) = 1$ and so $S_2$ have a trivial representation. 
    \item The action 2 permutes the vertices as follows: $(2,4)$. Geometrically, this action reverses the direction around the circle. Similarly, we consider the action of $g$ on $z$:
    \begin{align}
        \begin{split}
            \rho(g) z &= [1,4] + [4,3] + [3,2] + [2,1] \\
            &= -[4,1] - [3,4] - [2,3] - [1,2] \\
            &= -z 
        \end{split}
    \end{align}
    This implies $\rho(g) [z] = - [z]$ and thus the representation of $S_2$ over $H_1(K,\Cbb)$ has sign representation. 
\end{itemize}
The symmetry decomposition tells us whether the hole is preserved with its orientation or has its orientation reversed. In particular, these two spaces with $S_2$-actions cannot be equivariantly homotopy equivalent: such an equivalence would induce an isomorphism of their homology representations, but the trivial and sign representations are not isomorphic.\\

\begin{figure}[t!]
    \centering
    \includegraphics[width=0.7\linewidth]{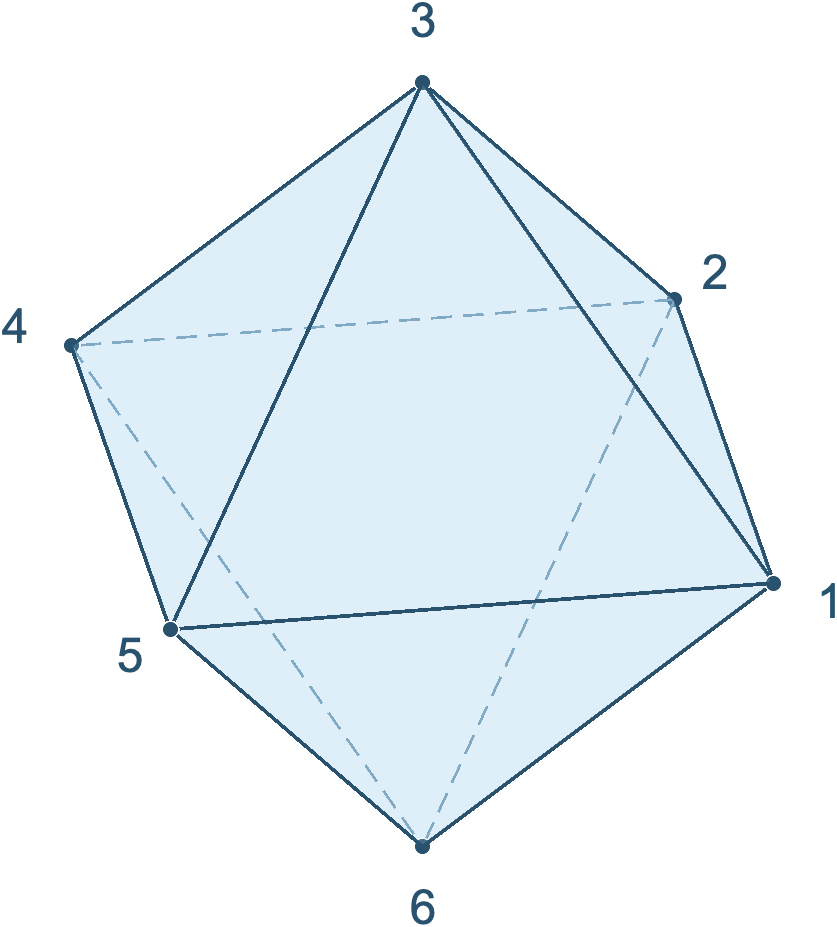}
    \caption{ A triangulation of sphere $S^2$ with 8 triangular faces, 6 vertices. }
    \label{fig: triangulationofsphere}
\end{figure}

\textit{\underline{Action on a sphere:}} Consider the triangulation $K$ of a sphere $S^2$ by a octahedron as depicted in Figure \ref{fig: triangulationofsphere}. Let the set of 6 vertices be $v_i \equiv (i)$ for $i=1,2,3,4,5,6$, and define the corresponding complex. The homology space of a sphere is known as:
\begin{align}
    H_0(K,  \Cbb) \cong \Cbb, \ H_2(K,  \Cbb) \cong \Cbb
\end{align}
while for every $i\neq 0,2$, $H_i(K,\Cbb) \cong 0$. 
Consider the sphere embedded in 3-dimensional space $S^2 \subset \Rbb^3$, and the following actions of $S_2 = \{e,g\}$ with $g^2 = e$:
\begin{itemize}
    \item Action 1 transforms any point $(x,y,z)$ on the boundary of $K$ as follows: $(x,y,z) \longrightarrow (-x,-y,z)$. Geometrically, this action rotates the sphere by 180 degree around the $z$-axis. Consider the 2-chain $c = \sum_{\text{all faces of K}} \sigma$ where the sum is taken over all the faces or triangles of the octahedron $K$. This chain generates $H_2(K,\Cbb)$. It can be shown that $\rho(g) c =  c$, implying that $\rho(g) [c] = [c]$. Thus, the representation of $S_2$ with the action defined as mentioned has a trivial representation on $H_2(K,\Cbb)$. 
    \item Action 2 transforms $(x,y,z)$ into $(x,y,z) \longrightarrow (-x,y,z)$. Geometrically, this action is a reflection across the $yz$-plane. Similarly, it can be shown that $\rho(g)[c] = -[c]$ in this case. Thus, $S_2$ admits sign representation on $H_2(K,\Cbb)$.  
\end{itemize}

In the above, we have introduced simplicial homology and equivariant homology theory. Their key difference relies on the way they look at homology spaces. Whereas simplicial homology emphasizes the dimension, equivariant homology emphasizes on how these spaces behave under a simplicial symmetry. Although we have briefly mentioned how simplicial homology has proved useful in TDA, equivariant homology has recently been successfully applied in TDA as well; see, e.g., Section \ref{sec: prosepctapplication} for more details. Before proceeding further, we note that, in essence, equivariant homology is also built on simplicial homology theory. Therefore, throughout this work, we use the term \textit{ordinary/conventional (simplicial) homology} to refer to the usual simplicial homology. In the following, we will review existing quantum TDA literature, which largely focuses on ordinary homology, and introduce quantum equivariant homology as a new direction.

\subsection*{State-of-the-arts quantum TDA and quantum equivariant homology}

\paragraph{Review of existing quantum TDA literature.} As mentioned elsewhere, the potential of quantum computing in TDA has been a major topic. Quantum algorithm for estimating the Betti numbers -- a central problem in TDA -- of a given complex was first introduced in \cite{lloyd2016quantum}. For a complex with $n$ vertices, they propose to encode a $k$-complex into a computational basis state of Hamming weight $k+1$, so the boundary operator $\partial_k$ is well-defined on the Hilbert space of $n$ qubits. Given the oracle that can verify the existence of simplexes, by combining Grover's search technique with the Hamiltonian simulation and quantum phase estimation, it is shown in \cite{lloyd2016quantum} that the so-called normalized Betti number $\frac{\beta_k}{|S_k|}$ (where $|S_k|$ is the total number of $k$-simplexes) can be estimated up to some additive accuracy. Subsequently, this algorithm is improved through a series of works \cite{ubaru2021quantum, berry2024analyzing}. By utilizing the relation between boundary operators and fermionic operators \cite{ubaru2021quantum}, plus a better method for Dicke state preparation \cite{berry2024analyzing}, these works significantly improve the circuit complexity for estimating (normalized) Betti numbers. The work \cite{hayakawa2022quantum} extends the Betti numbers estimation to the persistent realm. The cohomology approach for estimating Betti numbers is explored in \cite{nghiem2023quantum}. Despite initially gaining certain promises, the aforementioned quantum TDA algorithms turn out to suffer from a fundamental issue which narrows down the realistic advantage. The outcome of these quantum homology algorithms is the normalized Betti numbers, which is the ratio between Betti numbers and corresponding number of simplexes, e.g., $\frac{\beta_k}{|S_k|}$, instead of Betti numbers. In the regime where the classical algorithms fail, $|S_k|$ is exponentially large in $n$, and thus the normalized Betti number is exponentially small. This will require an exponentially small precision to distinguish it from zero, and consequently, the quantum resource will be exponentially costly. This issue is often referred to as exponential bottleneck. The only case that allows for an efficient estimation is when $\beta_k$ is as large as $|S_k|$. However, this rarely happens in reality, especially in the regime of exponentially large number of simplexes. The only example of such a family of complexes with exponentially large Betti numbers is given in \cite{berry2024analyzing}. In addition to this, it was shown in \cite{crichigno2024clique, schmidhuber2022complexity} that the estimation of Betti numbers is $\rm QMA_1$-hard, $\rm NP$-hard, respectively. This rules out the generically efficient solution to the problem and imply that quantum advantage in estimating Betti numbers, and TDA as whole, appears fairly narrow. Despite this, recent attempts have shed some light on achieving quantum advantage in TDA. The Ref.~\cite{gyurik2022towards} has shown that classical algorithms cannot efficiently estimate the normalized Betti numbers, as the namely spectral-density generalization of such the problem turns out to be $\mathsf{DQC1}$-hard. The work \cite{gyurik2024quantum} defines and studies the problem of computing the so-called persistence, which is determining whether a homology class persists over a filtration of complexes. They prove that quantum advantage is possible by showing that problem is $\mathsf{\mathsf{BQP}}$-complete. Recently, Mayer homology -- which generalizes ordinary simplicial homology to higher chain complexes -- has been shown to be a compelling arena for quantum advantage \cite{nghiem2026quantum} as the exponential bottleneck that appeared in ordinary simplical homology vanishes.  \\

\paragraph{Symmetry measurements in quantum algorithms.}
Rethinasamy, LaBorde, and Wilde showed that deciding whether a circuit-prepared state has large or small weight in a group-invariant subspace is $\mathsf{BQP}$-complete~\cite{rethinasamy2023complexitysymmetry}.
Our harmonic-overlap problem measures the weight of a prepared chain state in the intersection of the harmonic subspace and a specified symmetry sector.
For a maximally mixed input on $H_k(K)$, the same sector measurement gives the fraction $d_\lambda m_{k,\lambda}/\beta_k$, as in the isotypic sampling approach of Larocca and Havl\'{i}\v{c}ek~\cite{larocca2024repmultiplicities}. Here the complex determines the representation space through the kernel of its Laplacian, and our multiplicity algorithm assumes access to its maximally mixed state.
Crichigno and Prakash represented symmetric-group characters using spin-chain operators~\cite{crichigno2024spinchains}. Bravyi et al.\ used this correspondence to sample from distributions determined by squared character values~\cite{bravyi2025symmetriccharacters}. In our fixed-group setting the irreducible characters specify the measurement, while the homology of the input complex determines the sector multiplicities.

\paragraph{Quantum equivariant homology: new direction in quantum TDA.} All the aforementioned works have featured an exciting interplay between quantum computation and TDA. That being said, most existing works, if not all, focus on ordinary simplicial homology. Estimating Betti number $\beta_k$ \cite{lloyd2016quantum, berry2024analyzing, ubaru2021quantum, nghiem2023quantum, hayakawa2022quantum} is essentially estimating the dimension of the $k$-th homology space $H_k(K)$. Computing persistence \cite{gyurik2024quantum} is essentially determining whether some 1-dimensional subspace of $H_k(K)$ is maintained over a filtration of complex. Equivariant homology, as introduced earlier, looks for \textit{symmetry properties under some symmetric group action} on the complex. In other words, what would happen to $H_k(K)$ given a defined action of simplicial symmetry group $G$? The answer to this question would reveal how the complex behaves under symmetric operations, thus revealing different geometrical $\&$ topological properties other than its shape, which is characterized by Betti numbers. Inspired by this new type of homology and particularly the quest for quantum advantage, we define and study a few problems related to equivariant homology. Specifically, given a suitable description or appropriate access to homology spaces $H_k(K)$ and a simplicial symmetry group $G$, our objective is to reveal properties of a certain symmetry-sector, characterized by $\lambda$ (appeared in the decomposition theorem Eqn.~\ref{decomposition}). More formally, let $K$ be a simplicial complex having $n$ vertices and $G$ be the simplicial symmetry group. The first problem that we are interested in is the following:
\begin{problem}
\label{prob1}
    Given the action of simplicial symmetry $G$ over $H_k(K)$, determine whether the symmetry-sector $\lambda$ exists.
\end{problem}

The second problem concerns a specific symmetry-sector $\lambda$ and asks:
\begin{problem}
\label{prob2}
    For the specific symmetry-sector $\lambda$, what the specific multiplicity $m_{k,\lambda}$ is. 
\end{problem}
In the following, we provide an overview of our main results, including an outline of the proposed algorithms and the corresponding results to the above problems. We also provide complexity-theoretic results, revealing the provable quantum advantage of our quantum algorithms. 

\subsection*{Main results}

\subsection*{Polynomial-time quantum algorithms for detecting symmetry sector $\lambda$ (Prob.~\ref{prob1})}

In order to tackle the questions above, we need to specify two things: how $G$ is represented on $H_k(K)$ and a suitable description/or access to $H_k(K)$. The reason is because, in general, both the group $G$ and the vector space $V$ over which $G$ acts should be specified, so that the representation $\rho(g)$ of the element $g$ of $G$ over $V$ has a specific matrix representation. As we shall discuss in greater detail in the next section, we use $n$ qubits to encode the simplexes of $K$, in a manner similar to the previous work \cite{lloyd2016quantum, berry2024analyzing}. The $k$-th simplex of $K$, denoted by $\sigma_k$, is encoded in the computational basis state of the $n$-qubits system $ \mathcal{H} \equiv (\Cbb^2)^{\otimes n}$ having the Hamming weight $k+1$ as follows:
$$ \sigma_k \longrightarrow \ket{j_1j_2...j_n} \equiv \ket{\sigma_k }$$
The positions of those bits `1' of $\ket{\sigma_k}$ correspond to the index of vertices of $\sigma_k$, e.g., if $\sigma_k$ contains the vertex $v_i$ (for some $i \in [1,2,3,...,n]$) then the $i$-th (qu)bit $j_i$ of $\ket{\sigma_k}$ is 1; otherwise it is zero. Since the simplicial symmetry group $G$ permutes the vertices, the corresponding action of $G$ on the Hilbert space $\mathcal{H}$ is swapping the corresponding qubits, which can be enacted by SWAP gates, plus a possible phase gate because a simplex involves orientation and the permutation of vertices, while keeping the simplex, may induce the change in its orientation based on the sign of such permutation. As we described previously, this action on $\mathcal{H}$ induces an action on the homology group $H_k(K)$. Thus, the representation of $G$ over $\mathcal{H}$, and consequently, the representation over $H_k(K)$ is well-defined. \\

\paragraph{First approach.} For the first problem, we need to examine whether the symmetry-sector $\lambda$ exists given the action of $G$ over $H_k(K)$. As introduced earlier, under the action of $G$, the space $H_k(K)$ can be decomposed as $\bigoplus_{\lambda } V_\lambda \otimes \mathbb{C}^{m_{k,\lambda}}$. A present sector is detectable from a prepared state if the state has sufficient weight in it. Therefore, we initiate to computationally formulate the Problem \ref{prob1} with the input assumption being an efficient procedure, e.g., of $\text{poly}(n)$ complexity, that prepares a quantum state $\ket{\psi} \in H_k(K)$. Then we look for whether the symmetry-sector $\lambda$ exists by examining how much overlap it has with the subspace $V_{\lambda}\otimes \mathbb{C}^{m_{k,\lambda}}$. Equivalently, we have a form of access to $H_k(K)$ through efficient generation of its element $\ket{\psi}$, and our aim is to estimate:
\begin{align}
    q = \Tr \big( P_\lambda \ket{\psi}\bra{\psi}  \big)
\end{align}
where $P_\lambda$ is the projector in the subspace $V_{\lambda}\otimes \mathbb{C}^{m_{k,\lambda}}$. This input assumption is somewhat similar to  \cite{gyurik2024quantum}, where they assume an efficient preparation of the quantum state corresponding to the harmonic representative (essentially a 1-dimensional subspace) of $H_k(K)$. As we shall discuss in Section \ref{sec: quantumalgorithm}, this input suffices to determine whether the symmetry-sector $\lambda$ exists. As we will show in Section \ref{sec: quantumalgorithm}, $P_\lambda$ admits an explicit operator representation (also called a regular representation) over $n$-qubits. In the same section, by leveraging the block-encoding frameworks \cite{gilyen2019quantum} and amplitude estimation, we will show that we can block-encode $P_\lambda$ (up to some a scaling), then estimate the desired overlap $\Tr \big( P_\lambda \ket{\psi}\bra{\psi}  \big)$, which reveals the existence of the symmetry-sector $\lambda$ if such the overlap is nonzero. 

However, it turns out that an element of $H_k(K)$ can be obtained without such a direct assumption. Given the simplex-verification oracle in a manner similar to the previous work \cite{lloyd2016quantum, berry2024analyzing} (which shall also be described in the next section), we will show that the (block-encoding of) projector onto the $H_k(K)$, denoted by $\Pi_{H_k(K)}$, can be obtained with the $\mathcal{O}\big( \text{poly} (n)\big)$ gate complexity (under the premise that the gap of the Laplacian $\Delta_k$ grows at worst inverse-polynomial in $n$). Thus, applying such a projector to any state in $C_k(K)$, or more generally in $\mathcal{H}$, yields an element $\ket{\psi}$ of $H_k(K)$. Without loss of generality, assuming that there is an efficient unitary preparation of $\ket{\psi_0}$, then define $\Pi_{H_k(K)} \ket{\psi_0} :=\ket{\psi} $ to be the input state. The overlap between $\ket{\psi}$ and the subspace $V_\lambda \otimes \mathbb{C}^{m_{k,\lambda}}$ can be obtained by estimating the trace of the product of $\ket{\psi}\bra{\psi} := \Pi_{H_k(K)} \ket{\psi_0} \bra{\psi_0}\Pi_{H_k(K)}$ and the projector $P_\lambda$. In the same Section \ref{sec: quantumadvantage}, by employing the same block-encoding recipes plus amplitude estimation, we will show that we can estimate the desired overlap $q$ and accordingly determine the existence of the sector $\lambda$. 

We remark one subtle point that amplitude estimation has complexity that being inversely proportional to the desired precision. Therefore, if the value $\Tr \big( P_\lambda \ket{\psi}\bra{\psi}  \big)$ is exponentially small, e.g., of order $\frac{1}{\exp (n)}$, then we cannot distinguish it from zero unless we choose an exponentially small precision. This will incur a large scaling overhead and thus ruin the polynomial complexity. As such, in principle, our quantum algorithm (see Algorithm \ref{algo1}) is only effective and efficient when there is a sufficiently large overlap between the subspaces $V_{\lambda} \otimes \Cbb^{m_{k,\lambda}}$ (if it exists) and $\ket{\psi}$. For a present sector we require the following lower bound:
\[ \|P_\lambda\ket{\psi}\|^2\ge\eta,\quad \eta\ge 1/\mathrm{poly}(n). \]
Otherwise, if the symmetry type $\lambda$ does not exist, then such an overlap is zero. The full quantum algorithm with its complexity analysis will be outlined in the next section; see, e.g., Algorithm \ref{algo1}. Here, we summarize our result as follows.
\begin{theorem}
    \label{thm1}
    Let $G$ be a simplicial symmetry with action on the complex $K$ having $n$ vertices as defined, and a $k \in \mathbb{Z}$ ($k \leq n$) of interest. We are given a circuit preparing a unit vector $\ket{\Psi}\in C_k(K)$ and simplex-verification access for the harmonic filter. Write $\ket{\psi}=\Pi_{H_k(K)}\ket{\Psi}$ for the unnormalized harmonic component. If the supplied state is already harmonic, the filter can be omitted. Then, for a given $k$ and a symmetry-sector $\lambda$ of interest, with the premises that:
   \begin{itemize}
       \item the gap of Laplacian $\Delta_k$ grows at worst $\Omega\big( \frac{1}{\text{poly}(n)}  \big)$.
       \item if the sector exists, its weight $\|P_\lambda\ket{\psi}\|^2$ is at least a known $\eta\ge 1/\mathrm{poly}(n)$. For an absent sector this weight is zero.
   \end{itemize}
     There is a quantum algorithm with complexity $\mathcal{O}\big(\text{poly}(n)\big)$ that can determine whether the symmetry-sector $\lambda$ exists.
\end{theorem}
To clarify more explicitly, only with the overlap promises as mentioned above, our quantum algorithm (see Algo.~\ref{algo1}) can detect those symmetry-sectors $\lambda$ within polynomial-time. Those symmetry-sectors $\lambda$ with exponentially small overlaps are ``invisible'' to our quantum algorithm, unless we use exponential resources, which is apparently not practical. All in all, the polynomial-time algorithm underlying Theorem \ref{thm1} above is meant to detect those ``visible'' sectors. \\

\paragraph{Second approach.} Based on the insight of the first approach above, we propose another route for detecting the symmetry-sector $\lambda$. Instead of looking at one specific overlap $\Tr \big(  P_\lambda \ket{\psi}\bra{\psi}\big)$, we look at the average overlap:
\begin{align}
   q_{average} =  \frac{1}{2^{N-1}} \sum_{i=1}^{2^{N-1}} \Tr \big( P_\lambda \ket{\zeta_i}\bra{\zeta_i}  \big)
\end{align}
where each $\ket{\zeta_i} \in H_k(K)$ and $N$ satisfying $\dim C_k(K) = 2^N$ (assuming it is true for simplicity). Apparently, in theory, if $q_{average}$ is nonzero, it means that at least one $\Tr( P_\lambda \ket{\zeta_i}\bra{\zeta_i})$ being nonzero, and thus it means that the sector $\lambda$ exists. In Section \ref{sec: quantumalgorithm}, we propose a way to efficiently obtain the density state. First, preparing the density state $\frac{1}{2^{N-1}} \sum_{i=1}^{2^{N-1}} \ket{0}\bra{0} \otimes \ket{i}\bra{i}$. Then we apply an arbitrary unitary $U$ of polynomial size to such the state, then we obtain the state:
\begin{align}
    \rho_U = U \Big(  \frac{1}{2^{N-1}} \sum_{i=1}^{2^{N-1}} \ket{0}\bra{0} \otimes \ket{i}\bra{i}\Big) U^\dagger 
\end{align}
Then define $\Pi_{H_k(K)} U \ket{0}\ket{i} := \ket{\zeta_i}$ for any $i$. Almost by definition, $\ket{\zeta_i} \in H_k(K)$, so we have:
\begin{align}
    \Pi_{H_k(K)} \rho_U \Pi_{H_k(K)} = \frac{1}{2^{N-1}} \sum_{i=1}^{2^{N-1}} \ket{\zeta_i}\bra{\zeta_i}.
\end{align}
Then the averaged overlap $q_{average}$ can be estimated via the trace of the product of $P_\lambda$ and $ \Pi_{H_k(K)} \rho_U \Pi_{H_k(K)}$. In Section \ref{sec: quantumalgorithm}, employing the same block-encoding recipes plus amplitude estimation, we will show that such estimation can be done. Similarly to what we have discussed above Thm.~\ref{thm1}, such estimation is only efficient when there is a promise of overlap for all $i$, otherwise $q_{average}$ can be exponentially small, which incurs an exponentially large resource. More concretely, for any $\ket{\zeta_i}$, if the symmetry-sector $\lambda$ exists at all, then the overlap between $\ket{\zeta_i}$ and any element of $V_\lambda \otimes \Cbb^{m_{k,\lambda}}$ is $\Omega\big( \frac{1}{\text{poly}(n)}\big)$; otherwise, it is zero if $\lambda$ does not exist. Besides, since this approach relies on the projector $\Pi_{H_k(K)}$, it requires the simplex-verification oracle as input. Provided $U$ has polynomial complexity, the overlap promises, and the gap of the Laplacian $\Delta_k$ grows at worst inverse-polynomially, this approach has polynomial complexity and produces the result similarly to Thm.~\ref{thm1}.

\subsection*{Polynomial-time quantum algorithm for estimating $m_{k,\lambda}$ (Prob.~\ref{prob2})}

For the second problem, the homology space $H_k(K)$ must be described or accessed more explicitly. It is because generally, for an action of $G$ over a vector space $V$, the multiplicities depend explicitly on the dimension of $V$. Representations of the same group $G$ in different spaces have different multiplicities. Even on the same space, different (inequivalent) representations can also have different multiplicities. Inspired by the recent work \cite{gyurik2024quantum}, we computationally formulate Problem \ref{prob2} with the input being an efficient procedure (e.g., of complexity $\text{poly}(n)$) that prepares the purification of the density state $\frac{\Pi_{H_k(K)}}{\beta_k}$ where $\Pi_{H_k(K)}$ is the projector onto the homology space $H_k(K)$ and $\beta_k := \dim H_k(K)$ is the dimension, also the $k$-th Betti number. In the above, we have pointed out that the projector $\Pi_{H_k(K)}$ can be obtained from the simplex-verification oracle. However, that is not normalized, and the dimension of $H_k(K)$ is still unknown. For this specific Prob.~\ref{prob2}, we need the $H_k(K)$ to be more informative because the multiplicities generally depend on the dimension as well. The problem \ref{prob1} does not require the dimension of $H_k(K)$, but the second one does. Being able to prepare a quantum state $\ket{\psi} \in H_k(K)$ does not imply its true dimension. To this end, $\frac{\Pi_{H_k(K)}}{\beta_k} $ -- the normalized projector -- can thus be a suitable, and perhaps necessary input. The reason why we mentioned that this input is inspired by \cite{gyurik2024quantum} is because in that work the authors assume that a particular homology class of $H_k(K)$ (which is essentially a 1-dimensional subspace of $H_k(K)$) admits a suitable classical description, which enables an efficient preparation of the state that represents such a homology class (i.e., a representative). If we have an efficient procedure for preparing the representatives of all distinct homology classes, then in principle the normalized projector above can be obtained by uniformly sampling from these representatives. Alternatively, a second way in which we can obtain such the normalized projector is via the unitary (ideally of poly-size) that prepares the purification of $\frac{\Pi_{H_k(K)}}{\beta_k}  $. With this input being given, the estimation of the multiplicity $m_{k,\lambda}$ is straightforward, as we simply need to estimate:
\begin{align}
     q_\lambda = \Tr\Big( P_\lambda  \frac{\Pi_{H_k(K)}}{\beta_k} \Big) = \frac{m_{k,\lambda} d_\lambda    }{\beta_k}. 
\end{align}
As will be shown in greater detail later, see, e.g., Algorithm \ref{algo2} in Section \ref{sec: quantumalgorithm}, this estimation can be done by employing the block-encoding tool plus the amplitude estimation. We arrive at the following result:
\begin{theorem}
\label{thm2}
Let $G$ be a simplicial symmetry with action on the complex $K$ having $n$ vertices as defined, and a $k \in \mathbb{Z}$ ($k \leq n$) of interest. Provided a procedure of $\text{poly}(n)$-complexity that prepares the density state $ \frac{\Pi_{H_k(K)}}{\beta_k}$, then, under the same promises as Thm.~\ref{thm1}, there is a quantum algorithm of complexity
    $$ \mathcal{O}\left(  \text{poly}(n) \frac{\alpha^2 }{ \epsilon^2}   \right) \text{with} \   \alpha := \sum_{g \in G} \Big|\frac{1}{|G|}d_\lambda \xi^*_{\lambda}(g)\Big| $$
    that returns an estimation of $q_\lambda$ with an additive accuracy $\epsilon$, i.e., returning $\hat{q_\lambda}$ s.t. $|\hat{q_\lambda}- q_\lambda   | \leq \epsilon$. 

    If $\beta_k >0$ is known, then choosing $\epsilon = \delta \frac{d_\lambda m_{k,\lambda}}{\beta_k}$ yields an estimation of $m_{k,\lambda}$ with a multiplicative accuracy $\delta$, i.e., an estimate $\hat{m}_{k,\lambda}$ s.t. $| \hat{m}_{k,\lambda}  - m_{k,\lambda} | \leq \delta m_{k,\lambda}$.
\end{theorem}

\subsection*{Worst-case hardness of Prob.~\ref{prob1} and Prob.~\ref{prob2}}
In the above, we have described two approaches to detect the sector $\lambda$ and estimate the corresponding multiplicity $m_{k,\lambda}$. These algorithms achieve polynomial complexity under suitable gaps and overlap promises, which means that they do not offer unconditioned, generic poly-time solutions. This motivates us to ask how hard it is to solve these problems in the worst case. To our surprise, the answer turns out to be very simple and straightforward from the fundamental decomposition theorem. Consider a clique complex $K$ and some simplicial symmetry $G$. Then, as we mentioned, there is the following intrinsic relation between homology and irreducible components $H_k \cong \sum_{\lambda} V_\lambda \otimes \Cbb^{m_{k,\lambda}}$, which implies that $\beta_k = \sum_\lambda d_\lambda m_{k,\lambda}$. For a specific $\lambda$, if it exists, apparently we have $\beta_k \geq d_\lambda m_{k,\lambda}$. Given a clique-homology instance $L$, take two disjoint copies of its graph, with clique complex $K=L\sqcup L$. Let $C_2$ exchange the copies. Its sign subspace in $H_k(K;\mathbb C)$ consists of the pairs $(x,-x)$ with $x\in H_k(L;\mathbb C)$, so $m_{k,\mathrm{sgn}}(K)=\beta_k(L)$. This polynomial-time construction transfers the $\mathsf{QMA}_1$-hardness of clique-homology nonvanishing~\cite{crichigno2024clique}. We emphasize again that even though the results of Thm.~\ref{thm1}, \ref{thm2} declare polynomial complexities for Prob.~\ref{prob1},~\ref{prob2}, but these only hold under suitable promises and not generically true for all simplexes, simplicial symmetries. We summarize this result in the following theorem.
\begin{theorem}
    \label{thm:complexityhardness}
    Given the clique complex of a graph, a specified simplicial $C_2$ action, and a degree $k\ge1$, deciding whether $m_{k,\mathrm{sgn}}>0$ is $\mathsf{QMA}_1$-hard.
\end{theorem}

In the following, we will discuss the prospect of quantum advantage of our algorithms by providing complexity-theoretic evidence for the impossibility of classically simulating or reproducing the outcomes of our algorithms.

\subsection*{Prospect of quantum advantage}
The results stated in Theorems \ref{thm1} and \ref{thm2} indicate that, under the gap and overlap promises, quantum computers can detect the symmetry sector and estimate the (normalized) multiplicity within polynomial complexity. Explicit chain matrices can have exponential dimension when $k$ grows with $n$.

The pure-state overlap problem admits a complexity-theoretic comparison under the same input model. Key ideas of our arguments will be provided below. \\

\paragraph{Potential advantage in detecting $\lambda$ via the first approach.} We first recall that for problem \ref{prob1}, we determine the existence of the symmetry-sector $\lambda$ by examining the overlap between $H_k(K)$ and $V_\lambda \otimes \Cbb^{m_{k,\lambda}}$, e.g., $ \Tr\big( P_\lambda \ket{\psi}\bra{\psi} \big) $ for some $\ket{\psi} \in H_k(K)$. In Section \ref{sec: quantumadvantage}, we formulate a corresponding decision problem, called \textit{symmetry-resolved harmonic-overlap}. Given an efficient classical description of the unitary preparation of $\ket{\Psi} \in C_k(K)$ and of the projector $\Pi_{H_k(K)}$, this problem asks to decide whether $\big|\big| P_\lambda \Pi_{H_k(K)} \ket{\Psi} \big|\big|^2$ is greater or equal, or lower or equal than a chosen threshold, say $\frac{2}{3}$ and $\frac{1}{3}$, respectively. By defining $\ket{\psi} := \Pi_{H_k(K)} \ket{\Psi}$, then:
$$ \big|\big| P_\lambda \Pi_{H_k(K)} \ket{\Psi} \big|\big|^2 = \Tr \Big( P_\lambda \Pi_{H_k(K)} \ket{\Psi} \bra{\Psi} \Pi_{H_k(K)}^\dagger \Big)$$
which is equal to $q = \Tr\big( P_\lambda \ket{\psi}\bra{\psi} \big) $. As we mentioned, under the premises stated in Thm.~\ref{thm1}, the estimation of the quantity $\Tr\big( P_\lambda \ket{\psi}\bra{\psi} \big)$ (via Algorithm \ref{algo1}) has polynomial complexity. Apparently, the same output from such the estimation can be used to solve the symmetry-resolved harmonic-overlap problem in polynomial time. In the same section, by incorporating the techniques introduced in \cite{gyurik2024quantum, king2024gapped} and introducing a modified logical-qubit encoding strategy, we will prove the following:
\begin{theorem}
\label{thm3}
    The symmetry-resolved harmonic-overlap problem: provided an efficient unitary preparation of $\ket{\Psi} \in C_k(K)$, determining whether $\big|\big| P_\lambda \Pi_{H_k(K)} \ket{\Psi} \big|\big|^2$, or $q = \Tr\big( P_\lambda \ket{\psi}\bra{\psi} \big))   \geq \frac{2}{3}$ or $\leq \frac{1}{3}$ is $\mathsf{\mathsf{BQP}}$-complete.
\end{theorem}
This result implies that the output $\Tr\big( P_\lambda \ket{\psi}\bra{\psi} \big)$ cannot be classically reproduced in polynomial time; otherwise, the same procedure can be used to classically solve any $\mathsf{\mathsf{BQP}}$ instance with polynomial complexity. In particular, a deterministic polynomial-time algorithm for this problem would imply $\mathsf{P}=\mathsf{BQP}$. At the same time, the same reasoning leads to the conclusion that our quantum algorithm is also immune to classical dequantized/randomized algorithms, unless $\mathsf{\mathsf{BPP}} = \mathsf{BQP}$.

Theorem~\ref{thm3} shows that predicting the symmetry-sector weight of a
circuit-prepared harmonic state is BQP-complete even for an explicit
family of clique complexes with a fixed $\mathbb{Z}_2$ action and a
top-degree Laplacian gap of $2$. Since $G = \mathbb{Z}_2$,  For each logical input size $N$, the complex and its symmetry action are independent of the circuit $U$,
and the trivial and sign sectors each occupy exactly half of the
top-degree harmonic space. What varies with $U$ is the weight of the
prepared state in the sign sector. Under the encoding $S$ constructed
in Appendix~B, this weight satisfies $\|P_{\mathrm{sgn}} S U|0^N\rangle\|^2 = p_{\mathrm{acc}}(U)$,
where $p_{\mathrm{acc}}(U)$ is the probability of measuring $1$ on
the output qubit of $U$. Thus, even when the sector multiplicities
are known exactly, a classical randomized polynomial-time algorithm
that distinguishes sector weights at least $2/3$ from those at most
$1/3$ on all promised inputs would imply $\mathrm{BPP}=\mathrm{BQP}$.\\

Algorithm~\ref{algo3} estimates the sector weight averaged over the input ensemble. Theorem~\ref{thm:encoded-average} establishes $\mathsf{DQC1}$-hardness for the sector overlap of an encoded logical one-clean-qubit input.

\paragraph{Potential advantage in estimating multiplicity $m_{k,\lambda}$.} For problem \ref{prob2}, we estimate the (normalized) multiplicity by estimating the trace $\Tr\Big( P_\lambda  \frac{\Pi_{H_k(K)}}{\beta_k} \Big) $. In Section \ref{sec: quantumadvantage}, we formulate a corresponding decision problem called \textit{symmetry-resolved mixed-state overlap problem}, which asks to decide whether $ \Tr\Big( P_\lambda  \frac{\Pi_{H_k(K)}}{\beta_k} \Big)$  is greater than $\frac{2}{3}$ or lower than $\frac{1}{3}$, given the efficient classical description of unitary circuit that prepares the purification of the mixed-state $ \frac{\Pi_{H_k(K)}}{\beta_k}$. Under the promises as mentioned in Thm.~\ref{thm2}, the estimation of $\Tr\Big( P_\lambda  \frac{\Pi_{H_k(K)}}{\beta_k} \Big) $ (via Algorithm \ref{algo2}) can be done in polynomial-time, for which the outcome can be used to solve the symmetry-resolved mixed-state overlap problem in poly-time. By employing the same technique as in the proof of Thm.~\ref{thm3}, we will prove in Section \ref{sec: quantumadvantage} that:
\begin{theorem}
    \label{thm4}
    The symmetry-resolved mixed-state overlap problem: let $K$ be a simplicial complex of interest, provided an efficient unitary preparation of the purification of $ \frac{\Pi_{H_k(K)}}{\beta_k} $, deciding whether $ q_\lambda = \Tr\Big( P_\lambda  \frac{\Pi_{H_k(K)}}{\beta_k} \Big) \geq \frac{2}{3}$ or $\leq \frac{1}{3}$ is in $\mathsf{BQP}$. 
\end{theorem}
This result is slightly weaker than the previous one in Thm.~\ref{thm3}, as it lacks the completeness property. To our knowledge, the best-known classical algorithm for this symmetry-resolved mixed-state overlap problem has complexity $\mathcal{O}\big( \dim C_k(K) \big)$, which can be exponentially large in the number of vertices $n$. Additionally, as far as we know, it is unknown whether this problem is in $\mathsf{BPP}$. Therefore, to some extent, the result above provides a relatively compelling complexity-theoretic support for the advantage of our algorithm underlying Thm.~\ref{thm2} (see e.g., Algo.~\ref{algo2}). 

\subsection*{Some extensions and outlook} 
The above overview of our proposed methods and the corresponding key results have shown that, in the worst case and most generic input, both Prob.~\ref{prob1} and Prob.~\ref{prob2} are hard to solve for clique complexes (Thm.~\ref{thm:complexityhardness}). However, under appropriate promises, quantum computers can efficiently estimate the quantity $q, q_{average}, q_\lambda$ as defined, which in turn yield efficient solutions (Thm.~\ref{thm1},~\ref{thm2}) to interesting problems \ref{prob1} and~\ref{prob2} from equivariant homology. The conditional classical lower bound from Thm.~\ref{thm3} applies to the pure-state overlap problem. Remarkably, not only can solve Prob.~\ref{prob1} and \ref{prob2} as discussed, our insights and the proposed quantum algorithms underlying Thm.~\ref{thm1} and \ref{thm2} can also be extended in various ways. Below, we briefly summarizeummarize the key ideas of three specific extensions and leave more concrete detail to Section \ref{sec: extension}. \\

\paragraph{Persistent equivariant homology.} Recall that regarding Prob.~\ref{prob1} above, given the action of a simplicial symmetry $G$ on the simplex $K$, which induces the action on the homology space $H_k(K)$. In this context, we only care about a single simplex $K$, and focus on determining whether the symmetry-sector $\lambda$ exists. In typical TDA contexts, a filtration of complexes, or a sequence of nested complexes $K_1 \subseteq K_2 \subseteq .... \subseteq K_m$ is usually of interest. Instead of Betti numbers, which quantify those ``holes'' at a single complex level, one is interested in the so-called persistent Betti numbers, which concern those ``holes'' that persist through the filtration. This belongs to a general subject of persistent homology theory. Motivated by this, as the first extension, we expand the scope of Problem \ref{prob1} to the persistent realm, i.e., persistent equivariant homology. Consider a simple nested sequence of two complexes $K_1 \subseteq K_2$. Our interest now is to examine whether the symmetry-sector $\lambda$ persists from $K_1$ to $K_2$, which can then be extended to multiple filtrations $K_2 \subseteq K_3, K_3 \subseteq K_4$, etc. Such persistence of symmetry-sectors will provide additional insight about the symmetry-resolved properties of a filtration of complexes, adding extra topological features aside from persistent Betti numbers. In Section \ref{sec: extension}, we show that by employing the same insight as well as related techniques as the algorithm underlying Thm.~\ref{thm1}, the persistence of $\lambda$ in the filtration $K_1 \subseteq K_2$ can be determined within the polynomial complexity. In particular, the same reasoning from Thm.~\ref{thm3} can be used to provide the complexity-theoretic support for the advantage of determining persistence of those symmetry-sectors.  \\

\paragraph{Testing triviality of action.} As a second extension, we recall that in the above, we have considered a simplicial symmetry $G$ acting on the complex $K$ (or a filtration of complexes as in the previous paragraph). Now, instead of focusing on the symmetry-resolved properties of $H_k(K)$, we are interested in whether $G$ has trivial action on $H_k(K)$. By definition, if $G$ has a trivial action on $H_k(K)$, then for each element $g \in G$ and $\ket{\psi} \in H_k(K)$, it holds that $\rho(g) \ket{\psi} = \ket{\psi}$. As such, evaluating the overlap $\bra{\psi}\rho(g) \ket{\psi}$ (for all elements $g \in G$) is sufficient to determine whether $G$ has a trivial representation on $H_k(K)$. This can be done using similar techniques as the procedure underlying Thm.~\ref{thm1}, see, e.g., Section \ref{sec: extension} for a more detailed and formal description of the algorithm.\\

\paragraph{Alternative route for finding Betti numbers.} As a third extension, we curiously ask the following question: \textit{instead of examining the symmetry-resolved properties from the suitable description or access to the (known) homology spaces $H_k(K)$, can we find Betti numbers from the symmetry-resolved data ?} Finding Betti numbers from the description of the simplicial complex is a popular problem in TDA. In fact, a majority of previous quantum TDA work \cite{lloyd2016quantum, berry2024analyzing, ubaru2021quantum, nghiem2023quantum, hayakawa2022quantum, mcardle2022streamlined, nghiem2025new} focuses on developing quantum algorithms for this problem. A standard route to find Betti numbers (in both classical and quantum literature) is via the dimension of the kernel of the Laplacian. A different approach based on cohomology theory to find Betti numbers (of a certain kind of simplicial complex, namely, triangulated manifold) is presented in \cite{nghiem2023quantum}. In \cite{nghiem2025new}, an approach is presented that focuses on testing linear independence between different elements of the homology space/group of interest. Here, we observe that Betti numbers can also be found via the symmetry-resolved information, based on the relation $\beta_k = \sum_\lambda d_\lambda m_{k,\lambda}$. The first route we come up with is based on the algorithm of Thm.~\ref{thm1} -- the symmetry-sector detector. If the action $G$ on the simplex $K$ has the property that, for a specific $k$ of interest, if $\lambda$ exists, then $m_{k,\lambda}= 1$; otherwise it is zero. Then, we can use the result of Thm.~\ref{thm1} to detect all the existing sectors $\lambda$. Then the $k$-th Betti number $\beta_k$ can be found as $ \sum_{\text{existing } \lambda  } d_\lambda $. As the second route, we observe that the true output of the algorithm underlying Thm.~\ref{thm2}, see e.g., Algorithm~\ref{algo2} in Section \ref{sec: quantumalgorithm}, is the quantity $q_\lambda = \frac{m_{k,\lambda} d_\lambda }{ \beta_k}$. Now, instead, if for a sector $\lambda$ (assuming its existence), we know the value of $m_{k,\lambda}$ (instead of $\beta_k$ as we assumed in Thm.~\ref{thm2}), then from the estimation of $q_\lambda$, we can infer the  value of $\beta_k$. Therefore, under the same input assumptions as mentioned in Thm.~\ref{thm2}, plus the knowledge of $m_{k,\lambda}$, the value of $\beta_k$ can be estimated; see, e.g., Section \ref{sec: extension} for a more detailed discussion. \\

\paragraph{Outlook.} The results and discussions above have shown that quantum computers can efficiently solve interesting problems arising from equivariant homology. For the promised pure-state harmonic-overlap problem, a randomized polynomial-time classical algorithm would imply $\mathsf{BPP}=\mathsf{BQP}$. In particular, in Section \ref{sec: prosepctapplication}, we will provide an in-depth description of some promising applications of equivariant homology, ranging from physics to molecular studies. All in all, it shall be established that equivariant homology is a fascinating and convincing arena for quantum advantage, while unlocking the new possibility for quantum computers to deliver useful real-world applications. In the following, we will proceed to a more detailed construction of our proposed quantum algorithms (Section~\ref{sec: quantumalgorithm}), as well as their extensions to solving related problems (Section \ref{sec: extension}) and concrete applications (Section \ref{sec: prosepctapplication}).

\section{QUANTUM ALGORITHM}
\label{sec: quantumalgorithm}

\subsection*{Block-encoding recipes}
\paragraph{Block-encoding and quantum singular value transformation (QSVT) \cite{gilyen2019quantum}.} A unitary $U$ is said to be a $(\alpha, a, \epsilon)$-encoding of a matrix $A$ if 
$$\left[\bra{0}^{\otimes a} \otimes \Ibb\right] U \left[\ket{0}^{\otimes a}\otimes \Ibb\right] = \frac{\Tilde{A}}{\alpha}$$ 
and $\|\Tilde{A}-A \|_{o} \leq \epsilon$ ($\|.\|_o$ denotes the operator norm), so that $U = \begin{pmatrix}
    \frac{\tilde{A}}{\alpha} & \cdot \\
    \cdot & \cdot
\end{pmatrix}$. Given the block-encoding $U_1,U_2$ of operators $A_1, A_2$, there are arithmetic operations involving them. For example, the block-encoding of $A_1A_2$ (product Lemma \ref{lemma: product}), $\alpha A_1 +\beta A_2$ (linear combination Lemma \ref{lemma: linearcombination}), $A_1 \otimes A_2$ (tensor product \cite{camps2020approximate}) can be constructed with a single use of $U_1,U_2$ plus their adjoints and controlled versions. A more formal statements of these block-encoding recipes can be found below. 

\begin{lemma}[Product of block-encoded operators; Lemma 53 of \cite{gilyen2019quantum}]
\label{lemma: product}
If $U$ is an $(\alpha, a, \delta)$-block-encoding of a $s$-qubit operator $A$, and $V$ is a $(\beta, b, \epsilon)$-block-encoding of a $s$-qubit operator $B$, then $(I_b \otimes U) (I_a \otimes V)$ is an $(\alpha \beta, a+b, \alpha \epsilon+ \beta \delta)$-block-encoding of $AB$.
\end{lemma}

\begin{lemma}[Linear combination of block-encoded operators; Lemma 52 of \cite{gilyen2019quantum}]
    \label{lemma: linearcombination}
    Let $A = \sum_{j=1}^m y_j A_j$ be an $s$-qubit operator and $\epsilon\in \Rbb_+$. Suppose that $(P_L,P_r)$ is a $(\beta, b, \epsilon_1)$-state preparation pair for $y$, $W = \sum_{j=0}^{m-1} \ket{j}\bra{j} \otimes U_j + \big( (I - \sum_{j=0}^{m-1}  \ket{j}\bra{j}) \otimes I_a \otimes I_b \big) $ is an $s+a+b$ qubit unitary such that for all $j \in 0,1,...,m$ we have that $U_j$ is an $(\alpha, a, \epsilon_2)$-block-encoding of $A_j$. Then we can implement a $(\alpha\beta, a+b, \alpha \epsilon_1 + \alpha \beta \epsilon_2)$-block-encoding of $A$, with a single use of $W, P_R, P_L^\dagger$.
\end{lemma}

One of the central tool of QSVT framework is the polynomial transformation of block-encoded operators:
\begin{lemma}
\label{lemma: qsvt}[\cite{gilyen2019quantum} Theorem 56]
Suppose that $U$ is an
$(\alpha, a, \epsilon)$-encoding of a Hermitian matrix $A$. (See Definition 43 of~\cite{gilyen2019quantum} for the definition.)
If $P \in \mathbb{R}[x]$ is a degree-$d$ polynomial satisfying that
\begin{itemize}
\item for all $x \in [-1,1]$: $|P(x)| \leq \frac{1}{2}$,
\end{itemize}
then, there is a quantum circuit $\tilde{U}$, which is an $(1,a+2,4d \sqrt{\frac{\epsilon}{\alpha}})$-encoding of $P(A/\alpha)$ and
consists of $d$ applications of $U$ and $U^\dagger$ gates, a single application of controlled-$U$ and $\mathcal{O}((a+1)d)$
other one- and two-qubit gates.
\end{lemma}

\subsection*{Other recipes}

\paragraph{Encoding of simplexes.} While we have described the encoding earlier, here, for completeness, we recall the procedure. Similarly to previous quantum TDA algorithms, we encode the simplexes into the computational basis. Let $v_0,v_1,...,v_n$ be the $n$ vertices of $K$ and consider the $n$-qubit system $\mathcal{H} = (\Cbb^2)^{\otimes n}$. A $k$-simplex $\sigma_k$ is encoded in a computational basis state $\ket{j_1j_2...j_n} \equiv \ket{\sigma_k}$ of $\mathcal{H}$, with Hamming weight $k+1$, where the position of bit ``1'' matches the vertex index of those vertices of $\sigma_k$, e.g., if a vertex $v_i$ is in $\sigma_k$ then the $i$-th bit $j_i$ of $\ket{\sigma_k}$ is 1; otherwise it is 0.   \\

\paragraph{Unitary representation of $G$ over $\mathcal{H}:=\mathbb{C}^{\otimes n}$ and $H_k(K)$. } We recall that $G$ permutes the (subset of) vertices $v_0,v_1,...,v_n$ of the complex $K$. Because each vertex is directly encoded into the qubit, with $`1'$ at the $i$-th bit position indicating the presence of the vertex $v_i$, the permutation of the vertices is essentially the swapping of qubits. However, a simplex is also defined with orientation. So, depending on the sign of the permutation, we also need to include the corresponding phase to the resultant state that encodes the simplex (with vertices permuted). Therefore, for a permutation $g$, its representation over $\mathcal{H}$ consists of the SWAP gates plus possibly phase gate enacting on corresponding qubits. $\rho(g)$ is thus a unitary. For example, consider the simplex with 4 vertices $v_0,v_1,v_2,v_3$ and $g$ moves the vertices as following: $v_1 \longrightarrow v_2 \longrightarrow v_3 \longrightarrow v_1$. Then the representation $\rho(g)$ of $g$ over $\mathcal{H}$ consists of three SWAP gates: the first one swaps the second and third qubit, the second one swaps the third and forth qubit, while the third one swaps the forth and second qubit. Generalization to complex with higher number of vertices and quantum circuit with more qubits is straightforward. Because this representation induces an action on the homology group $H_k(K)$ as we discussed previously, so $\rho(.)$ is also a representation of $G$ over $H_k(K)$.\\

\paragraph{Input model.} For Problem \ref{prob1}, the input to us is the oracle that can verify the inclusion of simplexes. For a given $k$, the oracle $O_k$ acts as follows:
\begin{align}
    O_k \ket{\sigma_k} \ket{0} = \ket{\sigma_k} \ket{1/0}
\end{align}
where $\ket{1/0}$ depends on whether $\sigma_k \in K$ or not. The realization of this oracle is given in \cite{lloyd2016quantum} (which uses quantum random access memory that stores the pairwise distances between vertices) and in \cite{berry2024analyzing} (which uses Toffoli gates plus the classical database storing the edges). The gate complexity of each method is $\mathcal{O}(k^2), \mathcal{O}(|E|)$ (where $|E|$ is the number of edges in $K$, which is at most $\frac{1}{2}n(n-1) =\mathcal{O}(n^2)$), respectively. Thus, it is efficient to realize this oracle in practice. 

For the Problem \ref{prob2}, we also need the following input in order to specify  $H_k(K)$: an efficient procedure that prepares the purification of $\frac{\Pi_{H_k(K)}}{\beta_k}$ -- which is the projector, normalized by the dimension, onto the homology space $H_k(K)$. Subsequently, we will also discuss a way to achieve this procedure, motivated by the work \cite{gyurik2024quantum}. We also comment on the necessity of having this particular input access to probe the Problem \ref{prob2}.  \\

\paragraph{Block-encoding of the boundary operator $\partial_k$. } The most efficient procedure for block-encoding $\frac{1}{n}\partial_k$ is given in \cite{berry2024analyzing}. More specifically, given the oracle $O_k$ as described above, there is a quantum circuit of gate complexity $\mathcal{O}(n)$ plus $\mathcal{O}(1)$ use of the oracle $O_k$, which is a $(n,a, 0)$-encoding of $\partial_k$ (where $a=\mathcal{O}(1)$ is ancilla qubits).\\

\paragraph{Block-encoding of the Laplacian $\Delta_k$. } From the block-encoding of $\partial_k$ and $\partial_{k+1}$, we can construct the block-encoding of the Laplacian $\Delta_k$ as follows. First we use Lemma \ref{lemma: product} to construct the $(n^2, a, 0)$-encoding of $\partial_k^\dagger \partial_k$ and of $\partial_{k+1}\partial_{k+1}^\dagger$. Then we use Lemma \ref{lemma: linearcombination} to construct the $(2n^2, a, 0)$-encoding of $ \partial_k^\dagger \partial_k + \partial_{k+1}\partial_{k+1}^\dagger$, which is exactly $\Delta_k$. Because Lemma \ref{lemma: product} and Lemma \ref{lemma: linearcombination} use the block-encoding of $\partial_k,\partial_{k+1}$ two times each, then the gate complexity of the block-encoding of $\frac{1}{2n^2} \Delta_k$ is $\mathcal{O}(n)$, plus $\mathcal{O}(1)$ use of the $O_k,O_{k+1}$.

\subsection*{Detecting symmetry-sector $\lambda$: the first approach}
First, we recall that the simplicial symmetry group $G$ is isomorphic to the symmetric group $S_m$ (where $m < n$). In this work, we treat $m =\mathcal{O}(1)$ for simplicity, as the choice of simplicial symmetry is independent of the complex. Because $G \cong S_m$, the symmetry-sector $\lambda$ is in fact, the partition of $m$, $\lambda \vdash m$, and the irreducible representations of $G$ is the Specht modules $V_\lambda$ (see Appendix \ref{sec: overviewreptheory} for more details).

Before outlining the algorithm, we recall that for a representation of $G$ over a vector space $V$, the projector on the isotypic component $\lambda$ is:
\begin{align}
     P_\lambda = \frac{d_\lambda}{|G|} \sum_{g \in G} \xi^*_\lambda(g) \rho(g)
     \label{eqn: plambda}
\end{align}
The character $ \xi_\lambda(g)$ over the irreps $V_\lambda$ can be classically precomputed, e.g., see Ref.~\cite{murnaghan1937characters, hepler1994complexity, eugeciouglu1985algorithms}. We note that for a symmetric group $S_n$, its size is $|S_n| = n!$, so the computation of the characters of all elements of $S_n$ is costly. However, in our case, $G \cong S_m$ where $m < n$, and thus the total time to compute the characters of all elements of $G$ over all irreps of $S_m$ is $\mathcal{O}\big(|G| t(S_m)\big)$ where $|G| = m!$ and $t(S_m)$ is the total number of irreps of $S_m$. As long as $m$ is small, then both of these classical time complexities are efficient. We note that as $G$ is generally independent of the simplex, it is reasonable to assume that $m = \mathcal{O}(1)$, which implies that $|G| = \mathcal{O}(1)$. Furthermore, we point out that the dimension $d_\lambda$ is also efficiently computable.

Because each $\rho(g)$ is an implementable unitary (composed of SWAP plus phase gates), it block-encodes itself, almost by definition. Then we can use Lemma \ref{lemma: linearcombination} to build the block-encoding of the following operator:
\begin{align}
    \frac{1}{  \sum_{g \in G} \Big|\frac{1}{ |G|}d_\lambda \xi^*_{\lambda}(g) \Big| } \frac{d_\lambda}{|G|} \sum_{g \in G} \xi^*_\lambda(g) \rho(g) = \frac{P_\lambda}{\alpha}
\end{align}
where we have defined $ \alpha := \sum_{g \in G} \Big|\frac{1}{|G|}d_\lambda \xi^*_{\lambda}(g)\Big| $ for simplicity.  

From the block-encoding of $\frac{1}{2n^2}\Delta_k$, use Lemma \ref{lemma: qsvt} with the polynomial approximation of the following function: $P(x) = 1$ if $x \leq \frac{\Gamma}{2n^2}$ and $P(x) = 0$ otherwise to obtain the block-encoding of $P\big(  \frac{\Delta_k}{2n^2} \big)$, where $\Gamma$ denotes the spectral gap of $\Delta_k$. According to \cite{gilyen2019quantum}, the degree of such polynomial is $\mathcal{O}\left( \frac{2n^2}{\Gamma} \log \frac{1}{\epsilon} \right)$ where $\epsilon$ is the error of the approximation. One can see that the operator $P\big(  \frac{\Delta_k}{2n^2} \big)$ functions as a projector onto the kernel space of $\Delta_k$. The reason we need this operator will become clearer throughout the following paragraph.

The insight of the algorithm for detecting symmetry, which shall be outlined below, turns out to be simple. As $G$ acts on the homology space $H_k(K)$, according to the decomposition theorem $H_k(K) \cong \bigoplus_\lambda V_\lambda \otimes \mathbb{C}^{m_{k,\lambda}}$. Therefore, if somehow we can draw an element, say $\ket{\psi} \in H_k(K)$, then it can be decomposed into $\sum_\lambda c_\lambda \ket{\psi_\lambda}$ where $c_\lambda \in \mathbb{C}, \ket{\psi_\lambda }\in V_{\lambda} \otimes \mathbb{C}^{m_{k,\lambda}}$. The visibility promise gives a lower bound on $|c_\lambda|^2$ whenever the sector exists. Our strategy thus aims at evaluating this overlap. In order to do this, we need two things: a quantum state $\ket{\psi} \in H_k(K)$ and a projector onto $V_{\lambda} \otimes \mathbb{C}^{m_{k,\lambda}} $. As mentioned earlier in Eqn.~\ref{eqn: plambda}, the projector $P_\lambda$ onto $\lambda$-component admits a direct operator form. The procedure for block-encoding this operator, up to some scaling, was also given earlier. Regarding $\ket{\psi}$, we can assume that there is a suitable description which enables an efficient (e.g, $\text{poly}(n)$ gates) preparation unitary. This can be a reasonable input assumption because as we discussed earlier, having access to an efficient unitary that prepares a state belonging to $H_k(K)$ can thus be one reasonable way to access $H_k(K)$. However, we can directly construct this state provided the oracle $O_k$ that verifies the simplexes in $K$. We first recall that $H_k(K) \cong \ker \Delta_k$. For arbitrary $\ket{\psi_0}\in \mathcal{H}$ (which includes $C_k(K)$ as a subspace), let $\Pi_{\ker \Delta_k}$ be the projector onto the kernel of $\Delta_k$, then $\Pi_{\ker \Delta_k} \ket{\psi_0} \in \ker \Delta_k$. This implies that such the state also belongs to $H_k(K)$ and $\Pi_{\ker \Delta_k}$ is effectively $\Pi_{H_k(K)}$ -- the projector onto $H_k(K)$. Therefore, evaluating the projection of $ \Pi_{H_k(K)}\ket{\psi_0}$ onto $V_{\lambda}\otimes \mathbb{C}^{m_{k,\lambda}}$, i.e., $ P_\lambda \Pi_{H_k(K)} \ket{\psi_0}$ is sufficient. In the previous paragraph, we have described how to build the block-encoding of $P\big( \frac{\Delta_k}{2n^2} \big)$, which is exactly the projector onto $H_k(K)$. With the recipes above, we now outline the quantum algorithm for detecting the symmetry-sector $\lambda$.
\begin{method}
\label{algo1}
    The algorithm for detecting symmetry-sector $\lambda$ proceeds as follows:
    \begin{enumerate}
        \item Prepare a random $n$-qubit state $\ket{\psi_0}$ with a poly-size preparation circuit and a promise that $ \Tr \big( P_\lambda \Pi_{H_k(K)} \ket{\psi_0} \bra{\psi_0}\Pi_{H_k(K)}  \big) = \Omega \big( \frac{1}{\text{poly}(n)} \big)  $.
        \item Use Lemma \ref{lemma: product} to build the block-encoding of
        $$ \frac{P_\lambda}{\alpha} P\big(  \frac{\Delta_k}{2n^2} \big) $$
        Denote this unitary by $U_P$.
        \item Apply this block-encoding $U_P$ to the state $\ket{\bf 0}\ket{\psi_0}$ (where $\ket{\bf 0}$ are ancilla qubits required to match the dimension of $U_P$), we obtain:
        \begin{align}
            \ket{\bf 0} \frac{P_\lambda}{\alpha} P\big(  \frac{\Delta_k}{2n^2} \big)  \ket{x_0} + \ket{\rm Garbage}
        \end{align}
        where $\ket{\rm Garbage}$ is orthogonal to $ \ket{\bf 0} \frac{P_\lambda}{\alpha} P\big(  \frac{\Delta_k}{2n^2} \big)  \ket{x_0} $.
        \item Estimate the amplitude 
        \begin{align}
            q =  \big|\big| \frac{P_\lambda}{\alpha} P\big(  \frac{\Delta_k}{2n^2} \big)  \ket{x_0} \big|\big|_2
        \end{align}
        which measures the overlaps between $\ket{x_0}$ and $\frac{P_\lambda}{\alpha} P\big(  \frac{\Delta_k}{2n^2} \big)  \ket{x_0}  $. If the overlaps is nonzero then the symmetry-sector $\lambda$ exists. 
    \end{enumerate}
\end{method}

\paragraph{Complexity analysis.} The block-encoding of $\frac{1}{2n^2}\Delta_k$ has complexity $\mathcal{O}(n)$ plus $\mathcal{O}(1)$ use of the oracle $O_k$. The polynomial approximation to the function $P(.)$ that we choose to implement the projector $P\big( \frac{\Delta_k}{2n^2} \big)$ (via Lemma \ref{lemma: qsvt}) has degree $\mathcal{O}\big(  \frac{2n^2}{\Gamma} \log \frac{1}{\epsilon} \big)$ where $\epsilon$ is the approximation error and $\Gamma$ is the spectral of Laplacian $\Delta_k$. So, the gate complexity for block-encoding $P\big( \frac{\Delta_k}{2n^2} \big) $ is:
\begin{align}
    \mathcal{O}\left( \frac{2n^3}{\Gamma} \log \frac{1}{\epsilon}  \right)
\end{align}
with the number of calls to the oracle $O_k$ to be $ \mathcal{O}\left(\frac{2n^2}{\Gamma} \log \frac{1}{\epsilon} \right) $. 

Now we examine the cost for block-encoding $\frac{P_\lambda}{\alpha}$, which is built from using Lemma \ref{lemma: linearcombination} with the unitaries $\{ \rho(g) \}_{g \in G}$. Each $\rho(g)$ consists of SWAP gates between qubits. Assuming that $g$ permutes at most $M$ objects, and thus there are at most $M$ SWAP gates. Thus, the maximum gate cost among $\{ \rho(g) \}_{g \in G}$ is exactly $M$. So, the total gate cost for building the block-encoding of $\frac{P_\lambda}{\alpha} $ is $\mathcal{O}\left( |G| M \right)$. 

Since the random state $\ket{\psi_0}$ can be arbitrary, it is safe to assume that the preparation cost is $\mathcal{O}(1)$. So, the total gate complexity for block-encoding 
$$  \frac{P_\lambda}{\alpha} P\big(  \frac{\Delta_k}{2n^2} \big)$$
is thus
\begin{align}
    \mathcal{O}\left( |G| M + \frac{2n^3}{\Gamma} \log \frac{1}{\epsilon}   \right)
\end{align}
The final step is to estimate the amplitude via amplitude estimation primitive, which can be done using the recent method in \cite{berry2024analyzing} for slightly better efficiency. By an abuse of notation, we choose $\epsilon$ to be the desired accuracy in the amplitude estimation. The total gate complexity for revealing the desired overlaps is:
\begin{align}
     \mathcal{O}\left(  \Big( |G| M + \frac{2n^3}{\Gamma} \log \frac{1}{\epsilon} \Big) \frac{1}{\epsilon}  \right)
\end{align}
Under the premise that $\Gamma$ -- the spectral gap of Laplacian $\Delta_k$ -- grows at worst inverse-polynomially in $n$, $\Omega\left( \frac{1}{\text{poly}(n)}\right)$, and $|G|,M = \mathcal{O}(1)$ are independent of $n$, the complexity above is polynomial in $n$. \\

\paragraph{Comments.} We'd like to comment on a few things. First, in the above, we have drawn an element of $H_k(K)$ by utilizing the property $H_k(K) \cong \ker \Delta_k$ and applying the (block-encoded) projector $\Pi_{H_k(K)}$ to some initial state $\ket{\psi_0}$. Still, if instead we have a direct (and efficient) means to prepare $\ket{\psi}\in H_k(K)$, then the Algorithm \ref{algo1} can be simplified. We then only need to begin with the state $\ket{\psi}$, apply the block-encoding of $\frac{1}{\alpha}P_\lambda$ to it, and then proceed to estimate the overlap as outlined in Algorithm \ref{algo1}.

Second, if somehow $\ket{\psi}$ (if we are provided with a direct means to prepare) or $\Pi_{H_k(K)} \ket{\psi_0}$ (if we are given the simplex-verification oracle) lies within the kernel of $P_\lambda$, then the overlap is zero despite the fact that the symmetry-sector $\lambda$ exists. Therefore, in principle, our algorithm is only effective when there is a promise that $\ket{\psi}$ (or $\Pi_{H_k(K)} \ket{\psi_0}$) has nontrivial overlap with the subspace  $V_\lambda \otimes C^{m_{k,\lambda}}$, if the symmetry type $\lambda$ exists at all. Moreover, the final step uses amplitude estimation primitive to evaluate the overlap, which requires a chosen precision. In practice, the algorithm above cannot efficiently distinguish between a zero amplitude and an exponentially small amplitude, e.g., of order $\mathcal{O}( \frac{1}{\exp (n)})$. Otherwise, we would need an exponentially small precision, which incurs a large overhead. As such, to achieve a polynomial-time complexity, apart from the promise mentioned earlier, an additional promise is required that the overlap between the $\lambda$-isotypic subspace (if this type of symmetry exists) and $\ket{\psi}$ (or $\Pi_{H_k(K)} \ket{\psi_0}$) is sufficiently large, e.g., $\Omega\big( \frac{1}{\text{poly}(n)}  \big)$. Thus, if the sector is present and
\[ \|P_\lambda\ket{\psi}\|^2\ge\eta,\quad \eta\ge 1/\mathrm{poly}(n). \]
then our quantum algorithm can effectively and efficiently detect the symmetry-sector $\lambda$. These are also what we have included as promises in the Theorem \ref{thm1}. Without these promises, our algorithm might falsely detect the existence of symmetry-sectors. Even if it truly detects, it might has exponential complexity. 

\subsection*{Second approach for symmetry-sector $\lambda$ detection  }
The above approach features one way to detect the sector $\lambda$. Recall that this approach takes input as either a $n$-qubit unitary $U$ such that $U\ket{0^n}  = \ket{\psi} \in H_k(K)$ or the simplex-verification oracle, from which we can build the (block-encoding of) projector $\Pi_{H_k(K)}$. Then one applies this projector to some initially random state $\ket{\psi_0}$ to obtain $\ket{\psi} \in H_k(K)$. The overlap $\Tr ( P_\lambda \ket{\psi} \bra{\psi})$ is then an indicator of the existence of the symmetry-sector $\lambda$, which can be efficiently estimated (under suitable promises).

Here, we introduce another approach, which extends from the one above. Instead of looking at $\Tr ( P_\lambda \ket{\psi} \bra{\psi})$, we look at the average:
\begin{align}
   q_{average} = \frac{1}{2^{n-1}} \sum_{i=1}^{2^{n-1}} \Tr \big( P_\lambda \ket{\zeta_i}\bra{\zeta_i} \big)
\end{align}
where each $\ket{\zeta_i} \in H_k(K)$. Clearly, this quantity can be used to detect whether $P_\lambda$ exists, because a nonzero value of this quantity indicates that there is at least one term among $P_\lambda \ket{\zeta_i}\bra{\zeta_i}$ being nonzero, which implies that $\lambda$ exists. 

In order to generate the density state $ \frac{1}{2^{n-1}} \sum_{i=1}^{2^{n-1}} \ket{\zeta_i}\bra{\zeta_i} $, we propose the following. Let $U$ be some $n$-qubit unitary of polynomial size, then we have: 
\begin{align}
\begin{split}
     &\frac{1}{2^{n-1}} \sum_{i=1}^{2^{n-1}} \Pi_{H_k(K)}U \big( \ket{0}\bra{0}\otimes \ket{i}\bra{i}  \big) U^\dagger \Pi_{H_k(K)} \\ 
    &= \frac{1}{2^{n-1}} \sum_{i=1}^{2^{n-1}} \Pi_{H_k(K)} U \ket{0}\ket{i} \bra{0}\bra{i} U^\dagger \Pi_{H_k(K)} \\
    &=  \frac{1}{2^{n-1}} \sum_{i=1}^{2^{n-1}} \ket{\zeta_i}\bra{\zeta_i}
\end{split}
\end{align}
where we have defined $\ket{\zeta_i} := \Pi_{H_k(K)} U \ket{0}\ket{i}$, which belongs to the space $H_k(K)$. The algorithm for detecting $\lambda$ via this approach proceeds as follows.
\begin{method}
    \label{algo3}
    Let $U$ be a $\text{poly}(n)$-size $n$-qubit quantum circuit. The algorithm for detecting $\lambda$ proceeds as follows:
    \begin{enumerate}
    \item Prepare the state $\frac{1}{2^{n-1}} \sum_{i=1}^{2^{n-1}} \ket{0}\bra{0}\otimes \ket{i}\bra{i}$.
    \item Apply $U$ to it to obtain:
    \begin{align}
        \rho_U  = U \Big( \sum_{i=1}^{2^{n-1}} \frac{\ket{0}\bra{0}\otimes \ket{i}\bra{i}}{2^{n-1}} \Big) U^\dagger
    \end{align}
        \item Taking the block-encoding of $\frac{1}{\alpha }P_\lambda P\big( \frac{\Delta_k}{2n^2} \big)$ and apply it to the density state $ \ket{\bf 0}\bra{\bf 0} \otimes \rho_U$, to obtain the state:
        \begin{align}
             \ket{\bf 0}\bra{\bf 0} \otimes \frac{1}{\alpha }P_\lambda P\big( \frac{\Delta_k}{2n^2} \big) \rho_U \frac{1}{\alpha }  P^\dagger\big( \frac{\Delta_k}{2n^2} \big)P^\dagger_\lambda + \rho_{\rm Garbage} 
        \end{align}
        \item Note that $P\big( \frac{\Delta_k}{2n^2} \big) = \Pi_{H_k(K)}$. Measure the ancilla and estimate the probability of measuring $\ket{\bf 0}$. This probability is:
        \begin{align}
        \begin{split}
            P(\ket{\bf 0}) &= \frac{1}{\alpha^2}\Tr\Big( P_\lambda \Pi_{H_k(K)} \rho_U \Pi_{H_k(K)}  \Big) \\
            &= \frac{1}{\alpha^2} \Tr \Big(  P_\lambda \sum_{i=1}^{2^{n-1}} \Pi_{H_k(K)}U \big( \frac{\ket{0}\bra{0}\otimes \ket{i}\bra{i}}{2^{n-1}}  \big) U^\dagger \Pi_{H_k(K)}  \Big) \\
            &= \frac{1}{\alpha^2}\frac{1}{2^{n-1}} \sum_{i=1}^{2^{n-1}} \Tr \big( P_\lambda \ket{\zeta_i}\bra{\zeta_i} \big) \\
            &= \frac{1}{\alpha^2} q_{average}
            \end{split}
        \end{align}
        For an additive accuracy $\epsilon$ in the estimation of $q_{average}$, we need to repeat $\mathcal{O}\big(\frac{\alpha^2}{\epsilon^2}\big)$ times. 
    \end{enumerate}
\end{method}

\paragraph{Complexity analysis.} The complexity is straightforward. Let $C(U)$ be the gate complexity of $U$ (which is ideally $\text{poly}(n)$). The gate complexity of block-encoding of $P\big( \frac{\Delta_k}{2n^2} \big)$ is:
\begin{align}
    \mathcal{O}\left( \frac{2n^3}{\Gamma} \log \frac{1}{\epsilon}  \right)
\end{align}
The gate complexity of $\frac{1}{\alpha}P_\lambda$ is $\mathcal{O}(|G| M)$. 
So the total gate complexity in estimating $q_{average}$ to an additive error $\epsilon$ is:
\begin{align}
    \mathcal{O}\left( \Big( |G| M + \frac{2n^3}{\Gamma} \log \frac{1}{\epsilon}  + C(U) \Big) \frac{\alpha^2}{\epsilon^2} \right)
\end{align}
where we remind that $\alpha := \sum_{g \in G} \Big|\frac{1}{|G|}d_\lambda \xi^*_{\lambda}(g)\Big| $. This complexity is polynomial in $n$ given that $C(U)$ is polynomial in $n$, $\Gamma = \Omega \big( \frac{1}{\text{poly (n)})}\big)$ and $|G|,M = \mathcal{O}(1)$. \\

\paragraph{Comments.} Again, similar to what we have discussed below Algorithm \ref{algo1}, due to the $\epsilon$ dependence, this algorithm will be effective only when $ q_{average}$ is not exponentially small in $n$. Therefore, with the same promises as those of the effective regime of Algorithm \ref{algo1}, the algorithm above is effective and, consequently, efficient. More concretely, for each $i$, the overlap between any element of $V_\lambda \otimes C^{m_{k,\lambda}}$ and $\ket{\zeta_i}$ is at least inverse-polynomial in $n$, if the sector $\lambda$ exists at all.

\subsection*{Estimating the multiplicity $m_{k,\lambda}$}
In this problem, the input assumption includes an efficient procedure, denoted by $U_\Pi$, which prepares the density state $\frac{\Pi_{H_k(K)}}{\beta_k}$, with $\beta_k$ being preferably known. The estimation of $m_{k,\lambda} $ turns out to be simple, as we only need to evaluate the overlaps between $ P_\lambda$ and $\Pi_{H_k(K)}$. 

\begin{method}
\label{algo2}
    Let $U_\Pi$ be given and $\lambda$ be the symmetry-sector of interest. The algorithm for estimating $m_{k,\lambda}$ proceeds as follows:
    \begin{enumerate}
        \item Use $U_\Pi$ to prepare $\frac{\Pi_{H_k(K)}}{\beta_k}$.
        \item Apply the block-encoding of $P_\lambda$ to the density state $\ket{\bf 0}\bra{\bf 0}\otimes \Pi_{H_k(K)}$, we then obtain: 
        \begin{align}
            \ket{\bf 0}\bra{\bf 0} \otimes \frac{P_\lambda}{\alpha} \frac{\Pi_{H_k(K)}}{\beta_k} \frac{P^\dagger_\lambda}{\alpha}  + \rho_{\rm Garbage}
        \end{align}
        \item Measure the ancilla and estimate the probability of measuring $\ket{\bf 0}$. This probability can be shown to be:
        \begin{align}
            \text{P}(\ket{\bf 0}) = \Tr \Big( \frac{P_\lambda}{\alpha^2} \frac{\Pi_{H_k(K)}}{\beta_k}  \Big) = \frac{d_\lambda m_{k,\lambda}}{\alpha^2 \beta_k} = \frac{q_\lambda}{\alpha^2 }.
        \end{align}
        where we have defined $q_\lambda = \frac{d_\lambda m_{k,\lambda}}{ \beta_k}$. For an additive accuracy $\epsilon$ in the estimation of $\frac{d_\lambda m_{k,\lambda}}{\alpha^2 \beta_k}  $, we need to repeat $\mathcal{O}\big( \frac{1}{\epsilon^2}\big)$ times. To target a multiplicative error $\delta$ in the estimation of $m_{k,\lambda}$, we can choose $\epsilon = \frac{d_\lambda \delta}{\alpha^2 \beta_k}$. 
    \end{enumerate}
\end{method}
\paragraph{Complexity analysis.} The complexity of the above algorithm is straightforward. Let $C(U_\Pi)$ denotes the complexity of the procedure $U_\Pi$ (which is ideally $\text{poly}(n)$). The complexity of block-encoding $\frac{P_\lambda}{\alpha}$ is $\mathcal{O}\big( |G| M \big)$ as we pointed out earlier. Therefore, the total complexity in estimating $m_{k,\lambda}$ up to a multiplicative error $\delta$ is:
\begin{align}
    \mathcal{O}\left( \Big( |G| M + C(U_\Pi) \Big) \frac{\alpha^4 \beta_k^2}{d_\lambda^2 \delta^2} \right).
\end{align}
where we remind that $\alpha := \sum_{g \in G} \Big|\frac{1}{|G|}d_\lambda \xi^*_{\lambda}(g)\Big|$. This complexity is polynomial in $n$ when $C(U_\Pi)$ scales polynomially in $n$, and $|G|, M =\mathcal{O}(1)$ are independent of $n$. \\

\paragraph{Comments.} Earlier, we have mentioned that there is a way to obtain the normalized projector $ \frac{\Pi_{H_k(K)}}{\beta_k}$, which is inspired by the work \cite{gyurik2024quantum}. In \cite{gyurik2024quantum}, it is assumed that the quantum state representing a certain homology class of $H_k(K)$, or equivalently, the representative of that class, can be efficiently prepared. Here we extend this insight. Suppose that we are able to efficiently generate representatives of all distinct (and orthogonal) classes, denoted by $\ket{\Phi_0}, \ket{\Phi_1},..., \ket{\Phi_{\beta_k}}$. Then by randomly choosing each state with probability $\frac{1}{\beta_k}$, we obtain the density state:
\begin{align}
     \frac{1}{\beta_k}\sum_{i=1}^{\beta_k} \ket{\Phi_i}\bra{\Phi_i}
\end{align}
which is exactly the desired normalized projector $ \frac{\Pi_{H_k(K)}}{\beta_k}$. In this setting, we can computationally formulate the Problem \ref{prob2} with the input assumption being a suitably classical description of homology classes of $H_k(K)$, that enables the efficient preparation of all (orthogonal) quantum states corresponding to the representative of these classes. This can be a reasonable and perhaps necessary means to access $H_k(K)$, so that we can investigate how $H_k(K)$ behaves under the action of the simplicial symmetry group $G$. The reason why we think it is necessary input is because the multiplicities depend explicitly on the dimension of the vector space on which $G$ acts. Thus, in our opinion, it is necessary to know nontrivial information about homology space $H_k(K)$, particularly its dimension. We note that estimating the dimension of $H_k(K)$, and finding representatives of distinct homology classes of $H_k(K)$ for a given $K$ (with suitable input assumption) are separate problems. In fact, these problems were the main concern of previous quantum TDA works. Here, we investigate the properties of $H_k(K)$ from a different perspective by assuming knowledge about $H_k(K)$ and aim to reveal its symmetry properties under the action of the simplicial symmetry group $G$.  

Additionally, we note that the above estimate is rather the normalized multiplicity $\frac{m_{k,\lambda}}{\beta_k}$ (up to some scaling). In order to reveal the multiplicity $m_{k,\lambda}$ to some multiplicative error $\delta$, we need to choose an appropriate precision $\epsilon$ in the final sampling step. As analyzed, the final complexity depends polynomially on $\beta_k$, which implies that the algorithm would not be efficient when $\beta_k$ is exponentially large in $n$ -- the number of vertices. Therefore, our algorithm will not be efficient if the complex $K$ has large Betti number $\beta_k$, for some value of $k$ of interest. Fortunately, it was shown in \cite{schmidhuber2022complexity} that for typical complexes arising from TDA contexts, the Betti numbers are usually linear in $n$ (on average). Some studies of random complexes \cite{linial2006homological, meshulam2009homological, kahle2009topology} also reveal a threshold phenomenon -- where the homology groups vanish once the inclusion probability (for example, of an edge, triangles, etc) is higher than some relatively small value. This implies that for the dense complex regime, which is the regime of our interest, the Betti numbers are likely to be as small as at most $\text{poly}(n)$. By far, the only type of complex that has large Betti numbers is the one given in \cite{berry2024analyzing}. This kind of complex is built from the particular partite graphs, and when the number of cluster size plus nodes within cluster is sufficiently high, the Betti numbers are exponentially large. However, there is no evidence that this type of complex frequently emerges in the TDA application.

\section{EXTENSION }
\label{sec: extension}
Here, we discuss how the algorithms described above can be extended in some related directions. 
\subsection*{Persistent equivariant homology }
In the above, we considered the action of simplicial symmetry $G$ on homology space $H_k(K)$ and examined whether there is a certain symmetry-sector $\lambda$ and the corresponding multiplicity $m_{k,\lambda}$. We achieve our goal in detecting the symmetry-sector $\lambda$ by evaluating whether the overlaps between an element of $H_k(K)$ and the subspace corresponding to the $\lambda$-type are nonzero. We recall that homology spaces $\{ H_k(K) \}$ contain intrinsic topological features, e.g., the number of holes, voids, which can reveal the shape of a given complex. Persistent homology, at the same time, considers a filtration of complexes $K_1 \subseteq K_2 \subseteq \cdots \subseteq K_m$, and examines which feature persists. Short-lived features are considered to be noise, whereas persistent features are then considered true features. Thus, persistent homology yields a sounded tool for accurately capturing a faithful description of a given point cloud.

Motivated by this, we consider a particular filtration of simplexes $K_1 \subseteq K_2$ and ask which symmetry-sector $\lambda$ persists from $K_1$ to $K_2$. Before providing an answer, we introduce the so-called persistent homology space: 
\begin{align}
    H_{k}^{K_1,K_2} := \frac{ \ker \partial_k^{K_1}}{\text{im } \partial_{k+1}^{K_2} \cap  \ker \partial_k^{K_1}}
\end{align}
For a homology space $H_k(K)$, its element, which consists of equivalent $k$-cycles, is called a homology class. The dimension of $H_k(K)$ counts the number of distinct homology classes, or the number of $k$-dimensional ``holes'' in $K$. The persistent homology space $H_k^{K_1,K_2}$ contains those $k$-dimensional ``holes'', or those homology classes, that appear in $K_1$ and maintain in $K_2$. The dimension of $H_k^{K_1,K_2}$ is thus called persistent Betti number $\beta_k^{K_1,K_2}$. In reality, a more convenient way to compute this quantity is via the so-called persistent Laplacian $\Delta_k^{K_1,K_2}$, as there is a relation $H_{k}^{K_1,K_2} \cong \ker \Delta_k^{K_1,K_2}$. More detailed introduction to persistent homology theory, including more formal definitions of persistence and rigorous proofs of $H_{k}^{K_1,K_2} \cong \ker \Delta_k^{K_1,K_2} $, can be found in \cite{shen2023persistent}. 

Our strategy to find out whether the symmetry-sector $\lambda$ persists is similar to the Algorithm \ref{algo1}. Essentially, if we can somehow draw an element $\ket{\psi}$ (by abuse of notation) belonging to $H_k^{K_1,K_2}$, then we can evaluate the overlap between $\ket{\psi}$ and the subspace $V_\lambda \otimes \mathbb{C}^{m_{k,\lambda}}$. If there is no direct access to such $\ket{\psi}$, then we adapt the same strategy as we did earlier. The block-encoding of persistent Laplacian $\frac{1}{\gamma}\Delta_k^{K_1,K_2}$ (with $\gamma$ being some normalization factor) can be achieved with $\mathcal{O}\left( n^2 \right)$ gates (plus $\mathcal{O}(1)$ uses of the simplex-verification oracle) \cite{hayakawa2022quantum}. Then we can use Lemma \ref{lemma: qsvt} to obtain the block-encoding of $P\big( \frac{1}{\gamma}\Delta_k^{K_1,K_2} \big)$ with $P(.)$ now defined as: $P(x) = 1$ if $x\leq \frac{\Gamma}{\gamma}$ and 0 otherwise, where $\Gamma$, by a slight abuse of notation, now denotes the spectral gap of $\Delta_k^{K_1,K_2}$. The operator $ P\big( \frac{1}{\gamma}\Delta_k^{K_1,K_2} \big)$ functions as a projector onto the kernel of $\Delta_k^{K_1,K_2}$. Thus, for arbitrary $\ket{\psi_0}\in \mathcal{H}$, $ P\big( \frac{1}{\gamma}\Delta_k^{K_1,K_2} \big) \ket{\psi_0}$ belongs to the kernel of $\Delta_k^{K_1,K_2}$, which implies that it also belongs to $H_k^{K_1,K_2}$ due to the isomorphism between the two spaces. Therefore, we can execute a similar procedure as Algorithm \ref{algo1}, except to replace the corresponding (block-encoded) projectors. The complexity is thus asymptotically the same. Moreover, by formulating an analogous decision problem as Problem \ref{prob3}, we can show the similar $\mathsf{BQP}$-completeness result, thus establishing a complexity-theoretic support for advantage in persistent equivariant homology.

\subsection*{Simplicial symmetry with trivial action }
In the above, our attention was on how homology space $H_k(K)$ (for a given $k$) of a complex $K$ behaves under the action of some simplicial symmetry $G$. Here, we consider the following question: given a simplicial symmetry $G$, then does has trivial action on $H_k(K)$ ? A group $G$ has a trivial action over some vector space $V$ means that for any element $g \in G$, $\rho(g) = \Ibb_V$. In our case, $G$ permutes the vertices of $K$, so $G$ does not act trivially on the full space $\mathcal{H} := \mathbb{C}^{\otimes n}$, as for any $g\in G$, $\rho(g)$ is the unitary composed of SWAP gates. What we want to see is whether the induced action of $G$ on $H_K(K)$ is trivial. In order to achieve our goal, consider an element $\ket{\psi} \in H_k(K)$. If $G$ acts trivially on $H_k(K)$, then for any $g\in G$, we have $\rho(g)\ket{\psi} = \ket{\psi}$. Therefore, by estimating the overlaps between $\rho(g) \ket{\psi}$ and $\ket{\psi}$ (or equivalently the distance $||\rho(g) \ket{\psi} -  \ket{\psi}||_2 $) we can determine if $g$ acts trivially on $H_k(K)$. Repeating the procedure for all $g \in G$ thus achieves our goal. Again, the input model to us is either an efficient procedure that prepares some $\ket{\psi} \in H_k(K)$, or that we can randomize some $\ket{\psi_0}$ and then apply the projector $P\big( \frac{\Delta_k}{2n^2} \big)$ on it. With the aforementioned elements, the procedure is formally outlined below.
\begin{method}
    The algorithm for testing the triviality of $G$ proceeds as follows:
    \begin{enumerate}
        \item Prepare a random state $\ket{\psi_0}$.
        \item Use Lemma \ref{lemma: product} to build the block-encoding of:
        $$ P^\dagger\big( \frac{\Delta_k}{2n^2} \big) \rho(g) P\big(  \frac{\Delta_k}{2n^2} \big).$$
        \item Apply this block-encoding to the state $\ket{\bf 0}\ket{\psi_0}$ (where $\ket{\bf 0}$ matches those ancilla qubits required for block-encoding above), we then obtain the state:
        \begin{align}
           \ket{\theta_1} := \ket{\bf 0} P^\dagger\big( \frac{\Delta_k}{2n^2} \big) \rho(g) P\big(  \frac{\Delta_k}{2n^2} \big) \ket{\psi_0} + \ket{\rm Garbage}.
        \end{align}
        \item Prepare the state $\ket{\theta_2} :=\ket{\bf 0}\ket{\psi_0}$.
        \item Using either SWAP test or Hadamard test primitive, estimate the overlaps $ \braket{\theta_2,\theta_1}$, which is exactly
        $$ \bra{\psi_0}P^\dagger\big( \frac{\Delta_k}{2n^2} \big) \rho(g) P\big(  \frac{\Delta_k}{2n^2} \big) \ket{\psi_0} = \bra{\psi} \rho(g) \ket{\psi}$$
        \item Repeat the above procedure for all $g \in G$.
    \end{enumerate}
\end{method}
The results of all the estimation of $\bra{\psi} \rho(g) \ket{\psi} $ for all $g\in G$ can then be used to determine whether $G$ has trivial action. The complexity of this algorithm is straightforward from the analysis of Algorithm \ref{algo1}. The gate complexity of the block-encoding of $ P\big(  \frac{\Delta_k}{2n^2} \big)$ is $\mathcal{O}\left( \frac{2n^3}{\Gamma} \log \frac{1}{\epsilon}  \right)$. The gate complexity of $\rho(g)$ is $M = \mathcal{O}(1)$. Let $\epsilon$ be the additive accuracy in the overlap estimation, then the total complexity is:
\begin{align}
    \mathcal{O}\left( \frac{2n^3}{\Gamma \epsilon} \log \frac{1}{\epsilon}  \right)
\end{align}
Thus, under the promise that $\Gamma$ grows at worst an inverse-polynomial in $n$, the algorithm above has polynomial complexity.

\subsection*{Alternative way to estimate Betti numbers via symmetry-resolved data}
The above results have revealed that equivariant homology can indeed be a promising candidate for quantum advantage. By focusing on the symmetry-resolved structures resulted from an action of some simplicial symmetry group, we have shown that with an appropriate formulation with suitable inputs, quantum computers can detect symmetry-sectors as well as estimate the multiplicities with polynomial complexity. These features offer deeper insight to the homological structure of a given simplicial complex (built from a data set), going beyond the structure captured by Betti numbers. We again remind that the problem of estimating Betti numbers of a given simplicial complex is a separate problem, which were the main concerns of previous quantum TDA works \cite{lloyd2016quantum, berry2024analyzing, ubaru2021quantum, nghiem2023quantum}. 

In the above, we specify a simplicial symmetry acting on the complex, which induces an action on the homology spaces. The symmetry-resolved properties are found given a suitable input. Here, we curiously ask whether we can use insight from equivariant homology to probe the structure belonging to the ordinary simplicial homology. Specifically, given a simplicial complex, we ask if Betti numbers can be found provided the symmetry-resolved data, e.g., the existence of symmetry-sectors $\lambda$ and the multiplicities $m_{k,\lambda}$. It turns out that it is possible, and both our Algorithms \ref{algo1} and \ref{algo2} can offer means to achieve it, which we describe in the following. \\

\paragraph{First approach via Algorithm \ref{algo1}.} We recall that upon the action of simplicial symmetry $G$ on the homology space $H_k(K)$, the decomposition theorem tells us that $H_k(K) \cong \bigoplus_{\lambda } V_\lambda \otimes \mathbb{C}^{m_{k,\lambda}}$, which leads to $\beta_k = \sum_\lambda d_\lambda m_{k,\lambda}$. If for those complexes with some particular simplicial symmetry action $G$ with the property that for the $k$ of interest, $m_{k,\lambda} \in \{0,1\}$, then $\beta_k$ can be found by utilizing Algorithm \ref{algo1} to determine whether the sector $\lambda$ exists. Indeed, if $\lambda$ exists and given that $m_{k,\lambda}$ can only take the value 0 or 1, then it must be 1. Therefore, if we can determine which sectors $\lambda$ exist, then the $k$-th Betti number $\beta_k$ can be found as $\beta_k = \sum_{\text{existed } \lambda} d_\lambda$. The complexity of this procedure follows the complexity of the Algorithm \ref{algo1}, with an extra multiplication by the total number of existing symmetry-sectors.   \\

\paragraph{Second approach via Algorithm \ref{algo2}.} The outcome of the Algorithm \ref{algo2} is the normalized multiplicity up to some scaling $ \frac{d_\lambda m_{k,\lambda}}{\alpha^2 \beta_k}$. If, instead, we do not know $\beta_k$ beforehand, but we know that the sector $\lambda$ exists and its corresponding multiplicity $m_{k,\lambda}$ (and, of course, we still have the ability to prepare $ \frac{\Pi_{H_k(K)}}{\beta_k}$). Then, from the estimate of $\frac{d_\lambda m_{k,\lambda}}{\alpha^2 \beta_k} $, we can infer the value of $\beta_k$. The complexity of this approach therefore follows the complexity of Algorithm \ref{algo2}.\\

To give a relative comparison, prior quantum homology algorithms find (normalized) Betti numbers by estimating the dimension of the kernel of the combinatorial Laplacian. This approach turns out to suffer from the exponential bottleneck, as we have discussed earlier. Our approaches proposed above do not suffer from this issue. However, they require more symmetry-resolved data, which contains certain information about homology spaces under the action of some simplicial symmetry $G$. Additionally, the first approach above works only for those complexes with the property that under $G$, the multiplicities of those existing symmetry-sectors are $1$; otherwise for non-existing sectors, they are $0$. Apparently, not all simplexes have this property.

\section{COMPLEXITY-THEORETIC SUPPORT FOR QUANTUM ADVANTAGE}
\label{sec: quantumadvantage}
So far, we have proposed the quantum algorithms \ref{algo1},\ref{algo2}, which provide solutions to the formulated problems \ref{prob1}, \ref{prob2} motivated by application in equivariant homology. As mentioned elsewhere, aside from seeking new applications of quantum computers in TDA, an important objective is to find out whether genuine quantum advantage exists, which has always been an ultimate goal of the field. A popular approach to dissecting the advantage is to examine whether classical computers can efficiently simulate or reproduce the outcome of the quantum procedure of interest. In what follows, we attempt to formulate associated decision problems motivated by Algorithm \ref{algo1}, \ref{algo2}, and provide complexity-theoretic support for the fact that these algorithms, under widely-believed complexity-theoretic assumption, are immune to classical simulation and dequantization. Before proceeding, we first recall the definition of the computational complexity class $\mathsf{BQP}$, which contains decision problems solvable by a quantum computer in polynomial time with bounded error probability.
\begin{definition}[$\mathsf{BQP}$ class]
    Let $L =(L_{yes}, L_{no})$ be a promised problem. For each input instance $x$, let $C_x$ be a quantum circuit acting on $ m = \text{poly}(|x|)$ qubits $\ket{0^m}$. Define:
    \begin{align*}
        p_{accept}(x) = \bra{0^m} C_x^\dagger \big(  \ket{1}\bra{1} \otimes \Ibb_{m-1} \big) C_x \ket{0^m}
    \end{align*}
    We say that $L \in \mathsf{\mathsf{BQP}}$ if such the circuit $C_x$ exists satisfying: 
    \begin{itemize}
        \item $x \in L_{yes}$ then $p_{accept}(x) \geq \frac{2}{3} $.
        \item $x \in L_{no}$ then $p_{accept}(x) \leq \frac{1}{3} $.
    \end{itemize}
\end{definition}

\subsection*{Decision problems definition}

As analyzed above, Algorithm \ref{algo1}, as a solution to Problem \ref{prob1}, can reveal whether the symmetry-sector $\lambda$ exists within polynomial complexity, under suitable promises. We achieve our goal of detecting such the symmetry-sector $\lambda$ by exploiting the decomposition theorem -- one of the central blocks of representation theory of finite groups. The existence of some certain symmetry-sector $\lambda$ is reflected via the nontriviality of the overlap between two particular subspaces. The efficiency of estimating the desired overlap, which is also the efficiency of Algorithm \ref{algo1} as a whole, is made possible through a combination of block-encoding framework and amplitude estimation primitive. The same line of strategy was also employed in Algorithm \ref{algo3} and \ref{algo2}, respectively. 

Here, we strengthen our result by showing that classical algorithms cannot generically reproduce the same complexity when performing the procedure underlying Algorithm \ref{algo1},\ref{algo3},\ref{algo2}. In other words, under the same input assumptions, the output of all these algorithms cannot be generically efficiently simulated by any classical means. 

More formally, for Algorithm~\ref{algo1}, we formulate the, namely, \textit{symmetry-resolved harmonic-overlap problem}, as follows. 
\begin{problem}[Symmetry-resolved harmonic-overlap problem]
\label{prob3}
Consider the following: \\
    \noindent
    \textbf{Input --} 
    \begin{itemize}
        \item A succinct description of a simplicial complex $K$. 
        \item A degree $k$ of interest. 
        \item An efficient classical description of the projector $\Pi_{H_k(K)}$.
        \item A specified simplicial symmetry $G$. 
        \item An efficient classical description of the quantum circuit $U$ preparing $\ket{\Psi} \in C_k(K)$. 
    \end{itemize}
    \noindent
    \textbf{Promises --} 
    \begin{itemize}
        \item The spectral gap of the combinatorial Laplacian $\Delta_k$ grows at worst inverse-polynomially in the number of vertices of $K$.
        \item Either one of the following holds: 
        $$ q = \big|\big|  P_\lambda \Pi_{H_k(K)} \ket{\Psi}||^2 \geq \frac{2}{3} \text{ or } q \leq \frac{1}{3} $$
    \end{itemize}
    \textbf{Output --} Decide which case holds. 
\end{problem}
We note one thing that the formulation above is presented slightly differently from what we discussed in paragraph above Thm.~\ref{thm1}. However, things can be made coherent by simply identifying $\Pi_{H_k(K)} \ket{\Psi} = \ket{\psi}$, which is apparently an element of $H_k(K)$. The measurement uses the unnormalized vector $\ket{\psi}$ directly.

Regarding the Algorithm \ref{algo2}, we formulate the following decision problem:
\begin{problem}[Symmetry-resolved mixed-state overlap problem]
    \label{prob4}
    Consider the following:\\
    \noindent
    \textbf{Input --} 
    \begin{itemize}
        \item A succinct description of a simplicial complex $K$.
         \item A degree $k$ of interest. 
        \item A specified simplicial symmetry $G$. 
        \item An efficient classical description of the projector $\Pi_{H_k(K)}$.
        \item An efficient classical description of the unitary preparing the purification of $\frac{\Pi_{H_k(K)}}{\beta_k}$.
    \end{itemize}
    \noindent
    \textbf{Promises --}
    \begin{itemize}
        \item Either one of the following holds:
        $$ q_\lambda = \Tr\big( P_\lambda  \frac{\Pi_{H_k(K)}}{\beta_k} \big) = \frac{d_\lambda m_{k,\lambda}}{\beta_k} \geq \frac{2}{3} \ \text{or }   q_\lambda \leq \frac{1}{3}$$
    \end{itemize}
    \noindent
    \textbf{Output --} Decide which case holds. 
\end{problem}

\begin{problem}[Symmetry-resolved overlap of an encoded one-clean-qubit state]
    \label{prob:encoded-average}
    Consider the following:\\
    \noindent
    \textbf{Input --}
    \begin{itemize}
        \item A succinct description of a simplicial complex $K$ and a degree $k$.
        \item A simplicial action of a finite group $G$ and an irrep $\lambda$.
        \item Polynomial-size circuits for an $N$-qubit unitary $U$ and an isometry $S$ from the logical register into $C_k(K)$ with zero-initialized ancillas.
        \item Thresholds $0\le b<a\le 1$.
    \end{itemize}
    \noindent
    Let $I$ denote the identity on the last $N-1$ logical qubits and write $\Pi=\Pi_{H_k(K)}$. Set
    \begin{align*}
        \rho_U &= U\bigl(\ket{0}\bra{0}\otimes I/2^{N-1}\bigr)U^\dagger,\\
        q_\lambda^{(S)} &= \Tr\!\left(P_\lambda\Pi S\rho_U S^\dagger\Pi\right).
    \end{align*}
    \noindent
    \textbf{Promises --}
    \begin{itemize}
        \item The thresholds have inverse-polynomial separation in the input length, and either $q_\lambda^{(S)}\ge a$ or $q_\lambda^{(S)}\le b$.
    \end{itemize}
    \noindent
    \textbf{Output --} Decide which inequality holds.
\end{problem}

We prove $\mathsf{BQP}$-completeness for the pure-state harmonic overlap (Problem~\ref{prob3}) and $\mathsf{BQP}$ containment for the mixed-state overlap with a supplied purification circuit (Problem~\ref{prob4}). Theorem~\ref{thm:encoded-average} shows that the sector overlap of an encoded one-clean-qubit state (Problem~\ref{prob:encoded-average}) is $\mathsf{DQC1}$-hard.

\subsection*{Problem \ref{prob3} is $\mathsf{BQP}$-complete }
\paragraph{$\mathsf{BQP}$ containment.}
It can be seen that the quantity $q$ defined in Problem \ref{prob3} above is exactly the outcome of the Algorithm \ref{algo1}. Thus, Algorithm \ref{algo1} offers a direct solution to the above problem. Under suitable gap and overlap promises as discussed earlier, Algorithm \ref{algo1} achieves polynomial complexity. We point out that, if there is some other algorithm that outputs the answer to Problem \ref{prob3}, i.e., a binary outcome indicating which case holds in the above problem, it does not directly yield the solution to the Problem \ref{prob1}. Because even if $q \leq \frac{1}{3}$, then it can still be greater than zero and thus the symmetry-sector $\lambda$ can still exist. Therefore, even if there is an efficient solution to the above problem, it would not imply an efficient solution to the detection of the symmetry-sector $\lambda$. Conversely, if there is an efficient algorithm that returns the binary outcome indicating whether the symmetry-sector $\lambda$ exists, then this outcome would not infer the solution to the above problem. In order to dissect the quantum advantage, we will show that the procedure underlying Algorithm \ref{algo1}, especially its outcome, which offers a solution to both Problem \ref{prob1} and \ref{prob3}, cannot be efficiently estimated by classical computers. In other words, no classical algorithm can produce polynomial complexity for estimating the outcome of Algorithm \ref{algo1}. We achieve this goal by proving that the Problem \ref{prob3} is $\mathsf{\mathsf{BQP}}$-complete (see Appendix \ref{sec: proofprob3}). As full technical details of the proof of $\mathsf{\mathsf{BQP}}$-completeness shall be given in the Appendix \ref{sec: proofprob3}, below, we summarize the key intuition and steps of the proof, which is largely motivated by the technique introduced in \cite{crichigno2024clique, king2024gapped, gyurik2024quantum}.\\

\noindent
\paragraph{$\mathsf{BQP}$-hardness.}
\textit{\begin{itemize}
    \item Define $C_4$ as the unfilled square loop having 4 vertices. 
    \item Define the complex $Y_G$ as $Y_G = \bigcup_{h \in G} C_4^{(h)  }$ where the superscript $(h)$ labels the square loop according to the group element $h \in G$; and the complex $X := C_4 \cup C_4$ be the disjoint union of two square loops. 
    \item For each square loop $C_4^{(h)}$ that composes $Y_G$, define $z_h$ to be its (normalized) homology generator. The first homology space $H_1(Y_G,\Cbb)$ of $Y_G$ is thus spanned by $\{z_h \}_{h\in G}$ with coefficients $\in \Cbb$. For the complex $X$, define $z_0, z_1$ as the homology generators corresponding to each square loop $C_4$ within $X$. 
    \item Define the action of $G$ on the homology space $H_1(Y_G,\Cbb)$ as follows: $\rho(g) z_h = z_{g\cdot h}$. 
     \item Define the following elements of the homology space $H_1(Y_G,\Cbb) $:
    \begin{align}
        u_0 &= \frac{1}{\sqrt{|G|}} \sum_{h\in G} z_h \\
        u_1 &= \frac{1}{\sqrt{|G|}} \sum_{h \in G} \xi^*_\lambda(h) z_h
    \end{align}
    where $\xi^*_\lambda(h)$ is the irreducible character of the representation of $h \in G$. The above states has the following property: $P_\lambda u_1 = u_1, P_\lambda u_0 = 0$ (see Appendix \ref{sec: proofprob3} for the proof).
    \item Next, for some $N \in \mathbb{Z}$, we form the following join of complexes:
    \begin{align}
        K_{G,N} := Y_G * \underbrace{X*X*\cdots*X}_{N-1 \ times} \equiv Y_G *X^{* (N-1)}
    \end{align}
    \item In the Appendix \ref{sec: proofprob3}, by utilizing Kunneth formula, we will show the following:
    \begin{align}
      H_{2N-1} (K_{G,N},\Cbb) \cong H_1(Y_G, \Cbb) \otimes H_1(X,\Cbb)^{\otimes N-1} 
    \end{align}
    \item The central idea of the proof relies on the following encoding of logical qubit into the homology class of $K_{G,N}$, enacted by an isometry $S$:
    \begin{align}
        S \ket{b_1b_2...b_N} =u_{b_1} \otimes z_{b_2}\otimes \cdots \otimes z_{b_N} \\ \cong [u_{b_1} * z_{b_2} *  \cdots * z_{b_N}  ]
    \end{align}
    where $b_1,b_2,...,b_N \in \{0,1\}$; and the second line is the consequence of the isomorphism above. 
    \item Consider an arbitrary polynomial-size quantum circuit $U$ acting on $\ket{0^N}$, and define 
    \begin{align}
        \ket{\Psi} := SU \ket{0^N}
    \end{align}
    Essentially, this step encodes the input state $U \ket{0^N}$ to the homology classes of $K_{G,N}$. 
    \item In the Appendix \ref{sec: proofprob3}, we will prove the following:
    \begin{align}
        S^\dagger P_\lambda S = \ket{1}\bra{1}\otimes \Ibb_{N-1}
    \end{align}
    which leads to the following:
    \begin{align}
     || P_\lambda \Pi_{H_k(K_{G,N})} \ket{\Psi} ||^2 = \bra{0^N} U^\dagger \big( \ket{1}\bra{1}\otimes \Ibb_{N-1}  \big) U\ket{0^N}
    \end{align}
    The right-hand sided term is exactly the probability of obtaining $1$ upon a measurement on the first qubit of the state $U \ket{0^N}$. Since $U$ is arbitrary polynomial-size quantum circuit and $N$ is arbitrary integer, the above relation means that the probability of measuring $1$ on the first qubit is encoded in the overlaps $ || P_\lambda \Pi_{H_k(K_{G,N})} \ket{\Psi} ||^2$. This implies that the Problem \ref{prob3} is $\mathsf{\mathsf{BQP}}$-complete. 
\end{itemize}}
Given that the quantity $|| P_\lambda \Pi_{H_k(K)} \ket{\Psi} ||^2 $ can be efficiently estimated on quantum computers for a general $K$ (provided the polynomial-size quantum circuit that generates $\ket{\psi}$), the above result implies a conditional exclusion of a polynomial-time classical algorithm for Problem~\ref{prob3}. Equivalently, the Algorithm \ref{algo1} does not admit any corresponding classical algorithm with polynomial complexity, under the widely believed complexity-theoretic assumption $\mathsf{P} \neq \mathsf{BQP}$. It also reveals that the Algorithm \ref{algo1} is immune to classical dequantization/randomized algorithm, unless $\mathsf{\mathsf{BPP}} = \mathsf{BQP}$.

\begin{theorem}
\label{thm:encoded-average}
Problem~\ref{prob:encoded-average} is $\mathsf{DQC1}$-hard under polynomial-time many-one reductions.
\end{theorem}
\begin{proof}
Given a one-clean-qubit circuit $U$, take the join and sign sector from the preceding reduction. Their descriptions and the circuit for $S$ can be generated in polynomial time from $N$. Simplex membership is checked factor by factor, and $S$ is a product of $N$ constant-size encoders. Since $\Pi S=S$ and $S^\dagger P_{\mathrm{sgn}}S=\ket{1}\bra{1}\otimes I$, we obtain
\[
 q_{\mathrm{sgn}}^{(S)}=\Tr\!\left((\ket{1}\bra{1}\otimes I)\rho_U\right).
\]
This is the acceptance probability of $U$, so the reduction preserves both thresholds.

\end{proof}

\begin{remark}[Conditional $\mathsf{BQP}$ upper bound]
Suppose the input also supplies polynomial-size access circuits for Algorithm~\ref{algo1}, a known inverse-polynomial lower bound on the nonzero spectrum of $\Delta_k$, and a known polynomially bounded normalization $\alpha$ for the sector block-encoding. Under these assumptions, Problem~\ref{prob:encoded-average} belongs to $\mathsf{BQP}$.

On each trial, sample $x\in\{0,1\}^{N-1}$ uniformly, prepare $SU\ket{0,x}$, and apply the harmonic and sector filters of Algorithm~\ref{algo1}. Averaging the input density matrix over $x$ gives $S\rho_U S^\dagger$. Thus the mean joint success probability with ideal blocks is $q_\lambda^{(S)}/\alpha^2$. The assumptions above allow implementation error in this probability below $(a-b)/(8\alpha^2)$. Polynomially many independent trials suffice to estimate it to the same accuracy with probability at least $2/3$ and decide by comparison with $(a+b)/(2\alpha^2)$.
\end{remark}

\begin{remark}[One-clean-qubit input on the full chain register]
Suppose $\dim C_k(K)=2^N$ and initialize the one-clean-qubit state directly on this register. The target is then $\Tr(P_\lambda\Pi\rho_U\Pi)$, with $U$ acting on the chain register. Under the same access promises, the sampling argument above still gives a $\mathsf{BQP}$ upper bound. Whether this version is $\mathsf{DQC1}$-hard remains open. The reduction uses an encoding into a harmonic subspace, whereas the full-register initialization fixes the rank of $\rho_U$ at $\dim C_k(K)/2$.
\end{remark}

\subsection*{Problem \ref{prob4} is in $\mathsf{BQP}$}
The proof $\mathsf{BQP}$ containment of Problem \ref{prob4} turns out to be straightforward extension of the proof above. Let $U$ generally denotes the unitary (of polynomial size) preparing the purification, say $\ket{\gamma}_{1,A,B}$ of $ \frac{\Pi}{\beta_k}$, where the subscript $A,B$ denotes the two separate registers and the subscript $1$ specifically denotes the first 1-qubit register. Without loss of generality, assuming that $A$ is $(N-1)$-qubit system, $B$ is $M$-qubit system; thus, $\frac{\Pi_{H_k(K)}}{\beta_k} $ is a $N$-qubit system and $\ket{\gamma}_{1,A,B}$ is $(N+M)$-qubit system. In this notation, we have that 
\begin{align}
\begin{split}
      \frac{\Pi}{\beta_k} &= \Tr_B \ket{\gamma}_{1,A,B}\bra{\gamma}_{1,A,B} \\
      &= \Tr_B U  \ket{0^{N+M}} \bra{0^{N+M}} U^\dagger.
\end{split}
\end{align}
In particular, upon a measurement on the first qubit, the probability of measuring $1$ is:
\begin{align}
    \Tr \Big(  \big(\ket{1}\bra{1} \otimes \Ibb_{A,B} \big) \ket{\gamma}_{1,A,B} \bra{\gamma}_{1,A,B} \Big)
\end{align}
which is known to be equivalent to the same measurement on the first qubit of the density state $ \frac{\Pi}{\beta_k} $. More specifically, the probability of measuring 1 upon the measurement on the first qubit of $ \frac{\Pi}{\beta_k} $ is:
\begin{align}
    \Tr\Big(  \big( \ket{1}\bra{1} \otimes \Ibb_{A} \big) \frac{\Pi}{\beta_k}  \Big) 
\end{align}
and this is equal to:
$$ \Tr \Big(  \big(\ket{1}\bra{1} \otimes \Ibb_{A,B} \big) \ket{\gamma}_{1,A,B} \bra{\gamma}_{1,A,B} \Big)$$

\noindent
\paragraph{The encoded-circuit construction for Problem~\ref{prob4}.}
\textit{\begin{itemize}
 \item Let the complex $K_{G,N}$ be constructed above. Let $S$ be the isometry that encodes the logical qubit into the homology class of $K_{G,N}$ as in the previous (sub)section. 
    \item In the previous (subs)section, we have shown that $S^\dagger P_\lambda S = \ket{1}\bra{1}\otimes \Ibb_{N-1} $. 
    \item By abuse of notation, define 
    $$q_\lambda = \Tr\big( P_\lambda  \frac{\Pi_{H_k(K_{G,N})}}{\beta_k} \big). $$ 
    where $k = 2N-1$.  
    \item Consider the following.
    \begin{align}
    \begin{split}
    & \Tr\Big(  P_\lambda  S U \ket{0^{N+M}} \bra{0^{N+M}} U^\dagger S^\dagger \Big)  \\
          &=\Tr\Big(  P_\lambda  S U\ket{0^{N+M}} \bra{0^{N+M}} U^\dagger  S^\dagger \Big) \\
        &= \Tr \Big( S^\dagger P_\lambda  S  U \ket{0^{N+M}} \bra{0^{N+M}} U^\dagger    \Big) \\ 
        &= \Tr \Big( \big(\ket{1}\bra{1} \otimes \Ibb_{A,B} \big)U \ket{0^{N+M}} \bra{0^{N+M}} U^\dagger   \Big)  \\
        &= \Tr \Big(   \big( \ket{1}\bra{1} \otimes \Ibb_{A} \big) \frac{\Pi}{\beta_k}   \Big) \\
        &= \Tr \Big(  P_\lambda S   \frac{\Pi}{\beta_k} S^\dagger \Big) \\
        &= \Tr \Big(  P_\lambda   \frac{\Pi_{H_k(K_{G,N})}}{\beta_k}  \Big)
    \end{split}
    \end{align}
\end{itemize}}
Therefore, the ability to estimate $ \Tr \Big(  P_\lambda   \frac{\Pi_{H_k(K_{G,N})}}{\beta_k}  \Big) $ implies the estimation for 
$$ \Tr \Big( \big(\ket{1}\bra{1} \otimes \Ibb_{A,B} \big)U \ket{0^{N+M}} \bra{0^{N+M}} U^\dagger   \Big) $$
which is the probability of measuring 1 on the first qubit. As $U$ is a polynomial-size quantum circuit, this relation implies that the Problem \ref{prob4} is in $\mathsf{BQP}$.

Here we elaborate why the above deduction cannot show the $\mathsf{BQP}$-completeness of Problem \ref{prob4}, despite having a similar reasoning to the proof of Problem \ref{prob3}'s $\mathsf{BQP}$-completeness. The key reason is that the input to Problem \ref{prob3} is an arbitrary poly-size circuit that prepares $\ket{\Psi}$. Meanwhile, in Problem \ref{prob4}, the circuit needs to prepare a certain purification, or that circuit needs to have a certain support on the harmonic space $H_k(K)$ (or more precisely, $H_k(K_{G,N})$ as what we use in the proof above). This input limits the available options for the unitary and thus does not allow us to establish the completeness.

\section{PROSPECT OF APPLICATION}
\label{sec: prosepctapplication}

\subsection*{General prospect}

\paragraph{Supersymmetric quantum mechanics: symmetry-resolved
zero-energy multiplets.}
The multiplicities studied in this work admit a direct physical
interpretation in supersymmetric quantum mechanics. Consider the
graded Hilbert space
$\mathcal{H}=\bigoplus_{k\geq 0}C_k(K;\mathbb{C})$, equipped with
the inner product for which oriented simplices form an orthonormal
basis. Define the supercharge $Q=\partial$, where $\partial$ acts
as the simplicial boundary operator in each degree, and the
supersymmetric Hamiltonian
\begin{equation}
    H_{\mathrm{SUSY}}
    = Q^\dagger Q + QQ^\dagger.
\end{equation}
The chain-complex identity $\partial^2=0$ implies $Q^2=0$, while
the restriction of $H_{\mathrm{SUSY}}$ to $C_k(K;\mathbb{C})$
is precisely the combinatorial Laplacian
$\Delta_k=\partial_k^\dagger\partial_k+
\partial_{k+1}\partial_{k+1}^\dagger$. Since
\begin{equation}
    \langle\psi|H_{\mathrm{SUSY}}|\psi\rangle
    = \|Q|\psi\rangle\|^2+\|Q^\dagger|\psi\rangle\|^2,
\end{equation}
a state has zero energy if and only if it is annihilated by both
$Q$ and $Q^\dagger$. The finite-dimensional Hodge decomposition
therefore identifies the degree-$k$ zero-energy subspace
$\mathcal{G}_k:=\ker\Delta_k$ with $H_k(K;\mathbb{C})$.
This correspondence between supersymmetric zero modes and
(co)homology underlies established connections between
many-body physics and computational topology
\cite{CadeCrichigno2024}.
Suppose, moreover, that a finite group $G$ acts through
degree-preserving unitaries $U(g)$ satisfying
$U(g)Q=QU(g)$. For a simplicial action, these unitaries include
the orientation signs induced by vertex permutations.
Unitarity then implies that $U(g)$ also commutes with
$Q^\dagger$ and $H_{\mathrm{SUSY}}$, and the Hodge
identification is $G$-equivariant. Consequently,
\begin{equation}
    \mathcal{G}_k
    \cong_G H_k(K;\mathbb{C})
    \cong_G
    \bigoplus_{\lambda\in\widehat{G}}
    V_\lambda\otimes\mathbb{C}^{m_{k,\lambda}}.
\end{equation}
Thus $m_{k,\lambda}$ counts the number of independent
zero-energy multiplets transforming according to the
irreducible representation $V_\lambda$, whereas
$d_\lambda m_{k,\lambda}$ counts the individual states
in that symmetry sector. Ordinary Betti numbers determine
only the total degeneracy
$\beta_k=\sum_\lambda d_\lambda m_{k,\lambda}$; the
multiplicities additionally specify the symmetry quantum
numbers of the zero modes, such as reflection parity,
crystal momentum for a finite translation group, or
point-group representation. In particular, when
$\beta_k>0$, the normalized ground-space state
$\rho_k=\Pi_{\mathcal{G}_k}/\beta_k$ satisfies
\begin{equation}
    \operatorname{Tr}(P_\lambda\rho_k)
    =\frac{d_\lambda m_{k,\lambda}}{\beta_k}.
\end{equation}
Estimating this quantity therefore measures the population
of a symmetry sector in the maximally mixed zero-energy
manifold. This interpretation supplies a physical target
for symmetry-resolved homology algorithms, although
efficient state preparation, spectral filtering, and
resolution of small sector populations require separate
analysis; moreover, an arbitrary simplicial Laplacian
need not define a spatially local many-body Hamiltonian.\\

\paragraph{Hard-core lattice fermions as a concrete realization.}
A concrete many-body realization is provided by supersymmetric
models of spinless fermions with nearest-neighbor exclusion
\cite{HuijseSchoutens2010}.
Let $\Gamma$ be a finite graph whose vertices represent
fermionic sites, and restrict the Hilbert space to occupation
configurations containing no adjacent occupied vertices.
These configurations are the independent sets of $\Gamma$
and hence the simplices of its independence complex
$K=\operatorname{Ind}(\Gamma)$. With
$n_i=c_i^\dagger c_i$, define
\begin{equation}
    P_i=\prod_{j\sim i}(1-n_j),
    \qquad
    Q=\sum_i c_i^\dagger P_i,
    \qquad
    H=\{Q,Q^\dagger\},
\end{equation}
where the couplings have been chosen uniformly and set to
unity. The operator $P_i$ permits creation at site $i$
only when its neighbors are empty, while fermionic
anticommutation gives $Q^2=0$. Under the identification
of the ordered occupation state
$c_{i_1}^\dagger\cdots c_{i_F}^\dagger
|\mathrm{vac}\rangle$ with the oriented simplex
$[i_1,\ldots,i_F]$, the operator $Q^\dagger$ acts as the
simplicial boundary. Including the vacuum corresponds
to using the augmented chain complex, so that the
zero-energy subspace at fermion number $F$ obeys
\begin{equation}
    \mathcal{G}_F
    \cong
    \widetilde{H}_{F-1}
       (\operatorname{Ind}(\Gamma);\mathbb{C}),
\end{equation}
with an equivalent description through the cohomology
of $Q$. If $G\leq\operatorname{Aut}(\Gamma)$, its
second-quantized action, defined by
$U(g)c_i^\dagger U(g)^\dagger=c_{g(i)}^\dagger$
and an invariant vacuum, commutes with the uniform
supercharge. This action automatically includes the
fermionic signs associated with reordering occupied
sites. The homological correspondence is therefore
equivariant, and the multiplicities in the reduced
homology determine the symmetry multiplets of the
supersymmetric zero modes. For illustration, take
$\Gamma$ to be a triangle. The allowed configurations
are the vacuum and the three one-fermion states
$|1\rangle,|2\rangle,|3\rangle$. Since
$Q|\mathrm{vac}\rangle=|1\rangle+|2\rangle+|3\rangle$
and $Q|i\rangle=0$, the one-fermion Hamiltonian is
\begin{equation}
    H_{F=1}=
    \begin{pmatrix}
        1&1&1\\
        1&1&1\\
        1&1&1
    \end{pmatrix},
    \qquad
    \mathcal{G}_1=
    \left\{
       \sum_{i=1}^{3}a_i|i\rangle:
       \sum_{i=1}^{3}a_i=0
    \right\}.
\end{equation}
The two-dimensional zero-energy space carries one copy
of the standard irreducible representation of $S_3$.
Restricted to the cyclic subgroup generated by
$(123)$, it decomposes into the two sectors with
translation eigenvalues $e^{\pm 2\pi i/3}$, and contains
no translation-invariant zero mode. Thus the reduced
Betti number records two zero-energy states, whereas
the symmetry decomposition identifies their momentum
content. For larger symmetric graphs, the same
construction turns symmetry-resolved homology into
a problem of determining the quantum numbers of
interacting-fermion zero modes.\\

\paragraph{Refinement of a symmetry-twisted Witten index.}
The multiplicities also refine an index obtained by
inserting a symmetry transformation into the
supersymmetric graded trace. Let $\mathsf{D}$ denote
the chain-degree operator,
$\mathsf{D}|_{C_k}=kI$, and suppose that the unitary
action $U(g)$ preserves degree and commutes with the
supercharge. For $t>0$, define
\begin{equation}
    I(g,t)=
    \operatorname{Tr}_{\mathcal{H}}
    \left[
       (-1)^{\mathsf{D}}U(g)e^{-tH_{\mathrm{SUSY}}}
    \right].
\end{equation}
For $g=e$, this is the Witten index with the chosen
grading. The usual cancellation between positive-energy
superpartners extends to the symmetry insertion because
the supercharge intertwines the group action
\cite{HuijseSchoutens2010,CadeCrichigno2024}.
More explicitly, on any positive-energy eigenspace,
$Q+Q^\dagger$ gives an invertible, symmetry-preserving
map between the even- and odd-degree subspaces, since
$(Q+Q^\dagger)^2=H_{\mathrm{SUSY}}$. Their symmetry
characters therefore cancel in the graded trace.
Only zero-energy states contribute, giving
\begin{align}
\begin{split}
    I(g,t) &=\sum_k(-1)^k
       \operatorname{Tr}\!\left(
          U(g)|_{H_k(K;\mathbb{C})}
       \right) \\
    &=\sum_{\lambda\in\widehat{G}}
       \chi_\lambda(g)
       \sum_k(-1)^k m_{k,\lambda}.
\end{split}
\end{align}
In particular, the index is independent of $t$.
Character orthogonality extracts the index in an
individual symmetry sector:
\begin{align}
\begin{split}
    I_\lambda
    &=\frac{1}{|G|}
      \sum_{g\in G}\chi_\lambda(g)^* I(g,t) \\
    &=\sum_k(-1)^k m_{k,\lambda}.
\end{split}
\end{align}
The degree-resolved multiplicities contain strictly
finer information than these alternating sums:
zero modes of the same symmetry-sector in even and
odd degrees can cancel in $I_\lambda$ despite both
being present. Consequently, $I_\lambda=0$ does not
imply the absence of zero-energy states in sector
$\lambda$, whereas the collection
$\{m_{k,\lambda}\}_k$ resolves their individual
contributions. This provides a physical motivation
for estimating symmetry-resolved homology beyond
supersymmetric index calculations. At the same time,
the equivariant Euler-characteristic identity gives
\begin{equation}
    I(g,t)=
    \sum_k(-1)^k
       \operatorname{Tr}\!\left(
          U(g)|_{C_k(K;\mathbb{C})}
       \right),
\end{equation}
so the index can also be evaluated at the chain level,
without explicitly finding harmonic representatives.
It therefore supplies a useful benchmark rather than,
by itself, evidence of quantum advantage for computing
the individual multiplicities. For the lattice-fermion
realization, the physical grading is fermion number
$F=k+1$; using $(-1)^F$ accordingly introduces an overall
minus sign relative to the augmented simplicial-degree
convention above. \\

\paragraph{Characterizing swarm behavior through interaction symmetries.} Equivariant homology characterizes collective motion while retaining the order in which agents interact. In cyclic pursuit, each of $N$ agents follows the next agent in a prescribed cycle. The cyclic group $C_N$ acts by shifting all labels together, preserving who follows whom regardless of which agent is chosen as the starting point. The supplementary movie \textit{smovie01.mp4} ($16$x playback speed) shows $N=6$ Sphero BOLT+ robots (externally controlled via ESP32 microcontrollers) performing cyclic pursuit in a circular pool $1$m in diameter with a water depth of $15$cm.

At each instant, the planar positions $\{ (x_\alpha,y_\alpha) \}^6_{\alpha=1}$ of the six labeled robots form a point in the configuration space $X \subset \mathbb{R}^{12}$, which consists of all ordered configurations in which no two robots occupy the same position. Consider the path in $X$ traced by the swarm's configuration during the recording movie. We close this path by adding a return segment along which each robot goes from its final position back to its own starting position without colliding with another robot. We denote the resulting loop by $\gamma$. Complexifying the planar position of robot as $z_\alpha =x_\alpha +iy_\alpha$, we compute the pairwise winding number between robots $\alpha$ and $\beta$ along the closed trajectory $\gamma$ as
$$w_{\alpha\beta}
=\frac{1}{2\pi}\oint_\gamma d\arg(z_\alpha-z_\beta) \ , $$
where the function $\arg(z)$ gives the angle of a complex number $z$ in the complex plane. The value $w_{\alpha\beta}$ counts the signed number of turns made by their relative-position vector, with counterclockwise turns taken as positive. We then form
\begin{equation*}
\begin{split}
\nu_1 &= w_{12}+w_{23}+w_{34}+w_{45}+w_{56}+w_{16} \ , \\
\nu_2 &= w_{13}+w_{24}+w_{35}+w_{46}+w_{15}+w_{26} \ ,\\
\nu_3 &= w_{14}+w_{25}+w_{36} \ .
\end{split}
\end{equation*}
These sums group the $N(N-1)/2=15$ unordered pairs by separations of one, two, or three pursuit steps and remain unchanged under cyclic relabeling. The triplet $(\nu_1,\nu_2,\nu_3)$ gives coordinates for the cyclically invariant part of the trajectory class under the identification:
$$
H_1^{C_6}(X;\mathbb R)
\cong H_1(X;\mathbb R)^{C_6}
\cong \mathbb R^3 \ ,
$$
thus the trivial symmetry sector has multiplicity $m_{1,\text{triv}}=3$. The sum $\nu_1+\nu_2+\nu_3$ recovers the total winding retained by fully unlabeled first homology. The individual coordinates describe how that winding is distributed across separations in the pursuit order, thereby capturing internal changes in the swarm formation. For our recording movie, the winding sums are $(\nu_1,\nu_2,\nu_3)=(504,464,213)$. Dividing each sum by the number of pairs in its group ($6$, $6$, and $3$) gives mean net windings of $\nu_1/6=84$, $\nu_2/6 \approx 77.3$, and $\nu_3/3 = 71$ turns per pair, respectively. These substantial differences in the average net winding across pursuit separations indicate a high level of internal rearrangement in the swarm. In ideal rigid-body rotation, every pair would accumulate the same net winding.

For larger swarm $N \rightarrow \infty$ with symmetries in their interaction hierarchies, analogous descriptors could distinguish rearrangements within and between groups, motivating scalable methods for identifying symmetry-sectors and estimating their multiplicities.

\begin{figure*}[!t]
    \includegraphics[
        width= 0.88\textwidth,
        height= 0.88\textheight,
        keepaspectratio
    ]{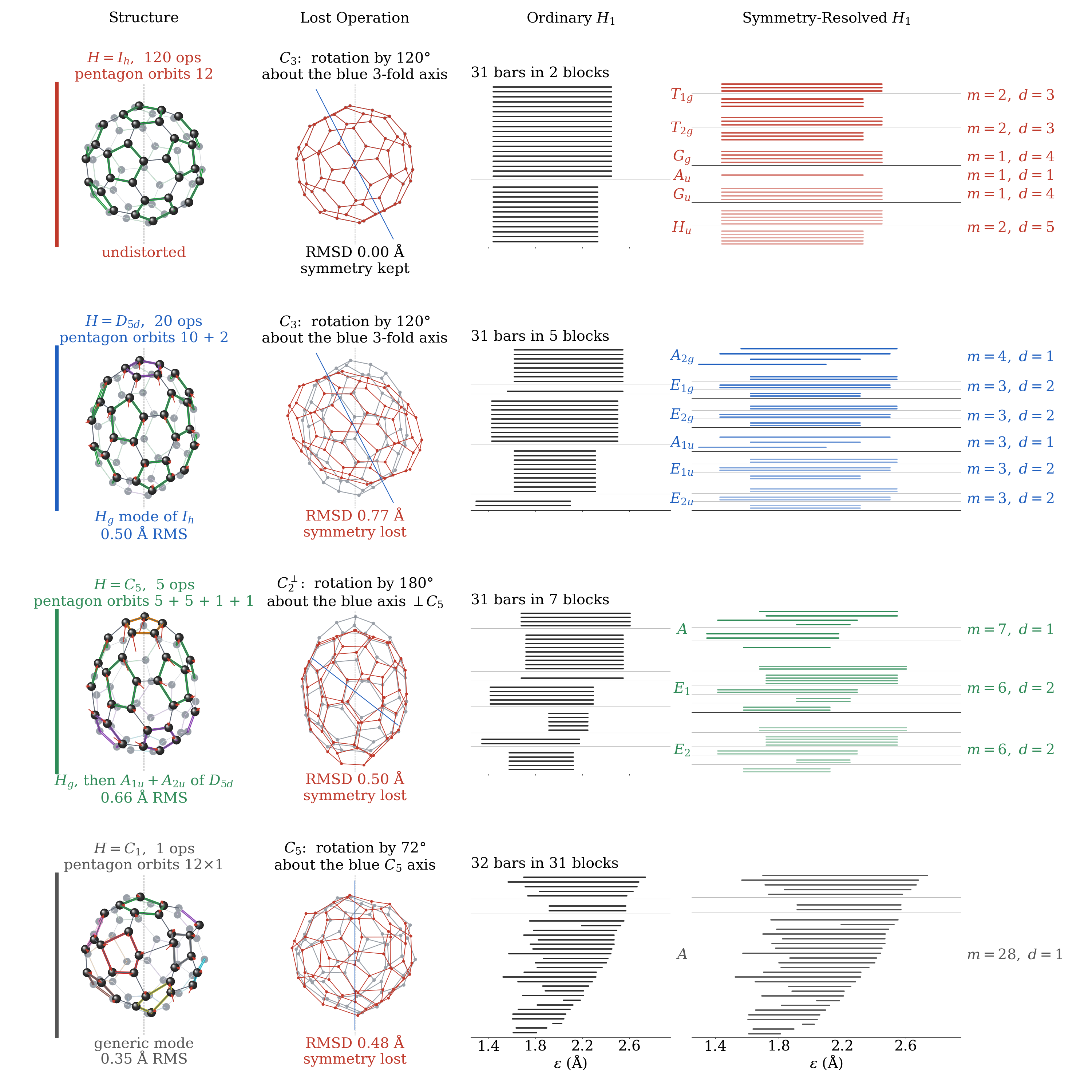}
\caption{Controlled symmetry breaking of C$_{60}$ and the evolution of symmetry-resolved persistent homology. The four rows correspond to the surviving symmetry groups $I_h$, $D_{5d}$, $C_5$, and $C_1$. From left to right, the columns show the molecular geometries and pentagonal symmetry orbits, representative symmetry operations tested against the distorted structures, ordinary $H_1$ persistence barcodes, and symmetry-resolved $H_1$ barcodes. In the symmetry-resolved barcodes, $m$ denotes the multiplicity of a representation in $H_1$ at $\varepsilon=2.0\,\mathrm{\AA}$, while $d$ denotes its dimension. For $C_5$, the sectors $E_1$ and $E_2$ are two-dimensional real representations.}
\label{fig:c60_Eqv}
\end{figure*}

{\color{black}\paragraph{Molecular symmetry breaking and symmetry-resolved persistent homology.} We consider buckminsterfullerene (C$_{60}$), a molecule composed of 60 carbon atoms forming a closed cage of 12 pentagons and 20 hexagons\footnote{The same formation was also considered as the interaction network of a robotic swarm in \cite{cappetto2025digitization}.}. Its highly symmetric structure possesses the icosahedral point group $I_h$, containing 120 symmetry operations. This provides a convenient molecular example for examining how geometric symmetry constrains the representation structure of homology. As illustrated in Fig.~\ref{fig:c60_Eqv}, we introduce controlled geometric deformations while retaining the original molecular connectivity, reducing the surviving symmetry along the subgroup chain $I_h \supset D_{5d} \supset C_5 \supset C_1$, with 120, 20, 5, and 1 symmetry operations, respectively. The first column shows how the 12 pentagonal faces, initially belonging to a single symmetry orbit, separate into orbits of sizes $10+2$, then $5+5+1+1$, and finally 12 individual orbits. The second column illustrates this symmetry loss by comparing each structure with its image under a selected rotation. The original structure is unchanged by the threefold rotation, whereas the distorted structures no longer coincide with their transformed images under the tested operations, as indicated by the nonzero root-mean-square deviations.

The third column shows the corresponding changes in ordinary persistent homology. For each geometry, we construct a Vietoris--Rips filtration using the Euclidean distances between carbon atoms and compute the first persistent homology, $H_1$. Each horizontal bar represents the interval over which a one-dimensional homology class persists. In the original $I_h$ structure, the 31 persistence intervals occur in only two distinct groups of identical birth and death values. Under the $D_{5d}$ and $C_5$ deformations, these intervals separate into 5 and 7 distinct groups, respectively, although the total number of intervals remains 31. After the final deformation, which removes all nonidentity symmetry operations, the barcode contains 32 intervals distributed among 31 distinct groups. Thus, the ordinary barcodes show that geometric deformation can separate previously coincident persistence intervals without necessarily changing the number of topological features.

The fourth column explains the additional role of symmetry. For each surviving group $H$, the induced action on homology gives the decomposition
$$
H_1(K_\varepsilon;\mathbb{C})
\cong
\bigoplus_{\alpha\in\widehat H}
V_\alpha\otimes
\mathbb{C}^{m_{1,\alpha}(\varepsilon)},
$$
where $d_\alpha=\dim V_\alpha$ is the dimension of the irreducible representation labeled by $\alpha$, and $m_{1,\alpha}(\varepsilon)$ is its multiplicity at filtration scale $\varepsilon$. For example, the original $I_h$ structure contains two copies of the five-dimensional $H_u$ representation, contributing ten dimensions to $H_1$ at $\varepsilon=2.0\,\mathrm{\AA}$. As the symmetry is reduced, the maximum irreducible representation dimension appearing in the displayed real symmetry sectors decreases from 5 to 2, 2, and finally 1. Higher-dimensional representations enforce repeated persistence intervals, while smaller symmetry groups permit these degeneracies to split. The $C_5$ sectors labeled $E_1$ and $E_2$ are two-dimensional real representations, each corresponding to a pair of one-dimensional complex representations. In the final $C_1$ configuration, all representations are trivial and one-dimensional, so no nontrivial point-group symmetry enforces degeneracy. The symmetry-resolved barcodes therefore identify the representation types and multiplicities underlying the ordinary persistence intervals, illustrating the quantities targeted by our quantum algorithms for symmetry-sector detection and multiplicity estimation. \\

\paragraph{Multiresolution equivariant homology of a viral capsid.} We consider the Semliki Forest virus (SFV) capsid (PDB 1DYL), a large protein complex possessing icosahedral rotational symmetry with 60 symmetry operations. The capsid consists of 240 protein subunits organized into 42 capsomers, comprising 12 pentamers and 30 hexamers. The presence of 12 pentamers reflects a fundamental geometric constraint on the closure of an approximately spherical capsid, as required by Euler's formula for a closed network of pentagonal and hexagonal units. This hierarchical organization provides a natural setting for investigating how topology and symmetry are represented at different spatial resolutions. Figure~\ref{fig:sfv_equivariant} illustrates three descriptions of the capsid, namely 240 protein subunit centroids, 42 capsomer centroids, and a continuous density representation of the complete protein assembly. For the first two representations, we construct Rips filtrations using the Euclidean distances between the corresponding centroids. Since the icosahedral rotations preserve these distances, their induced actions commute with the simplicial boundary operators, allowing the homology spaces to be decomposed into irreducible representations of the rotational group $I$. The ordinary $H_1$ barcodes in the second row of Fig.~\ref{fig:sfv_equivariant} contain 121 persistence intervals distributed among five groups at the subunit resolution, whereas the capsomer representation produces 19 intervals sharing identical birth and death values. The symmetry resolved barcodes in the third row identify the contributions of the irreducible representations $A$, $T_1$, $T_2$, $G$, and $H$, whose dimensions are 1, 3, 3, 4, and 5, respectively. In particular, throughout the common persistence interval of the capsomer model, the first homology decomposes as $H_1\cong T_1\oplus T_2\oplus 2G\oplus H$, giving a total dimension of $3+3+2(4)+5=19$. The representation multiplicities displayed beneath the barcodes summarize the number of copies associated with the persistence intervals and reveal how the distribution of symmetry types changes with structural resolution. These accumulated counts should be distinguished from the multiplicities at an individual filtration scale. The bottom row of Fig.~\ref{fig:sfv_equivariant} presents the second persistent homology, which describes enclosed cavities. At the subunit resolution, 30 intervals of short persistence accompany a longer lasting cavity, while the capsomer model identifies a persistent cavity belonging to the trivial representation $A$, indicating that the corresponding homology class is invariant under all 60 rotations. The third column provides a complementary description using a Gaussian density field with resolution parameter $\eta=20\,\mathrm{\AA}$. Rather than using distances between centroids, this representation constructs a filtration from the normalized density threshold $1-\rho/\rho_{\max}$. The resulting barcodes contain 49 persistent $H_1$ features above the selected persistence threshold and a persistent $H_2$ cavity representing the enclosed region of the capsid. Symmetry sectors are not reported for the density representation. These results demonstrate how equivariant persistent homology characterizes both the topology of a complex biological assembly and the representation structure of its homology at different spatial resolutions, providing information about molecular symmetry that is not available from ordinary persistence alone.

\begin{figure*}[!t]
    \centering
    \includegraphics[width=0.84\textwidth,height=0.84\textheight,keepaspectratio]{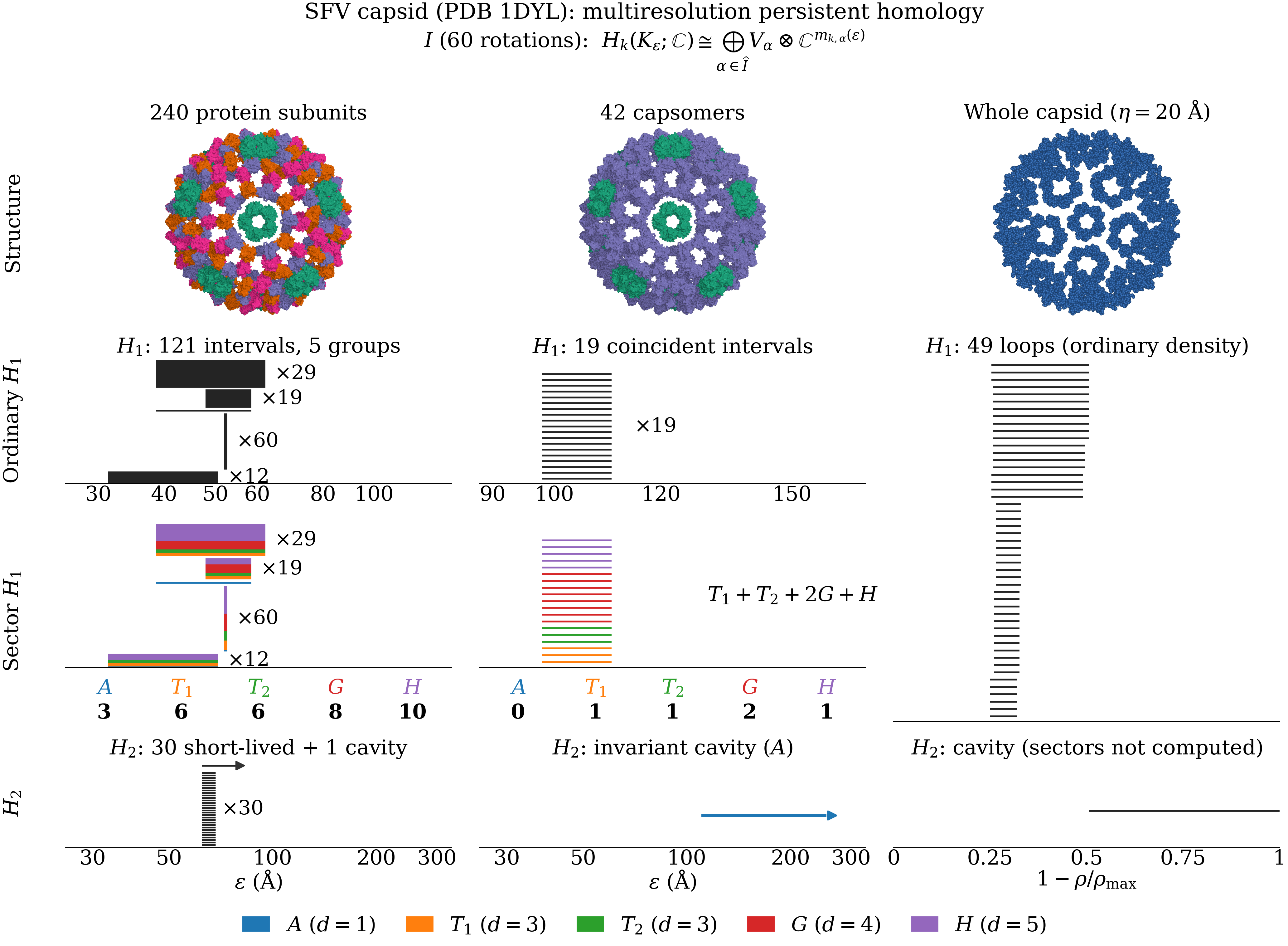}
    \caption{Multiresolution persistent homology of the Semliki Forest virus (SFV) capsid (PDB 1DYL) with icosahedral rotational symmetry $I$. The three columns show the capsid represented by 240 protein subunits, 42 capsomers consisting of 12 pentamers and 30 hexamers, and a continuous density field with $\eta=20\,\mathrm{\AA}$. The first row displays the corresponding structural representations. The second row shows ordinary $H_1$ persistence, with 121 intervals at the subunit resolution, 19 intervals at the capsomer resolution, and 49 density features above the selected persistence threshold. The third row presents the decomposition of $H_1$ into the irreducible representations $A$, $T_1$, $T_2$, $G$, and $H$ of the rotational group $I$. The colors distinguish the symmetry sectors, while the numbers below the barcodes indicate the representation copies accumulated over the persistence intervals. The bottom row shows $H_2$ persistence, including the enclosed capsid cavity, which belongs to the trivial representation $A$ at the capsomer resolution. The density representation uses ordinary cubical persistence, and its symmetry sectors were not computed.}
    \label{fig:sfv_equivariant}
\end{figure*}

\section{CONCLUSION}
\label{sec: conclusion}

A finite simplicial symmetry group \(G\) acts on \(H_k(K;\mathbb{C})\)
and refines the \(k\)th Betti number into contributions from its
irreducible representations $ \beta_k = \sum_{\lambda} d_{\lambda} m_{k,\lambda},$
where \(d_{\lambda}\) is the dimension of the irreducible representation
of type \(\lambda\) and \(m_{k,\lambda}\) is its multiplicity. We
developed two quantum algorithms for probing this decomposition. The
first combines spectral filtering of the combinatorial Laplacian with
a character projector to measure the weight of a prepared chain state
in a chosen harmonic symmetry sector. For an efficiently implementable
symmetry projector, an inverse-polynomial Laplacian gap and an
inverse-polynomial lower bound on the weight of a present sector
suffice for polynomial-time detection. The second algorithm uses the
maximally mixed state on the harmonic subspace to estimate the sector
fraction \(d_{\lambda}m_{k,\lambda}/\beta_k\). When \(\beta_k\) is
known, this fraction determines the multiplicity. The cost of resolving
a given multiplicity therefore depends on both the preparation of the
harmonic state and the precision required to measure the sector fraction.

We proved that the symmetry-resolved harmonic-overlap problem is
\(\mathsf{\mathsf{BQP}}\)-complete. The reduction encodes logical qubits into
harmonic cycles of joins of unfilled square loops. Under this encoding,
the weight of an efficiently prepared state in a specified symmetry
sector equals the acceptance probability of the encoded quantum circuit.
Consequently, a randomized polynomial-time classical algorithm that
distinguishes large from small sector overlap on all promised inputs
would imply \(\mathsf{\mathsf{BPP}}=\mathsf{\mathsf{BQP}}\). The reduction relies on the
circuit that prepares the input state. Determining the complexity of
estimating the sector multiplicity directly from a succinct description
of the complex and its symmetry action remains an open direction.

The applications illustrate the information retained by the symmetry
decomposition. In supersymmetric lattice-fermion models, the
degree-resolved multiplicities count zero-energy multiplets of each
symmetry type, including contributions that cancel in a symmetry-twisted
Witten index. In the six-robot cyclic-pursuit example, two assignments
of the same trajectories have identical total winding, yet differ in
how that winding is distributed among pairs of robots at different
separations in the pursuit order. For data analyzed across scales, the
persistent extension asks which symmetry sectors survive the maps
induced by a filtration. A natural next step is to identify families
of complexes for which the relevant harmonic states can be prepared
efficiently and for which the sector weights can be resolved at the precision required by the application.

\section*{ACKNOWLEDGEMENTS}
N.A.N thanks Ryan Babbush for commenting on the early version of the work and acknowledges the time at Google Quantum AI, where the main idea of this work started. S.M.R. and T.V.P. thank Kai Wong, Shuo Shan, and Penelope Messinger for their help with the robotic swarm experiments. This research is partly funded by the University of Economics Ho Chi Minh City (UEH), Vietnam. 

\paragraph{AI disclosure.} The original idea of this work, including the formulation of key objectives (Prob.~\ref{prob1},~\ref{prob2}), belongs to the authors. GPT-6.3 Astra (developed by OpenAI) was used in an interactive and collaborative manner to provide proof ideas and strategies, which we verified and refined. This tool was also used to assist in sketching figures, and improving the overall presentation and readability of the manuscript. We take full responsibility for the results we have. 

\bibliography{ref.bib}
\bibliographystyle{unsrt}
\appendix
\onecolumngrid

\section{Overview of representation theory}
\label{sec: overviewreptheory}
In this appendix, we give a brief introduction to representation theory, intended for those readers who are unfamiliar with the subject. For our purpose, we mainly outline essential concepts and related tools, keeping things neat and concise. A more thorough study of the subject can be found in standard textbooks on representation theory, e.g., \cite{serre1977linear, fulton2013representation}.

\subsection{General concepts and key lemmas}

\paragraph{Group theory.}  A group $\mathcal{G}$ is a set equipped with an operation, denoted as $*$, with the following so-called group axioms:
\begin{enumerate}
    \item \textbf{Closure:} if $a,b \in \mathcal{G}$ then $a * b \in X$. 
    \item \textbf{Associativity:} $a*(b*c) = (a*b) *c$.
    \item \textbf{Identity: } There is a namely identity element $e$ such that $a*e = e*a = a$. 
    \item \textbf{Inverse: } Every element $a$ has an inverse element $a^{-1}$ s.t. $a a^{-1} = a^{-1} a = e$. 
\end{enumerate}

A group is said to be Abelian if the group operation between two elements commute, i.e., for any $a,b \in \mathcal{G}$, we have that $a * b = b*a$. Abelian group is very common in many contexts, e.g., any vector space is an Abelian group. \\

\paragraph{Representations.}  A representation of the group $G$ on a complex vector space $V$ is a map:
\begin{align}
    \rho: G \longrightarrow Gl(V)
\end{align}
with the properties: 
$$ \rho(g\cdot h) = \rho(g) \rho(h), \rho(e) = \Ibb. $$
where $Gl(V)$ is the group of invertible linear map on $V$. Two representations $\rho,\sigma$ are called equivalent if an invertible linear map $T$ satisfies $T \rho(g) = \sigma(g) T$ for every $g$. \\

Let $V,W$ be two vector spaces. The representation of $G$ over $V \otimes W$ is given as:
\begin{align}
    \rho_{V \otimes W}(g) = \rho_V(g) \otimes \rho_W(g)
\end{align}
The tensor product of two irreps need not necessarily irreducbile.\\

\paragraph{Invariant subspace.} A subspace $W \subseteq V$ is called invariant if $\rho(g) W \subseteq W$ for every $g \in G$. A nonzero representation is called \textit{irreducible} if its only invariant subspace are 0 and the whole space. Every one-dimensional representation is irreducible. \\

\paragraph{Decomposition and multiplicity.} Every finite-dimensional complex representation of a finite group decomposes into irreducibles: 
\begin{align}
    V \cong \bigoplus_{\lambda \in \hat{G}} V_\lambda \otimes \mathbb{C}^{a_\lambda}
\end{align}
where the set $\hat{G}$ labels inequivalent irreducible representation. The integer $a_\lambda$ is the multiplicity, or the number of copies, of $\lambda$. 

The entire space space $V_\lambda \otimes \mathbb{C}^{a_\lambda}$ is called the $\lambda$-isotypic component. The action has the form:
\begin{align}
    \rho(g) \cong \bigoplus_\lambda  \rho_\lambda(g) \otimes \Ibb_{a_\lambda}
\end{align}
The dimension of $V$ is $dim(V) = \sum_\lambda d_\lambda a_\lambda$ where $d_\lambda$ is the dimension of $V_\lambda$. \\

\paragraph{Characters and symmetry projectors. } For a representation $\rho$ of the group $G$ over $V$, the character of a representation is the function:
\begin{align}
    \xi_V(g) = \Tr ( \rho(g))
\end{align}
This value is unchanged upon a basis change and constant on conjugacy classes. The orthogonality of irreducible characters gives: 
\begin{align}
    a_\lambda = \frac{1}{|G|} \sum_{g \in G} \xi^*_V(g) \xi_V(g)
\end{align}
In addition, there is a character orthogonality property. Let $\mu, \lambda$ be two irreducible representations. Then we have:
\begin{align}
    \braket{\xi_\mu, \xi_\lambda}_G := \frac{1}{|G|} \sum_{g \in G} \xi^*_\mu(g) \xi_\lambda(g) = \delta_{\mu \lambda}
\end{align}
Here $\delta_{\mu \lambda} =1 $ when they $\mu, \lambda$ are equivalent representations, and 0 when they are inequivalent.  

For a unitary representation, the orthogonal isotypic projector is: 
\begin{align}
    P_\lambda = \frac{d_\lambda}{|G|} \sum_{g \in G} \xi_\lambda(g)^* \rho(g)
\end{align}
where $\xi_{\lambda}(g)$ is the character of the representation $\rho(g)$ over the irreps $V_\lambda$. \\

\paragraph{Interwiners and Schur's lemma. } A linear map $T: V \longrightarrow W$ is an interwiner if it respects the group actions: 
\begin{align}
    T \rho_V(g) = \rho_W(g) T  \ \forall g \in G
\end{align}
This is also called equivariant linear map. 
\begin{lemma}[Schur's lemma]
    For finite-dimensional irreducible complex representations: 
    \begin{itemize}
        \item Any nonzero interwiner is an isomorphism. Interwiners between inequivalent irreps vanish. 
        \item Any commuting endormorphism of an irrep is a scalar multiple of its identity. 
    \end{itemize}
\end{lemma}

\paragraph{The operator decomposition.} If $V \cong \bigoplus_\lambda V_\lambda \otimes \mathbb{C}^{a_\lambda}$ and $A$ commutes with every $\rho(g)$, then:
\begin{align}
    A \cong \bigoplus_\lambda \Ibb_{d_\lambda}\otimes A_\lambda
\end{align}

\subsection{Symmetric group $S_n$}

\paragraph{Definition.} $S_n$ is the group of permutation of $n$ objects $1,2,3,...,n$, with composition as the group multiplication. For example:
\begin{align}
    S_3 = \{  e, (12), (13), (23) , (123) , (132)  \}
\end{align}
It can be verified that $(12)*(13) = (132)$. \\

\paragraph{Partitions and Young diagrams.} For a given $n$, a partition of $n$, written $\lambda \vdash n$, is a nonincreasing sequence of positive integers summing to $n$. For $n=3$, for example, there are three possible partitions:
\begin{align}
    \lambda = (3),\  \lambda = (2,1),\   \lambda = (1,1,1)
\end{align}
The Young diagram of shape $\lambda$ has $\lambda_i$ boxes in the row $i$, aligned on the left, e.g., 
\begin{align}
(3): \ydiagram{3} , \ (2,1):  \ydiagram{2,1} , \   (1,1,1): \ydiagram{1,1,1}
\end{align}
Each shape labels on irreducible representation of the corresponding symmetric group, which is $S_3$ in this case. \\

\paragraph{Young tableux.} A Young tableux is a Young diagram (of a given shape $\lambda \vdash n$) with boxes filled with $1,2,...,n$ each exactly once. A \textit{standard} Young tableux is a tableux with entries increasing from left to right in each row, top to bottom in each column. There are exactly two standard Young tableux for the shape $\lambda = (2,1)$:
\begin{align}
    T_1 = \begin{ytableau}
1 & 2 \\
3
\end{ytableau}, \ T_2 = \begin{ytableau}
1 & 3\\
2
\end{ytableau}
\end{align}

\paragraph{Specht module.} For a standard tableux $T$, let $C_T$ be a (sub)group of permutations that rearrange entries within each column. Define the \textit{polytabolid}:
\begin{align}
    e_T = \sum_{ \pi \in C_T} \text{sgn} (\pi)  \pi \{T\}
\end{align}
The Specht module is:
\begin{align}
    S^\lambda := \text{span}_{\mathbb{C}} \{  e_T: \text{T has shape $\lambda$}   \}
\end{align}
There is a \textit{standard polytabloid basis theorem} saying that $e_T$ is a basis of $S^\lambda$. Over the complex field $\mathbb{C}$,  the Specht modules $S^\lambda$, as $\lambda$ ranges over the partition of $n$, are irreducible, pairwise nonisomorphic, and exhaust the irreducible representation of $S_n$. \\

\paragraph{Hook-length formula.} Consider a box $b$ within a Young diagram of shape $\lambda$. Its hook consists of:
\begin{itemize}
    \item The box itself.
    \item All boxes to its right in the same row $b_r$.
    \item All boxes below it in the same column $b_b$. 
\end{itemize}
The hook-length of the box is $h(b) = 1 + b_r + b_b$. The hook-length formula gives:
\begin{align}
    \dim S^\lambda= \frac{n!}{\prod_{b \in \lambda} h(b)}
\end{align}

\subsection{Schur-Weyl duality}
Schur–Weyl duality describes the simultaneous decomposition of the tensor space \(\mathcal H=(\mathbb C^d)^{\otimes n}\) under two commuting actions: the collective action \(U\mapsto U^{\otimes n}\) of the unitary group \(U(d)\) and the action \(P(\pi)\) of the symmetric group \(S_n\) by permutation of tensor factors. As a representation of \(U(d)\times S_n\), this space admits the decomposition:
\begin{align}
    \mathcal H\cong\bigoplus_{\lambda\vdash n,\ \ell(\lambda)\le d}\mathcal Q_\lambda^{(d)}\otimes S^\lambda
\end{align}
where \(\lambda\) ranges over partitions of \(n\) with at most \(d\) parts, \(\mathcal Q_\lambda^{(d)}\) is the irreducible polynomial representation of \(U(d)\) with highest weight \(\lambda\), and \(S^\lambda\) is the corresponding Specht module of \(S_n\). In this decomposition, the collective unitary action takes the form 
\begin{align}
    U^{\otimes n} \cong \bigoplus_\lambda Q_\lambda^{(d)}(U)\otimes I_{S^\lambda}
\end{align}
whereas the permutation action takes the form 
\begin{align}
   P(\pi) \cong \bigoplus_\lambda I_{\mathcal Q_\lambda^{(d)}}\otimes\rho_\lambda(\pi)
\end{align}Consequently, each factor serves as the multiplicity space for the irreducible representation of the other group: \(S^\lambda\) occurs with multiplicity \(\dim\mathcal Q_\lambda^{(d)}\) under the \(S_n\)-action, while \(\mathcal Q_\lambda^{(d)}\) occurs with multiplicity \(\dim S^\lambda\) under the \(U(d)\)-action. The unitary change from the computational basis to a basis adapted to this decomposition is called the Schur transform.\\

\paragraph{Example:} Consider the symmetric group $S_2 = \{ e, \pi = (12) \}$ acts on the space of $2$ qubits $\mathcal{H}  = \mathbb{C}^{\otimes 2}$ where $\pi$ exchanges two qubits, e.g., the action of $\pi$ on $\mathcal{H} $ is:
\begin{align}
    P(\pi) \ket{i_1 i_2} = \ket{i_2 i_1}
\end{align}
where $i_1,i_2 \in \{0,1\}$. Under this action, the space $\mathcal{H} $ is decomposed as:
\begin{align}
    \mathcal{H} = S^{\lambda = (2)} \oplus S^{\lambda = (2)} \oplus S^{\lambda = (2)}   \oplus S^{\lambda = (1,1)}
\end{align}
With the following basis:
\begin{align}
    \ket{t_+} = \ket{00}, \ket{t_0} = \frac{\ket{01}+\ket{10}   }{\sqrt{2}} , \ket{t_-} = \ket{11}, \ket{s} = \frac{\ket{01} - \ket{10}}{\sqrt{2}}
\end{align}
To verify, we have:
\begin{align}
    P(\pi)  \ket{t_+} = (+1) \ket{ t_+ }, P(\pi)  \ket{t_0} =  (+1) \ket{t_0} \\
    P(\pi) \ket{t_- } = (+1)\ket{t_-}, P(\pi)  \ket{s} = (-1) \ket{s}
\end{align}
So, in this basis, the matrix representation of $\pi$ is:
\begin{align}
    P(\pi) = \begin{pmatrix}
        1 & 0 & 0 & 0 \\
        0 & 1 & 0 & 0 \\
        0 & 0 & 1 & 0 \\
        0 & 0 & 0 & -1 
    \end{pmatrix}
\end{align}
Each of the block $+1,-1$ matches exactly with the representation of $\pi$ over the Specht module $S^{\lambda = (2)}, S^{\lambda = (1,1)}$, which are also the irreps of $S_2$. 

Now consider the unitary group $U(2)$ and its action on $\mathcal{H}  = \mathbb{C}^{\otimes 2}$. Let $U \in U(2)$ and the representation $U \longrightarrow U^{\otimes 2}$, which acts on $\mathcal{H}$. Let:
\begin{align}
    U = \begin{pmatrix}
        a & b \\
        c& d
    \end{pmatrix}
\end{align}
Then it can be verified that, over the basis $ \ket{t_+}, \ket{t_0}, \ket{t_-}, \ket{s}$:
\begin{align}
    (U \otimes U) \ket{t_+} = a^2 \ket{t_+} + \sqrt{2}ac \ket{t_0}  + c^2 \ket{t_-} \\
     (U \otimes U) \ket{t_0}= \sqrt{2}ab \ket{t_+} + (ad+bc)\ket{t_0} + \sqrt{2}cd \ket{t_-} \\
     (U \otimes U) \ket{t_-} = b^2 \ket{t_+} + \sqrt{2}bd \ket{t_0} + d^2 \ket{t_-} \\
     (U \otimes U) \ket{s} = (ad -bc) \ket{s}
\end{align}
Define $Q_{\lambda = (2)} = \text{span} \{  \ket{t_+},\ket{t_0},\ket{t_-} \}, Q_{\lambda = (1,1)} = \text{span} \{  s\} $. So we have:
\begin{align}
    Q_{\lambda =(2)}(U) = \begin{pmatrix}
        a^2 & \sqrt{2}ab & b^2  \\
        \sqrt{2}ac & ad +bc  & \sqrt{2}bd \\
        c^2 & \sqrt{2}cd & d^2
    \end{pmatrix}, \ Q_{\lambda = (1,1)} = \begin{pmatrix}
        ad - bc
    \end{pmatrix}
\end{align}
In this basis, we have:
\begin{align}
    \mathcal{H} \cong  Q_{\lambda = (2)} \oplus Q_{\lambda = (1,1)}, \ U^{\otimes 2} \cong  Q_{\lambda =(2)}(U)  \oplus Q_{\lambda = (1,1)}
\end{align}

\section{$\mathsf{BQP}$-hardness of Problem \ref{prob3}}
\label{sec: proofprob3}
As mentioned, our proof relies on the encoding of logical qubits into the homology classes of a properly joined complex. The join of two complexes $A$ and $B$, $A*B$, is defined as follows: 
\begin{align}
    A*B = \{  \text{$\sigma \ \cup \rho$, for } \sigma \in A,\rho\in B \}
\end{align}
Let $a = \sum c_a \sigma_a$ and $b = \sum c_b \sigma_b$ be two chains of $A$ and $B$, where $\sigma_a,\sigma_b \in A,B$ respectively. The join of two chains $a*b$ is defined as follows:
\begin{align}
    a*b =\big( \sum c_a \sigma_a \big) * \big( \sum c_b \sigma_b \big) = \sum_{a,b} c_a c_b (\sigma_a \cup \sigma_b)
\end{align}

\subsubsection{\textbf{Encoding logical qubits into the homology classes of triangulated cycle}}
Let $C_4$ denote the unfilled square having $4$ vertices $v_0 \equiv (0), v_1 \equiv (1), v_2 \equiv (2), v_3 \equiv (3)$. This is one example of triangulation of a cycle. It is known that for such a (triangulated) cycle, over the real $\Rbb$ or complex field $\Cbb$, its first-order homology group is:
\begin{align}
    H_1(C_4,\mathbb{C}) \cong \mathbb{C}^1
\end{align}
with the following 1-cycle as the only homology generator $z = [0,1] + [1,2]+ [2,3] + [3,4]$. It is straightforward to verify that $\partial_1 z = 0$. For convenience, we will use the normalized cycle instead, e.g., 
$$z = \frac{1}{2}\big( [0,1] + [1,2]+ [2,3] + [3,4]\big)$$. 

Consider the following configuration:
\begin{align}
    X = C_4 \cup C_4
\end{align}
which is the disjoint union of two unfilled square loops. Let $z_0,z_1$ be the two 1-cycles of the two squares. Then it is clear that these cycles generate the homology group of $X$, i.e.,
\begin{align}
    H_1(X, \mathbb{C}) = \text{span} \{ z_0, z_1  \} \cong \mathbb{C}^2
\end{align}
A more mathematically precise notation for the homologoy generators should be $[z_0/z_1]$ -- where the symbol $[.]$ denotes the equivalent class. However, for the 4-vertices square loop, there is no $2$-chain, and $z_0/z_1$ are the only $1$-cycle. Thus, we hide the equivalent class notation for simplicity and implicitly understand that they stand for the corresponding equivalent classes. 

We remark that this space is 2-dimensional, thus we can encode the logical qubits into the subspaces. Define the encoding/isometry:
\begin{align}
    S \ket{0} = z_0 , \  S\ket{1} = z_1
\end{align}
where we understand that $\ket{0},\ket{1}$ are logical qubits. To encode $N$ logical qubits, we consider the join:
\begin{align}
    K_N=  \underbrace{X*X* \cdots *X}_{N \ times} := X^{*N}
\end{align}
and aim to encode logical qubits into the homology classes of this complex. This complex has $8N$ vertices. Its highest-dimension simplices have dimension:
\begin{align}
    k = 2N-1
\end{align}
We recall the Kunneth formula \cite{hatcher2005algebraic} (for positive degree $k,q,p > 0$):
\begin{align}
    H_k(A*B, \mathbb{C}) \cong \bigoplus_{i_1+i_2 = k-1} H_{i_1}(A, \mathbb{C}) \otimes H_{i_2}(B, \mathbb{C})
\end{align}
We first consider the join $X*X$, from which the formula above yields:
\begin{align}
    H_k(X*X,\Cbb) \cong \bigoplus_{i_1+i_2 = k-1} H_{i_1}(X, \mathbb{C}) \otimes H_{i_2}(X, \mathbb{C})
\end{align}
For the square loop $X$, the only nontrivial homology group/spaces are $H_0(X,\mathbb{C}) \cong \Cbb^2, H_1(X,\mathbb{C}) \cong \Cbb^2$. So, the only possible choice for nontrivial homology is $i_1=i_2 =1, k=3$. Thus, we have:
\begin{align}
    H_3(X*X, \mathbb{C}) \cong H_1(X,\mathbb{C}) \otimes H_1(X, \mathbb{C}) \cong \Cbb^2 \otimes \Cbb^2
\end{align}
For $X*X*X$, the Kunneth formula reads:
\begin{align}
    H_k(X*X*X, \mathbb{C}) &\cong \bigoplus_{i_1 + i_2=k-1}  H_{i_1}(X*X, \Cbb) \otimes H_{i_2}(X, \Cbb)\\
    &\cong \bigoplus_{ i_1+i_2 = k-1} \big( \bigoplus_{i_3+i_4 = i_1-1} H_{i_3}(X, \Cbb)  \otimes H_{i_4}(X, \Cbb) \big) \otimes H_{i_2}(X, \Cbb) \\
    &\cong \bigoplus_{ i_2+i_3+i_4 = k-2 } \big( \bigoplus_{i_2+i_3+i_4 = k-2 } H_{i_3}(X, \Cbb)  \otimes H_{i_4}(X, \Cbb) \big) \otimes H_{i_2}(X, \Cbb) 
\end{align}
Generalizing this procedure to higher join products $X^{*N}$, we arrive at the following:
\begin{align}
    H_k( X^{*N} ,\Cbb) \cong \bigoplus_{i_1+i_2+\cdots +i_N =k-(N-1) } \bigotimes_{j=1}^N H_{i_j} (X,\Cbb)
\end{align}
For $k= 2N-1$, which is also the highest dimension possible in $K_N$ as pointed out before, the only satisfied choice is:
\begin{align}
    i_1 = i_2= \cdots = i_N = 1
\end{align}
Thus, we arrive at the following homology formula:
\begin{align}
    H_{2N-1} (X^{*N} ,\Cbb) \cong H_1(X,\Cbb)^{\otimes N} \cong (\Cbb^2)^{\otimes N}
\end{align}
This isomorphism establishes a correspondence between the homology classes of $H_{2N-1} (X^{*N} ,\Cbb) $ and the homology classes of $H_1(X,\Cbb)$. Recall that $H_1(X, \mathbb{C}) = \text{span} \{ z_0, z_1  \} $. An element of $H_1(X,\Cbb)^{\otimes N}  $ thus has the form:
\begin{align}
    z_{b_1} \otimes z_{b_2} \otimes \cdots \otimes z_{b_N}
\end{align}
where $b_1,b_2,...,b_N \in \{0,1\}$. 

We now point out how the homology classes of $  H_{2N-1} (X^{*N} ,\Cbb)$ can be constructed. Let $a,b$ be some $p$- and $q$-chains of two complexes $A$ and $B$. Then we have the following property regarding the boundary operator:
\begin{align}
    \partial_{p+q} (a*b) = (\partial_p a) *b + (-1)^{p+1} a* (\partial_q b)
\end{align}
where the join of two chains is defined earlier. We observe that if $a,b$ are cycles, which means $\partial_p a = 0, \partial_q b = 0$, then $\partial_{p+q} (a*b)$. This implies that $a*b$ is also a cycle. Using similar reasoning, we can show that, if $z_{b_1}, z_{b_2}, ...,z_{b_N}$ are 1-cycles, then:
\begin{align}
    z_{b_1} * z_{b_2} * \cdots z_{b_N} 
\end{align}
is also a $(2N-1)$-cycle in $H_{2N-1}(X^{*N},\Cbb)$. Thus its equivalent class
\begin{align}
    [ z_{b_1} * z_{b_2} * \cdots z_{b_N} ]
\end{align}
spans $H_{2N-1}(X^{*N},\Cbb)$. Therefore, we can identify:
\begin{align}
    z_{b_1} \otimes z_{b_2} \otimes \cdots \otimes z_{b_N} \longleftrightarrow  z_{b_1} * z_{b_2} * \cdots z_{b_N} 
\end{align}
We recall earlier that we encode one logical qubit as follows:
\begin{align}
    s_0 \ket{0} = z_0, \ s_1 \ket{1} = z_1
\end{align}
For $N$ logical qubits, we use the following encoding:
\begin{align}
    S \ket{b_1b_2...b_N} = z_{b_1} \otimes z_{b_2} \otimes \cdots \otimes z_{b_N} \longleftrightarrow  z_{b_1} * z_{b_2} * \cdots z_{b_N} 
\end{align}

\subsubsection{\textbf{Encoding logical qubits into homology classes of alternated triangulated cycles }}

Let $G$ be the given simplicial symmetry and let $h \in G$ denote its element.  We define the following complex:
\begin{align}
    Y_G := \bigcup_{h \in G} C_4^{(h)}
\end{align}
which is the disjoint-union of $|G|$ unfilled 4-vertices square loops. Each one is labeled by an group element $h \in G$. 

Denote by $z_h$ the normalized 1-cycle (also the homology generator) of the square labeled by $h$. Then it is obvious that:
\begin{align}
    H_1(Y_G,\Cbb) = \text{span} \{  z_h : h \in G \}  \cong \mathbb{C}[G]
\end{align}
Define the vertices action of $g \in G$ by: 
\begin{align}
    (h,j) \longrightarrow (g\cdot h, j)
\end{align}
where $j \in \{0,1,2,3\}$ denotes the vertex label of the square. This action on the vertices induces an action on the homology group $H_1(Y_G,\Cbb)$:
\begin{align}
    \rho(g) z_h = z_{g\cdot h}
\end{align}

For an irreducible character $\xi_v$,  define:
\begin{align}
    u_v = \frac{1}{\sqrt{|G|}} \sum_{h \in G } \xi^*_v(h) z_h
\end{align}
Character orthogonality gives: 
\begin{align}
    ||u_v||^2 = \frac{1}{|G|} \sum_{h \in G} |\xi_v(h)|^2 = 1
\end{align}
Moreover, let $P_v$ denotes the projector onto the $v$-isotypic component, we have:
\begin{align}
    P_v z_e= \frac{d_v}{|G|} \sum_{h \in G} \xi^*_v(h) \rho(h) z_e = \frac{d_v}{|G|} \sum_{h \in G} \xi^*_v(h) z_h = \frac{d_v}{\sqrt{|G|}} u_v
\end{align}
From the above, we have:
\begin{align}
    u_v = \frac{\sqrt{|G|}}{ d_v} P_v z_e
\end{align}
Applying $P_v$ to $u_v$, plus noting that $P_v^2 = P_v$ (as it is the projector), we obtain:
\begin{align}
    P_vu_v = \frac{\sqrt{|G|}}{ d_v} P^2_v z_e = \frac{\sqrt{|G|}}{ d_v} P_v z_e = u_v
\end{align}
Hence $u_v$ lies in the $v$-isotypic component. 

Choose any $\mu \neq \lambda$ and set:
\begin{align}
    u_0 = u_\mu, u_1 = u_\lambda
\end{align}
Then it holds that:
\begin{align}
    \braket{u_0, u_1} = 0, \ P_\lambda u_0 = 0,   \ P_\lambda u_1 = u_1
\end{align}
For a nontrivial $\lambda$, a simple choice is:
\begin{align}
    u_0 = \frac{1}{\sqrt{|G|}} \sum_{h\in G} z_h
\end{align}
and apparently:
\begin{align}
    u_1 = u_\lambda = \frac{1}{\sqrt{|G|}} \sum_{h \in G} \xi^*_\lambda(h) z_h
\end{align}
Let $X = C_4 \cup C_4$ be the disjoint union of two unfilled square loops as defined earlier. We consider the following join complex:
\begin{align}
    K_{G,N} = Y_G * X^{*(N-1)}
\end{align}
This is a complex with $4|G| + 8(N-1)$ vertices. Its highest degree is $k= 2N-1$. Using the Kunneth formula in a similar way as in the previous section, it can be shown that:
\begin{align}
    H_k(K_{G,N},\Cbb) \equiv H_{2N-1}(K_{G,N},\Cbb) \cong H_1(Y_G,\Cbb) \otimes H_1(X,\Cbb)^{\otimes N-1} \cong \Cbb[G] \otimes (\Cbb^2)^{\otimes N-1}
\end{align}
We encode $N$ logical qubits into the homology generators of $ H_k(K_{G,N},\Cbb) $ as follows:
\begin{align}
  S \ket{b_1...b_N } = S \ket{b_1} \otimes \ket{b_2...b_N} = u_{b_1} \otimes z_{b_2}\otimes \cdots \otimes z_{b_N} \cong  u_{b_1} * z_{b_2} *  \cdots * z_{b_N}  
\end{align}
Equivalently, we can understand that we identify the homology generator $[u_{b_1} * z_{b_2} *  \cdots * z_{b_N}  ] $ as the computational basis state of $N$-logical-qubit system. The (induced) action of $G$ on $ H_k(K_{G,N},\Cbb) $ is as follows: 
\begin{align}
    \rho(g) [u_{b_1} * z_{b_2} *  \cdots * z_{b_N}   ] = [g u_{b_1} * z_{b_2} *  \cdots * z_{b_N}  ]
\end{align}
By construction, it holds that:
\begin{align}
  S^\dagger P_\lambda S = \ket{1}\bra{1}\otimes \Ibb_{N-1}
\end{align}
To show this, we consider an arbitrary computational basis state $ \ket{b_1b_2...b_N}$, then we have: 
\begin{align}
    S^\dagger P_\lambda S\ket{b_1b_2...b_N}  &= S^\dagger P_\lambda ( u_{b_1} * z_{b_2} *  \cdots * z_{b_N} )  \\
    &= S^\dagger ( P_\lambda u_{b_1} * z_{b_2} *  \cdots * z_{b_N})    \\  
    &= S^\dagger ( \delta_{b_1,1} u_{b_1} * z_{b_2} *  \cdots * z_{b_N})\\
    &= \ket{ \delta_{b_1,1} b_1b_2...b_N} 
\end{align}
where $ \delta_{b_1,1} =1$ if $b_1 = 1 $ and $0$ otherwise. As such, effectively, $ S^\dagger P_\lambda S = \ket{1}\bra{1}\otimes \Ibb_{N-1} $ on the space of $N$-logical-qubits. Also, due to the isomorphism $H_k(K_{G,N},\Cbb) \cong \ker \Delta_k(K_{G,N})$, the image of $S$ is entirely harmonic:
\begin{align}
     \Pi_{H_k(K_{G,N})} S = \Pi_{\ker \Delta_k(K_{G,N})} S = S
\end{align}

\subsubsection{Reduction from quantum circuit acceptance}
With the above encoding tool, we now prove the main objective. Before that, we recall the formal definition of the class $\mathsf{\mathsf{BQP}}$. 
\begin{definition}[$\mathsf{BQP}$ class]
    Let $L =(L_{yes}, L_{no})$ be a promised problem. For each input instance $x$, let $C_x$ be a quantum circuit acting on $ m = \text{poly}(|x|)$ qubits $\ket{0^m}$. Define:
    \begin{align*}
        p_{accept}(x) = \bra{0^m} C_x^\dagger \big(  \ket{1}\bra{1} \otimes \Ibb_{m-1} \big) C_x \ket{0^m}
    \end{align*}
    We say that $L \in \mathsf{\mathsf{BQP}}$ if such the circuit $C_x$ exists satisfying: 
    \begin{itemize}
        \item $x \in L_{yes}$ then $p_{accept}(x) \geq \frac{2}{3} $.
        \item $x \in L_{no}$ then $p_{accept}(x) \leq \frac{1}{3} $.
    \end{itemize}
\end{definition}

Let $U$ be an arbitrary unitary circuit on $N$ (logical) qubits and define $p_C$ to be the probability of measuring $1$ in the first qubit, i.e.,
\begin{align}
    p_U = \bra{0^N} U^\dagger \big( \ket{1}\bra{1} \otimes \Ibb_{N-1}  \big)  U\ket{0^N}
\end{align}
Consider the following state:
\begin{align}
    \ket{\psi} = S U \ket{0^N}
\end{align}
Then we have:
\begin{align}
    q  &= \big| \big| P_\lambda \Pi_{ H_k(K_{G,N}) }  \ket{\psi} \big| \big|^2 \\
    &= \big| \big|  P_\lambda \Pi_{ H_k(K_{G,N})} S U \ket{0^N} \big| \big|^2 \\
    &=  \big| \big|  P_\lambda  S U \ket{0^N} \big| \big|^2 \\
    &= \bra{0^N} U^\dagger S^\dagger P_\lambda S U \ket{0^N} \\
    &= \bra{0^N}U^\dagger \big( \ket{1}\bra{1} \otimes \Ibb_{N-1}  \big) U \ket{0^N} \\
    &= p_U
\end{align}
The equality $q=p_U$ preserves the acceptance thresholds. The remaining promise on the Laplacian is verified below.

\paragraph{Spectral promise.} In the following, we show that the spectral of $K_{G,N}$ is large. We first recall that $X = C_4 \cup C_4$ is the disjoint union of two unfilled square loops. The Laplacian of a single square $C_4$ is:
\begin{align}
    \Delta_1(C_4) = \begin{pmatrix}
        2 & -1 & 0  & -1 \\
        -1 & 2 & -1 & 0 \\
        0 & -1 & 2 & -1 \\
        -1 & 0 & -1 & 2 
    \end{pmatrix}
\end{align}
The spectrum of $\Delta_{C_4}$ is: 
\begin{align}
    \text{Spec} (\Delta_{C_4}) = \{ 0,2,2,4 \}
\end{align}
For $X = C_4 \cup C_4$, this complex has 8 edges, or 8 1-simplexes, without any 2-simplex, so the combinatorial Laplacian is the direct of the Laplacian of individual square:
\begin{align}
    \Delta_1(X) = \Delta_{1}(C_4) \oplus \Delta_1(C_4)
\end{align}
So, the spectrum of $\Delta_X$ can be shown to contain the following eigenvalues:
\begin{align}
    \text{Spec} \big(\Delta_1(X)\big) = \{ 0,0, 2,2,2,2,4,4 \}
\end{align}
The Laplacian $\Delta_{Y_G}$ is thus:
\begin{align}
    \Delta_1(Y_G)  = \underbrace{ \Delta_{1}(C_4) \oplus \Delta_1(C_4) \oplus \cdots \oplus \Delta_{1}(C_4) \oplus \Delta_1(C_4) }_{|G| \text{ times }}
\end{align}
The spectrum of this Laplacian thus extends spectrum list of $\Delta_1(X)$ in a straightforward manner. In particular, the minimum positive eigenvalue of both $\Delta_1(X)$ and  $\Delta_1(Y_G)$ is 2. 

Now we examine the spectrum of the Laplacian of join complexes. Upon the join of two complexes $X*X$, there is the following well-known property (see \cite{hatcher2005algebraic, berry2024analyzing}):
\begin{align}
    \Delta_2(X*X) = \Delta_1(X)\otimes \Ibb + \Ibb \otimes \Delta_1(X)
\end{align}
Moreover, this property can be extended to higher-order join as follows:
\begin{align}
    \Delta_k(X^{*N}) \equiv \Delta_{2N-1}(X^{*N})= \sum_{j=1}^{N} \Ibb \otimes \Ibb \otimes \cdots \otimes \Delta_{1,j}(X) \otimes \cdots \otimes \Ibb
\end{align}
where the subscript $j$ indicates which position among the $N-1$ tensor product terms. For $K_{G,N} := Y_G * X^{*(N-1)}$, we simply replace the Laplacian $\Delta_{1,1}(X)$ by $\Delta_1(Y_G)$, so we have the following:
\begin{align}
    \Delta_{2N-1}(K_{G,N}) = \Delta_1(Y_G) \otimes \Ibb_{N-1} + \sum_{j=2}^N \Ibb \otimes \cdots \otimes \Delta_{1,j}(X) \otimes \cdots \Ibb
\end{align}
The minimum positive eigenvalue of the above operator is thus equal to the minimum positive eigenvalue among all the composing terms:
$$ \Delta_1(Y_G) \otimes \Ibb_{N-1} , \{ \Ibb \otimes \cdots \otimes \Delta_{1,j}(X) \otimes \cdots \Ibb \}_{j=2}^N  $$
Because the minimum positive eigenvalue of both $ \Delta_1(Y_G),\Delta_1(X) $ is 2, so the minimum positive eigenvalue of
$$ \Delta_1(Y_G) \otimes \Ibb_{N-1} , \{ \Ibb \otimes \cdots \otimes \Delta_{1,j}(X) \otimes \cdots \Ibb \}_{j=2}^N $$
are also 2. Thus, the minimum positive eigenvalue of $\Delta_{2N-1} (K_{G,N}) $ is 2 -- which is a constant.

\end{document}